%% file: main.tex
\documentclass[journal]{IEEEtran}
\usepackage{amsmath}
\usepackage{array,booktabs,multirow}
\usepackage{graphicx}
\usepackage[caption=false,font=footnotesize]{subfig}
\usepackage{pdflscape}
\usepackage{url}
\usepackage{cite}
\usepackage{stfloats}
\input{tables}

\begin{document}
  \title{Smoothed OFDM: An Alternative Waveform for Sidelobe Suppression in Wideband Communications}
  \author{Peng Wei\\[3pt]
    {\normalsize National Key Laboratory of Wireless Communications}\\
    {\normalsize University of electronic science and technology of China, Chengdu, China}\\
    {\normalsize Email: wpwwwhttp@163.com; wppisces@uestc.edu.cn}
             }
  \maketitle
  \begin{abstract}
    In wideband orthogonal frequency division multiplexing (OFDM), the computational cost of many sidelobe suppression methods increases with the number of active subcarriers. Windowed OFDM (W-OFDM) processes only the symbol edges, but extending the roll-off interval to reduce leakage can increase the bit error rate (BER). We propose smoothed OFDM (S-OFDM), which retains the conventional receiver. At each symbol boundary, the transmitter measures the signal jump and estimates derivative jumps by applying central differences to a few samples from each symbol's periodic extension. A precomputed real matrix maps these jumps to a short smoothing signal. Incorporating endpoint constraints into the matrix improves suppression at large frequency offsets without increasing the operation count per symbol. For fixed derivative and accuracy orders and a fixed smoothing length in samples, this count is independent of the number of active subcarriers. In simulations with and without discrete Fourier transform spreading, selected S-OFDM configurations achieve higher adjacent channel leakage power ratios than W-OFDM in both adjacent bands while limiting the peak-to-average power ratio and BER. These configurations require more arithmetic than W-OFDM. The small computational overhead relative to conventional OFDM modulation makes S-OFDM an alternative to W-OFDM in wideband systems.

  \end{abstract}
  \begin{IEEEkeywords}
    Orthogonal frequency division multiplexing, wideband communications, central differences, sidelobe suppression, spectral leakage.
  \end{IEEEkeywords}

  \section{Introduction}\label{sec:sec1}
  Sixth-generation (6G) applications such as holographic telepresence and immersive video require wideband transmission to sustain high data rates~\cite{9390169}. In fragmented spectrum, guard bands around each allocation reduce the bandwidth available for data~\cite{6736749}. Several alternatives to conventional orthogonal frequency division multiplexing (OFDM) allow narrower guard bands by reducing out-of-band emissions (OOBE)~\cite{11428186,7023145,7417854}. The tradeoff is often a longer burst or a more complex receiver. In filter bank multicarrier with offset quadrature amplitude modulation (FBMC/OQAM), long subcarrier filters reduce short-burst efficiency, and real-field orthogonality complicates multiantenna reception~\cite{7469313,7023145}. Universal filtered multicarrier (UFMC) uses shorter subband filters, but each symbol retains a filter tail and the conventional receiver needs a longer fast Fourier transform (FFT)~\cite{7023145,7469313}. In generalized frequency division multiplexing (GFDM) with nonorthogonal pulses, matched filtering leaves self-interference and zero-forcing (ZF) detection can amplify noise~\cite{6871292}. Filtered OFDM (f-OFDM) isolates adjacent subbands, but very narrow subbands may require a longer cyclic prefix (CP) and a shift in the receive window~\cite{7417854}.
This dependence on pulse shape suggests a way to reduce leakage in OFDM while retaining its receiver.

  The 3rd Generation Partnership Project (3GPP) adopted OFDM as the baseline waveform for 4G Long Term Evolution (LTE) and retained it in 5G New Radio (NR)~\cite{3gpp36211LTE,3gpp38211NR}. At its 125th meeting, 3GPP Radio Access Network Working Group~1 (RAN1) supported retaining the NR waveforms as the baseline for the Release~20 study of 6G. These include cyclic-prefix OFDM (CP-OFDM) on both links and discrete Fourier transform (DFT)-spread OFDM (DFT-S-OFDM) as an additional uplink option~\cite{ref63,ref64}.
In both cases, rectangular pulses permit abrupt signal changes at symbol boundaries. The resulting sidelobes decay slowly with frequency offset and can cause substantial OOBE~\cite{11428186,7469313}. Wider guard bands limit adjacent-channel interference at the expense of spectral efficiency~\cite{6736749}. At fixed subcarrier spacing, wider allocations contain more active subcarriers, making sidelobe suppression costly if it requires processing each subcarrier.

  OFDM sidelobe suppression methods fall into two broad classes. Frequency-domain methods modify the input to the inverse FFT (IFFT). Time-domain methods filter, window, or smooth its output. Some also use all active subcarriers to compute the correction, so their cost still grows with the allocation size. Table~\ref{tab:tab1} compares transmitter and receiver complexity, sidelobe suppression, and bit error rate (BER) relative to rectangular-pulse OFDM. We count extra complex multiplications per symbol and treat each complex division as one multiplication.

  Several frequency-domain methods concentrate the processing at the transmitter. Constellation expansion evaluates candidate sequences at selected frequencies. The receiver recovers the original labels by table lookup without multiplications~\cite{Pagadarai2008CE}. In multiple-input multiple-output (MIMO) systems, iterative projections can enforce a spectral mask under an error vector magnitude (EVM) constraint~\cite{9214877} or exploit spatial degrees of freedom~\cite{9390405}. Both retain the conventional receiver. Transmitter cost increases with the number of antennas and spectral constraints, particularly when each iteration couples all antennas, as in problem P1 of~\cite{9390405}.

  Other precoders also require receiver processing. Minimum-leakage precoding pairs a dense matrix at the transmitter with a linear decoder~\cite{5672368}. Structured precoding allows controlled intercarrier interference (ICI)~\cite{10411926}. After accounting for protected data tones, the receiver cancels interference from neighboring tones on each pass and applies dense decision feedback from the second pass onward.

  Chung and coauthors developed spectral precoders that constrain the subcarrier weights before the IFFT. For arbitrary CP lengths, Chen \emph{et al.}~\cite{5769519} showed that increasing the precoder order steepens asymptotic spectral decay. The decay rate alone does not determine band-edge leakage. Correlative coding combines neighboring inputs, but Viterbi decoding costs grow rapidly with precoder memory and constellation size. Orthogonal coding uses a dense transform and a linear decoder. In white Gaussian noise, its BER is closer to that of unprecoded CP-OFDM.
In interleaved orthogonal frequency division multiple access (IOFDMA), a multistage orthogonal transform spreads data across widely separated tones~\cite{6648359}. The BER trends in white noise resemble those for CP-OFDM. In multipath fading, both codes outperform unprecoded IOFDMA at low BER. Orthogonal coding benefits most from frequency diversity with minimum mean-square error equalization. Wu and Chung~\cite{6675844} accounted for phase shifts due to finite oversampling. Table~\ref{tab:tab1} counts the orthogonal transform and its adjoint at the reference sampling rate. For constant-envelope OFDM (CE-OFDM), Chung~\cite{5407621} applied precoding before phase modulation. At low modulation indices, orthogonal precoding nearly preserves the original BER. With correlative precoding, phase wrapping can turn a BER penalty into an error floor.

  Projection precoders impose spectral nulls by projecting the data onto the constraint directions and subtracting the resulting correction from the data tones. Direct detection leaves this perturbation uncompensated. Iterative detection repeats the projection to estimate the perturbation and can recover much of the BER loss~\cite{5353250,8290572}. In subband projection, the receiver reconstructs data from reserved tones~\cite{6148126}. Optimizing their locations reduces noise enhancement but requires repeated searches in time-varying channels~\cite{8654601}.

  Mask-constrained orthogonal precoding applies a sequence of reflections at both ends of the link~\cite{9272987}. With linear active interference cancellation (AIC), the receiver simply discards the orthogonal cancellation tones~\cite{6857325}. Too few tones can leave appreciable band-edge leakage~\cite{10411926}. Adding a transmit window to either scheme preserves this difference in receiver cost~\cite{9874813}. Closely spaced cancellation tones~\cite{5393050} and variable-duration pulses~\cite{7934311} can introduce ICI. In both cases, the transmitter computes cancellation weights and synthesizes pulses from stored samples. The receiver leaves residual ICI uncompensated.

  For time-domain filters, the processing rate determines how cost scales with bandwidth. At a fixed oversampling factor, a wider subband requires more samples per symbol at its native rate. At a fixed full-band sampling rate, changing the allocation alone leaves the filtering cost unchanged. Transmit filters can retain the conventional receiver~\cite{7417854}. With subband power compensation, receive matched filtering adds a second convolution but can reduce BER under asynchronous subband interference~\cite{8101543}. Fast convolution processes overlapping blocks at both ends of the link. Its cost depends on overlap, transform sizes, and subband count~\cite{7886313}. A generalized transmit filter permits direct demodulation at the output sampling rate~\cite{8985413}.

  Hybrid pulse designs combine cancellation carriers and transition samples for each shaped tone~\cite{8611228}, sometimes across several shifted blocks~\cite{11006891}. A sufficiently long CP keeps transitions outside the FFT interval. At equal data energy in white noise, the decision statistics are preserved if processing leaves the FFT samples unchanged or pairs a semiunitary map with its adjoint.

  Windowed OFDM (W-OFDM) confines processing to the symbol edges. The transmitter tapers both ends of each symbol and adds the overlapping samples. For a fixed roll-off length in samples, the cost is independent of the number of active subcarriers~\cite{prasad2004ofdm,6568951}. IEEE Std 802.11-2024 illustrates this transition~\cite[Sec.~17.3.2.5]{10979691}. Transmit windowing requires no receiver modifications. An optional receive window weights and folds the symbol edges before the FFT and can reduce BER under adjacent-channel interference~\cite{6568951}. With a narrow guard band, a short roll-off interval may leave excessive band-edge leakage~\cite{7886313}. Extending it either lengthens the symbol or shortens the effective CP, increasing the risk of intersymbol interference (ISI) and ICI in the latter case.
\c{S}ahin and Arslan~\cite{6024416} apply a longer taper to edge tones than to interior tones. The two branches require an additional full-size IFFT with final scaling and four tapers, one rising and one falling per branch. Even for fixed roll-off lengths, the cost depends on the FFT size. Conventional CP removal, FFT demodulation, and equalization still suffice, although the shorter guard interval on edge tones can increase EVM.

  An alternative to tapering is to match the signal and its derivatives across symbol boundaries. The original $N$-continuous OFDM (NC-OFDM) precoder perturbs the data tones. The receiver iteratively estimates and removes this perturbation~\cite{4753946}. For orthogonal NC-OFDM, Zheng \emph{et al.}~\cite{6612129} evaluated direct detection, full linear decoding, and iterative recovery, listed in that order in Table~\ref{tab:tab1}. At higher orders, only full decoding consistently approached the BER of unprecoded OFDM. Factoring the orthogonal map reduces costs at both ends~\cite{10816432}. With accurate channel knowledge, the transmitter can align the correction with the CP at the receiver~\cite{7357507}. A decaying mask limits the correction energy entering the FFT interval~\cite{11237186}.

  Time-domain NC-OFDM (TD-NC-OFDM) adds a correction to the transmitted samples. A full-symbol correction permits iterative reception but incurs a similar BER penalty at high derivative orders~\cite{7490420}. A short correction permits direct detection with little BER degradation~\cite{7405731,9956945}. Both derivative order and correction length affect compliance with a spectral mask~\cite{9956945}. A second set of basis functions can control the derivatives at the end of the correction~\cite{WeiOptimizedSmoothing}. For longer corrections, iterative recovery mitigates interference by projecting decisions for adjacent symbols onto the boundary conditions and applying the precomputed channel response to the difference between projections.

  \PriorMethods

  Shortening the correction reduces the cost of synthesis but leaves the cost of computing boundary derivatives unchanged. Each positive derivative order still requires a sum over all active subcarriers. In wideband systems, these sums can dominate the cost per symbol.

  \begin{figure*}[!t]
    \centering
    \includegraphics[width=.95\textwidth]{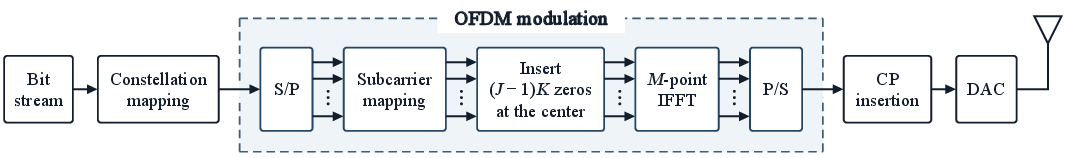}
    \caption{Conventional OFDM transmitter with CP insertion.}
    \label{fig:fig1}
  \end{figure*}

  % Contributions
  We propose smoothed OFDM (S-OFDM) as a transmitter-side alternative to W-OFDM for wideband communications. S-OFDM avoids these sums by reusing the IFFT output and requires no receiver modifications. Our main contributions are as follows.

  \begin{itemize}

    \item We estimate the derivative jumps at symbol boundaries by applying central differences to the separate periodic extensions of adjacent OFDM symbols. Based on central difference, each derivative estimate uses a few IFFT samples, which avoids summations over all active subcarriers.
   
    \item We develop an enhanced algorithm that limits the discontinuities introduced when the smoothing signal ends. We fit the initial and terminal conditions jointly and incorporate the additional basis functions into a precomputed real synthesis matrix. This improves suppression at large frequency offsets without increasing the per-symbol operation count relative to the basic algorithm.

    \item We derive multiplication and addition counts for separate and combined implementations of derivative estimation and signal synthesis. We determine when each implementation costs less. For fixed derivative and accuracy orders and a fixed smoothing length in samples, the additional cost per symbol is independent of the number of active subcarriers. S-OFDM thus shares the favorable scaling of W-OFDM with a fixed roll-off length.

    \item We compare S-OFDM and W-OFDM with and without DFT spreading. We identify cases in which a short correction improves the adjacent channel leakage power ratio (ACLR) in the farther band with fewer multiplications than windowing. We then show how to select the derivative order, smoothing length, and truncation window subject to constraints on leakage in both bands, computational cost, peak-to-average power ratio (PAPR), and BER.

  \end{itemize}

  % Organization
  The rest of this paper is organized as follows. Section~\ref{sec:sec2} presents the OFDM signal model. Section~\ref{sec:sec3} develops S-OFDM using central differences and evaluates its accuracy, computational cost, and link performance. Section~\ref{sec:sec4} introduces terminal constraints and examines the effect of a modified Hann window. Section~\ref{sec:sec5} compares S-OFDM and W-OFDM in terms of ACLR, computational cost, PAPR, and BER. Section~\ref{sec:sec6} extends the comparison to DFT-S-OFDM. Both sections provide guidelines for selecting the smoothing parameters. Section~\ref{sec:sec7} concludes the paper. 
  
  \section{OFDM System Model}\label{sec:sec2}

  Let $T_{\textrm{s}}$ denote the useful symbol duration, excluding the CP, and let $\Delta f=\textrm{1/}T_{\textrm{s}}$ denote the subcarrier spacing. With $K$ active subcarriers, the continuous-time complex baseband signal in the $i$th symbol interval is
  \begin{equation}\label{equ:equ1}
    x_{i}(t)=\sum_{l_{k}\in \mathcal{K}} d_{i,l_{k}}e^{j2\pi \Delta fl_{k}t},0\leq t\leq T_{\textrm{s}}.
  \end{equation}

  The index $l_{k}$ identifies the $k$th active subcarrier in the set $\mathcal{K}=\{l_{1},l_{2},\ldots ,l_{K}\}$, with $k=1,2,\ldots ,K$. The data symbol $d_{i,l_{k}}$ modulates subcarrier $l_{k}$ in interval $i$. For OFDM without DFT spreading, the data symbols are independent and identically distributed.

  Inserting the CP and concatenating the symbols gives the transmitted signal $s(t)$, defined by
  \begin{equation}\label{equ:equ2}
    s(t)\!=\!\!\sum_{i=-\infty }^{\textrm{+}\infty } \!\!\! x_{i}\!\left(\!\left(t\!-\!i\left(T_{\textrm{s}} \!+\! T_{\textrm{cp}}\!\right) \!-\! T_{\textrm{cp}}\right)_{T_{\textrm{s}}}\right)\!R\!\left(t \!-\! i\left(T_{\textrm{s}} \!+\! T_{\textrm{cp}}\right)\right)\!.
  \end{equation}

  The operator $(\cdot )_{T_{\textrm{s}}}$ denotes reduction modulo $T_{\textrm{s}}$, and $T_{\textrm{cp}}$ is the CP duration. The rectangular pulse $R(t)$ confines each term in~\eqref{equ:equ2} to one CP-extended symbol interval and is defined as
  \begin{equation}\label{equ:equ3}
    R(t)=\left\{\begin{array}{@{}ll@{}}\displaystyle 1, & 0\leq t < T_{\textrm{s}}+T_{\textrm{cp}},\\[3pt]\displaystyle 0, & \text{otherwise}.\end{array}\right.
  \end{equation}

  We sample the useful part of symbol $i$ at intervals of $T_{\textrm{samp}}=T_{\textrm{s}}\textrm{/}M$ and extend it periodically into the CP. Using the normalization of an $M$-point inverse DFT (IDFT), we obtain
  \begin{equation}\label{equ:equ4}
    x_{i}(m)=\frac{1}{M}\sum_{l_{k}\in \mathcal{K}} d_{i,l_{k}}e^{j2\pi \frac{l_{k}}{M}m}.
  \end{equation}

  The sample index ranges over $m\in \mathcal{M}=\{-M_{\textrm{cp}},-M_{\textrm{cp}}+1,\ldots 0,\ldots ,M-1\}$. The useful part of $x_{i}(m)$ contains $M$ samples, where $M=JK$ and $J$ is the oversampling factor. The CP spans $M_{\textrm{cp}}$ samples, so $T_{\textrm{cp}}=M_{\textrm{cp}}T_{\textrm{samp}}$. We implement the IDFT with an IFFT.

  In Fig.~\ref{fig:fig1}, the transmitter maps bits to phase-shift keying (PSK) or quadrature amplitude modulation (QAM) symbols. Serial-to-parallel (S/P) conversion groups $K$ symbols into the data vector for interval $i$, $\mathbf{d}_{i}=\left[\begin{matrix}d_{i,l_{1}} & d_{i,l_{2}} & \cdots  & d_{i,l_{K}}\end{matrix}\right]^{\textrm{T}}$. The transmitter maps the entries of $\mathbf{d}_{i}$ to the IFFT bins and inserts $(J-1)K$ zeros between the positive- and negative-frequency components. The IFFT produces the useful part of $x_{i}(m)$. After parallel-to-serial (P/S) conversion and CP insertion, the conventional transmitter passes $x_{i}(m)$ to the digital-to-analog converter (DAC). S-OFDM uses the same IFFT output to smooth the transition between symbols before digital-to-analog conversion.

  \begin{figure*}[!t]
    \centering
    \includegraphics[width=.87\textwidth]{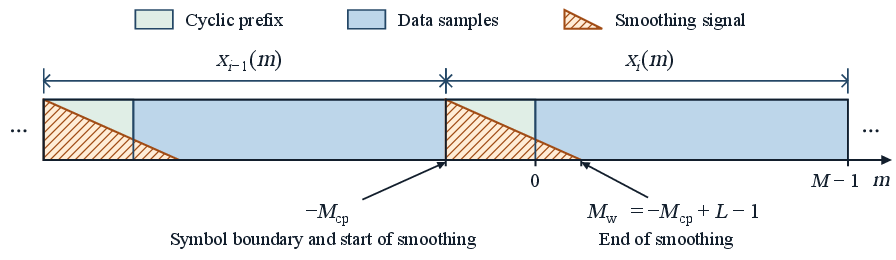}
    \caption{Smoothing intervals and sample indices for two consecutive CP-OFDM symbols.}
    \label{fig:fig2}
  \end{figure*}

  \section{OFDM Signal Smoothing Using Central Differences}\label{sec:sec3}

  Low-interference TD-NC-OFDM uses a short correction but computes its weights from all active subcarriers~\cite{7405731,9956945}. S-OFDM estimates the boundary mismatches from a few samples of each symbol's periodic extension.

  We take the start of the useful part of the current symbol as the time origin. The correction begins at $t=-T_{\textrm{cp}}$, the leading edge of the CP in Fig.~\ref{fig:fig2}. To match the adjacent symbols at this boundary, the ideal smoothing signal $w_{i}(m)$ must satisfy
  \begin{equation}\label{equ:equ5}
    \scalebox{0.94}{$\displaystyle \left.w_{i}^{(n)}(m)\right|_{m=-M_{\textrm{cp}}}=\left.x_{i-1}^{(n)}(m)\right|_{m=M}-\left.x_{i}^{(n)}(m)\right|_{m=-M_{\textrm{cp}}}.$}
  \end{equation}

  Here, $n=0,1,\ldots ,N$, and $(\cdot )_{M}$ denotes reduction modulo $M$. To define the derivatives, we extend the Fourier sum in~\eqref{equ:equ4} to real arguments and differentiate with respect to normalized time $m=t/T_{\textrm{samp}}$. Matching the signal and its derivatives through order $N$ gives $N$-continuity. Equation~\eqref{equ:equ5} states the exact conditions that the sample-based estimates will approximate.

  We first construct the basis functions and then determine their weights from samples near the boundary.

  \subsection{Smoothing Signal Design}\label{sec:sec3.1}

  We confine the correction to a short interval by writing the smoothing signal as
  \begin{equation}\label{equ:equ6}
    w_{i}(m)=\left\{\begin{array}{@{}ll@{}}\displaystyle \sum_{n=0}^{N} b_{i,n}f_{n}(m), & m\in \mathcal{L},\\[3pt]\displaystyle 0, & m\in \mathcal{M}\backslash \mathcal{L}.\end{array}\right.
  \end{equation}

  The smoothing length $L$ is measured in samples and satisfies $0<L<M+M_{\textrm{cp}}$. The last corrected sample in Fig.~\ref{fig:fig2} has index $M_{\textrm{w}}=-M_{\textrm{cp}}+L-1$. The support of $w_{i}(m)$ is therefore $\mathcal{L}=\{-M_{\textrm{cp}},-M_{\textrm{cp}}+1,\ldots ,M_{\textrm{w}}\}$, and the signal vanishes on $\mathcal{M}\backslash \mathcal{L}$. The coefficient $b_{i,n}$ multiplies the basis function $f_{n}(m)$ defined in~\eqref{equ:equ7}.

  \begin{figure*}[!b]
    \normalsize
      \hrule\vspace{2pt}\par
      \begin{equation}\label{equ:equ7}
      f_{n}(m)=\left\{\begin{array}{@{}ll@{}}\displaystyle g_{1}\left(m+M_{\textrm{cp}}+L-1\right)\frac{(j2\pi )^{n}}{M^{n+1}}\sum_{l_{k}\in \mathcal{K}} l_{k}^{n}e^{\frac{j2\pi M_{\textrm{cp}}}{M}l_{k}}e^{\frac{j2\pi }{M}l_{k}m}, & m\in \mathcal{L},\\[3pt]\displaystyle 0, & m\in \mathcal{M}\backslash \mathcal{L}.\end{array}\right.
    \end{equation}

  \end{figure*}

  We evaluate endpoint derivatives by taking one-sided limits from within the smoothing interval. The truncation window $g_{1}(m)$ has support $\{0,1,\ldots ,2L-2\}$ and shapes the spectrum of $w_{i}(m)$. To obtain real basis functions, we evaluate the sum in~\eqref{equ:equ7} over a symmetric set $\bar{\mathcal{K}}$. This choice affects only the synthesis of the correction and leaves the data mapping unchanged.

  \subsection{Estimating Boundary Derivatives}\label{sec:sec3.2}

  The right-hand side of~\eqref{equ:equ5} gives the mismatches from order zero through $N$. Direct differentiation of~\eqref{equ:equ4} multiplies each subcarrier component by $(j2\pi l_{k}/M)^{n}$ and sums the products over the entire allocation. We avoid this sum by applying the same central-difference stencil separately to each symbol and subtracting the estimates.

  We apply the central-difference formulas in~\cite{Fornberg1988} to $\left.x_{i-1}^{(n)}((m)_{M})\right|_{m=M}$ and $\left.x_{i}^{(n)}((m)_{M})\right|_{m=-M_{\textrm{cp}}}$ to obtain
  \begin{equation}\label{equ:equ8}
    \scalebox{0.94}{$\displaystyle \left.x_{i-1}^{(n)}((m)_{M})\right|_{m=M}\approx \sum_{v=-u_{n}}^{u_{n}} \alpha _{n,u_{n},v}x_{i-1}((M+v)_{M}),$}
  \end{equation}
  \begin{equation}\label{equ:equ9}
    \scalebox{0.94}{$\displaystyle \left.x_{i}^{(n)}((m)_{M})\right|_{m=-M_{\textrm{cp}}}\approx \sum_{v=-u_{n}}^{u_{n}} \alpha _{n,u_{n},v}x_{i}((-M_{\textrm{cp}}+v)_{M}).$}
  \end{equation}

  In~\eqref{equ:equ8} and~\eqref{equ:equ9}, $u_{n}$ is the number of samples on each side of the center. For $0\leq n\leq N$, the stencil width satisfies $2u_{n}+1\leq U$, where $U$ is the maximum width over all orders. The width includes the center position even when its weight is zero. The sample at offset $v$ occupies position $(v+u_{n}+1)$ and has weight $\alpha _{n,u_{n},v}$. For $n\geq 1$, the Taylor expansion in the Appendix gives the accuracy order $p$ of the central difference~\cite{Fornberg1988} as
  \begin{equation}\label{equ:equ10}
    p=\left\{\begin{array}{@{}ll@{}}\displaystyle 2u_{n}+2-n, & \textrm{even }n,\\[3pt]\displaystyle 2u_{n}+1-n, & \textrm{odd }n.\end{array}\right.
  \end{equation}

  For even $p>0$,~\eqref{equ:equ10} gives a stencil width $2u_{n}+1$ of $n+p-1$ for even $n\geq 2$ and $n+p$ for odd $n\geq 1$. The width is odd in both cases.

  Algorithms for computing finite-difference weights are given in~\cite{Fornberg1988} and~\cite{Fornberg1996}. Table~\ref{tab:tab5} lists the weights derived in the Appendix for derivative orders 1 through 10 and accuracy orders 2, 4, 6, and 8. For odd $n$, $\alpha _{n,u_{n},-v}=-\alpha _{n,u_{n},v}$ and $\alpha _{n,u_{n},0}=0$. For even $n$, $\alpha _{n,u_{n},-v}=\alpha _{n,u_{n},v}$. Equation~\eqref{equ:equ10} applies only to positive derivative orders. At order zero, the sample itself gives the signal value, so $u_{0}=0$ and $\alpha _{0,0,0}=1$.

  Combining~\eqref{equ:equ8} and~\eqref{equ:equ9} yields the boundary mismatch estimate
  \begin{equation}\label{equ:equ11}
    \Delta \mathbf{x}_{i}=\mathbf{A}_{p}\left(\tilde{\mathbf{x}}_{i-1}-\tilde{\mathbf{x}}_{i}\right)\approx \Delta \mathbf{x}_{i}^{\textrm{true}}.
  \end{equation}

  Each stencil samples the periodic extension of a single symbol and therefore never crosses a discontinuity. The exact mismatch vector is
  \[\resizebox{.985\columnwidth}{!}{$ \Delta \mathbf{x}_{i}^{\textrm{true}}=\left[\begin{matrix}x_{i-1}((M)_{M}) \!-\! x_{i}(-\! M_{\textrm{cp}}) &\!\! \cdots \!\! & x_{i-1}^{(N)}((M)_{M}) \!-\! x_{i}^{(N)}(-\! M_{\textrm{cp}})\end{matrix}\right]^{\textrm{T}}\!\!.$}\]
  For fixed $p$, each odd order shares a stencil width with the next even order. The width increases by two samples between successive pairs. Hence $V=\max_{0\leq n\leq N}\{u_{n}\}=u_{N}$. With $u_{0}=0$, the maximum width $U=2V+1$ is
  \begin{equation}\label{equ:equ12}
    U=\left\{\begin{array}{@{}ll@{}}\displaystyle 1, & N=0,\\[3pt]\displaystyle N+p-1, & N\geq 2\,\&\,\textrm{even }N,\\[3pt]\displaystyle N+p, & N\geq 1\,\&\,\textrm{odd }N.\end{array}\right.
  \end{equation}

  By linearity, we can subtract corresponding samples before applying the weights in~\eqref{equ:equ11}. We center each shorter stencil within the common width $U$ and pad it with zeros. The entry in row $n+1$ and column $v+V+1$ of the $(N+1)\times U$ matrix $\mathbf{A}_{p}$ is
  \begin{equation}\label{equ:equ13}
    \left\{\mathbf{A}_{p}\right\}_{n+1,v+V+1}=\left\{\begin{array}{@{}ll@{}}\displaystyle \alpha _{n,u_{n},v}, & \left|v\right|\leq u_{n},\\[3pt]\displaystyle 0, & u_{n}<\left|v\right|\leq V.\end{array}\right.
  \end{equation}

  The two $U\times 1$ vectors contain samples at offsets $-V,\ldots,V$ from the end of the preceding symbol and the start of the current CP, respectively. The indices wrap around each symbol's periodic extension. For $N=0$, only the center sample remains, with $x_{i-1}(M)=x_{i-1}(0)$ by periodicity. The sample vectors are
  \begin{equation}\label{equ:equ14}
    \tilde{\mathbf{x}}_{i-1}=\left[\begin{matrix}x_{i-1}\left(M-V\right) & \cdots & x_{i-1}\left(V\right)\end{matrix}\right]^{\textrm{T}},
  \end{equation}
  \begin{equation}\label{equ:equ15}
    \tilde{\mathbf{x}}_{i}=\left[\begin{matrix}x_{i}\left(\left(-M_{\textrm{cp}}-V\right)_{M}\right) & \cdots  & x_{i}\left(\left(-M_{\textrm{cp}}+V\right)_{M}\right)\end{matrix}\right]^{\textrm{T}}.
  \end{equation}

  If $\mathbf{P}_{f}$ is invertible, substituting~\eqref{equ:equ6} into~\eqref{equ:equ5} and using the estimate in~\eqref{equ:equ11} gives the weights
  \begin{equation}\label{equ:equ16}
    \mathbf{b}_{i}=\mathbf{P}_{f}^{-1}\Delta \mathbf{x}_{i}.
  \end{equation}

  \begin{figure*}[!t]
    \centering
    \includegraphics[width=.94\textwidth]{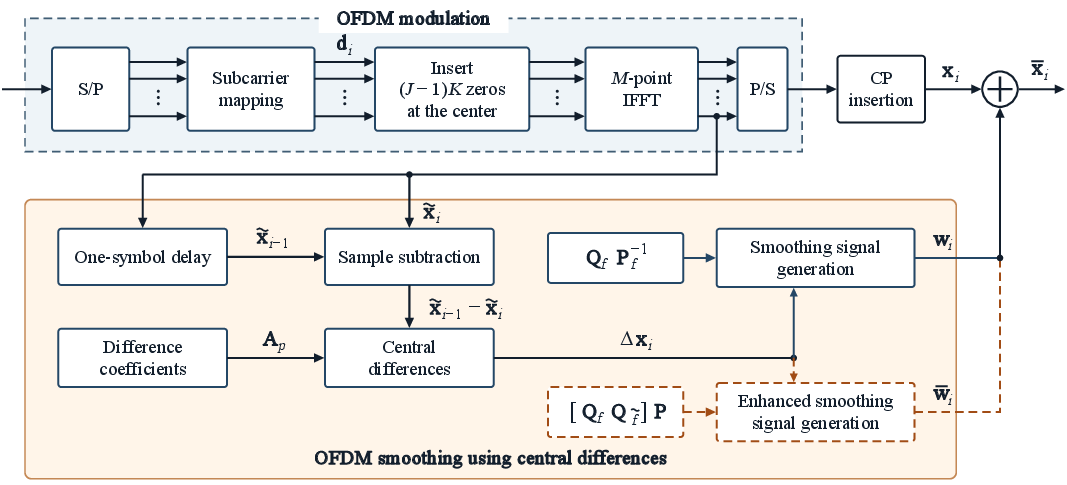}
    \caption{S-OFDM transmitter. The solid and dashed synthesis paths correspond to Algorithms~\ref{alg:alg1} and~\ref{alg:alg2}, respectively. Only one correction is added to each symbol.}
    \label{fig:fig3}
  \end{figure*}

  The $(N+1)\times (N+1)$ matrix $\mathbf{P}_{f}$ collects the basis functions and their derivatives at the symbol boundary and is given by
  \begin{equation}\label{equ:equ17}
    \scalebox{0.94}{$\displaystyle \mathbf{P}_{f}=\left[\begin{matrix}f_{0}(-M_{\textrm{cp}}) & f_{1}(-M_{\textrm{cp}}) & \cdots  & f_{N}(-M_{\textrm{cp}})\\f_{0}^{(1)}(-M_{\textrm{cp}}) & f_{1}^{(1)}(-M_{\textrm{cp}}) & \cdots  & f_{N}^{(1)}(-M_{\textrm{cp}})\\\vdots  & \vdots  &  & \vdots \\f_{0}^{(N)}(-M_{\textrm{cp}}) & f_{1}^{(N)}(-M_{\textrm{cp}}) & \cdots  & f_{N}^{(N)}(-M_{\textrm{cp}})\end{matrix}\right].$}
  \end{equation}

  At $m=-M_{\textrm{cp}}$, assume that $g_{1}(L-1)\ne 0$ and that the basis functions use at least $N+1$ distinct, equally weighted frequencies. By the product rule, $\mathbf{P}_{f}$ factors into a lower triangular matrix of window derivatives and a matrix of unwindowed derivatives. The diagonal entries of the first factor are $g_{1}(L-1)$. With $V_{rk}=(j2\pi l_{k}/M)^{r}$ for $0\leq r\leq N$, the second factor is $M^{-1}\mathbf{V}\mathbf{V}^{H}\textrm{diag}((-1)^{r})$. The distinct frequencies give $\mathbf{V}$ full row rank, which establishes the invertibility of the matrix in~\eqref{equ:equ17}. This argument provides no bound on its condition number. The resulting smoothing signal is
  \begin{equation}\label{equ:equ18}
    \mathbf{w}_{i}=\mathbf{Q}_{f}\mathbf{P}_{f}^{-1}\mathbf{A}_{p}\left(\tilde{\mathbf{x}}_{i-1}-\tilde{\mathbf{x}}_{i}\right).
  \end{equation}

  Let $\mathbf{e}_{i}=\Delta \mathbf{x}_{i}^{\textrm{true}}-\Delta \mathbf{x}_{i}$. Even an exact solution of~\eqref{equ:equ16} leaves a residual mismatch $\mathbf{e}_{i}$ at the start of the smoothing interval. The correction differs from its exact-derivative counterpart by $-\mathbf{Q}_{f}\mathbf{P}_{f}^{-1}\mathbf{e}_{i}$. The norm of this difference is bounded by $\Vert \mathbf{Q}_{f}\mathbf{P}_{f}^{-1}\Vert _{2}\Vert \mathbf{e}_{i}\Vert _{2}$. The synthesis matrix can therefore amplify the derivative estimation error. Sampling the basis functions $f_{n}(m)$ over the smoothing interval gives the $L\times (N+1)$ matrix $\mathbf{Q}_{f}$, defined by
  {\setlength{\arraycolsep}{3pt}
    \begin{equation}\label{equ:equ19}
      \mathbf{Q}_{f} \!=\! \left[\begin{matrix}f_{0}(-M_{\textrm{cp}}) & f_{1}(-M_{\textrm{cp}}) & \cdots  & f_{N}(-M_{\textrm{cp}})\\f_{0}(-M_{\textrm{cp}}\!+\!1) & f_{1}(-M_{\textrm{cp}}\!+\!1) & \cdots  & f_{N}(-M_{\textrm{cp}}\!+\!1)\\\vdots  & \vdots  &  & \vdots \\f_{0}(M_{\textrm{w}}) & f_{1}(M_{\textrm{w}}) & \cdots  & f_{N}(M_{\textrm{w}})\end{matrix}\right].
  \end{equation}}

  Equation~\eqref{equ:equ18} gives the $L$ samples of the correction shown in Fig.~\ref{fig:fig2}. We use the same symbol for the zero-padded vector. Adding this vector to the CP-extended symbol gives
  \begin{equation}\label{equ:equ20}
    \bar{\mathbf{x}}_{i}=\mathbf{x}_{i}+\mathbf{w}_{i}.
  \end{equation}

  The solid path in Fig.~\ref{fig:fig3} implements Algorithm~\ref{alg:alg1}. The transmitter stores the boundary samples of the preceding symbol for one symbol period. It subtracts the corresponding samples of the current symbol before applying the central-difference weights.

  \AlgorithmOne

  A real synthesis matrix reduces the number of operations on complex samples. To construct real basis functions $f_{n}(m)$, consider the baseband allocation $\mathcal{K}_{0}=\left\{-K/2,\ldots ,0,\ldots ,K/2-1\right\}$. For an even number of subcarriers, we use the symmetric subset $\bar{\mathcal{K}}=\{\pm 1,\ldots ,\pm (K/2-1)\}\subset \mathcal{K}_{0}$ for synthesis. With a real truncation window $g_{1}(m)$, the positive- and negative-frequency terms form conjugate pairs, so $f_{n}(m)$ is real. If the second basis in Section~\ref{sec:sec4} uses the same symmetric set and a real window, $\mathbf{Q}_{f}$, $\mathbf{Q}_{\tilde{f}}$, $\mathbf{P}_{f}^{-1}$, and $\mathbf{P}$ are all real. The data can still occupy both DC and the negative-frequency edge of the allocation.

  \subsection{Performance Evaluation}\label{sec:sec3.3}

  We first examine how errors in the derivative estimates of Algorithm~\ref{alg:alg1} affect the power spectral density (PSD) and ACLR. We then compare arithmetic cost, PAPR, and BER against conventional OFDM (labeled Original OFDM in the figures), W-OFDM, NC-OFDM, and low-interference TD-NC-OFDM.

  \subsubsection{Simulation Parameters}\label{sec:sec3.3.1}

  We simulate a 2~GHz link with 16-QAM on $K=256$ active subcarriers. Their indices are $\mathcal{K}=\{-128,-127,\ldots ,127\}$. The useful symbol duration is $T_{\textrm{s}}=1/15$~ms. An IFFT length of $M=2048$ gives an oversampling factor of $J=8$, a sampling interval of $T_{\textrm{samp}}=T_{\textrm{s}}/2048$, and a sampling rate of 30.72~MHz. The CP spans $M_{\textrm{cp}}=144$ samples. We measure multisymbol PAPR over 10 consecutive symbols and estimate the PSD using Welch's method with a 2048-sample Hann window and a 512-sample overlap. 

  We use the W-OFDM window in IEEE Std 802.11~\cite[pp.~3347--3349]{10979691} and~\cite[pp.~123--125]{prasad2004ofdm}. Each roll-off interval spans $L_{\rm ro}$ samples. The CP and cyclic suffix each span $(M_{\textrm{cp}}+L_{\rm ro})/2$ samples, leaving a net extension of $M_{\textrm{cp}}$ samples after overlap. The S-OFDM smoothing length is $L$ and the low-interference TD-NC-OFDM correction length is $L_{\rm w}$. For comparisons at equal lengths, we set $L_{\rm w}=L$. Both schemes use a Hann truncation window unless otherwise stated.

  All BER simulations assume perfect synchronization and channel knowledge. The receiver removes the CP, takes an FFT, applies single-tap ZF equalization, and makes hard decisions before bit demapping. We use the same receiver for NC-OFDM to isolate the effect of residual interference. Table~\ref{tab:tab1} reports the cost of the iterative receiver in the original study.

  \subsubsection{Estimation Error}\label{sec:sec3.3.2}

  Let $\boldsymbol{\varepsilon }=[\varepsilon _{0},\ldots ,\varepsilon _{N}]^{\textrm{T}}$ collect the mean relative errors in the estimated boundary mismatches. For derivative order $n$, we define its entry $\varepsilon _{n}$ as
  \begin{equation}\label{equ:equ21}
    \varepsilon _{n}=\frac{1}{|\mathcal{I}_{n}|}\sum_{i\in \mathcal{I}_{n}} \frac{|e_{i,n}|}{|\Delta x_{i,n}^{\textrm{true}}|},\;n=0,\ldots ,N.
  \end{equation}

  At boundary $i$, $\Delta \mathbf{x}_{i}^{\textrm{true}}$ and $\Delta \mathbf{x}_{i}$ are the exact and estimated mismatch vectors. Their entries at position $n+1$ are $\Delta x_{i,n}^{\textrm{true}}$ and $\Delta x_{i,n}$, respectively, with error $e_{i,n}=\Delta x_{i,n}^{\textrm{true}}-\Delta x_{i,n}$. The case $n=0$ corresponds to the signal value. The set $\mathcal{I}_{n}$ includes only boundaries $i$ for which $\Delta x_{i,n}^{\textrm{true}}\ne 0$. We average over these $|\mathcal{I}_{n}|$ boundaries. When the exact mismatch is zero, only the absolute error $|e_{i,n}|$ is meaningful.

  Table~\ref{tab:tab2} reports the mean relative error for each derivative order $n$ and accuracy order $p$ over $|\mathcal{I}_{n}|=10^{8}$ valid boundaries. Direct subtraction gives $\varepsilon_{0}=0$ at $n=0$. For $n\geq 1$, raising $p$ reduces the error at each fixed $n$. The errors range from 0.0104 to 0.0688 at $p=2$ and from $1.9067\times 10^{-4}$ to $3.4\times 10^{-3}$ at $p=4$. The corresponding ranges are $1.5090\times 10^{-6}$ to $1.5252\times 10^{-4}$ at $p=6$ and $1.0931\times 10^{-7}$ to $6.3310\times 10^{-6}$ at $p=8$. The error varies nonmonotonically with derivative order, but remains below $1.53\times 10^{-4}$ for all tabulated orders at $p\geq 6$. We compare the spectra at $p=4$ and $p=6$ to see how much of this reduction translates into lower sidelobes.

  \ApproximationErrors

  \subsubsection{PSD and ACLR}\label{sec:sec3.3.3}

\begin{figure}[!tbp]
    \centering
    \includegraphics[width=.96\linewidth]{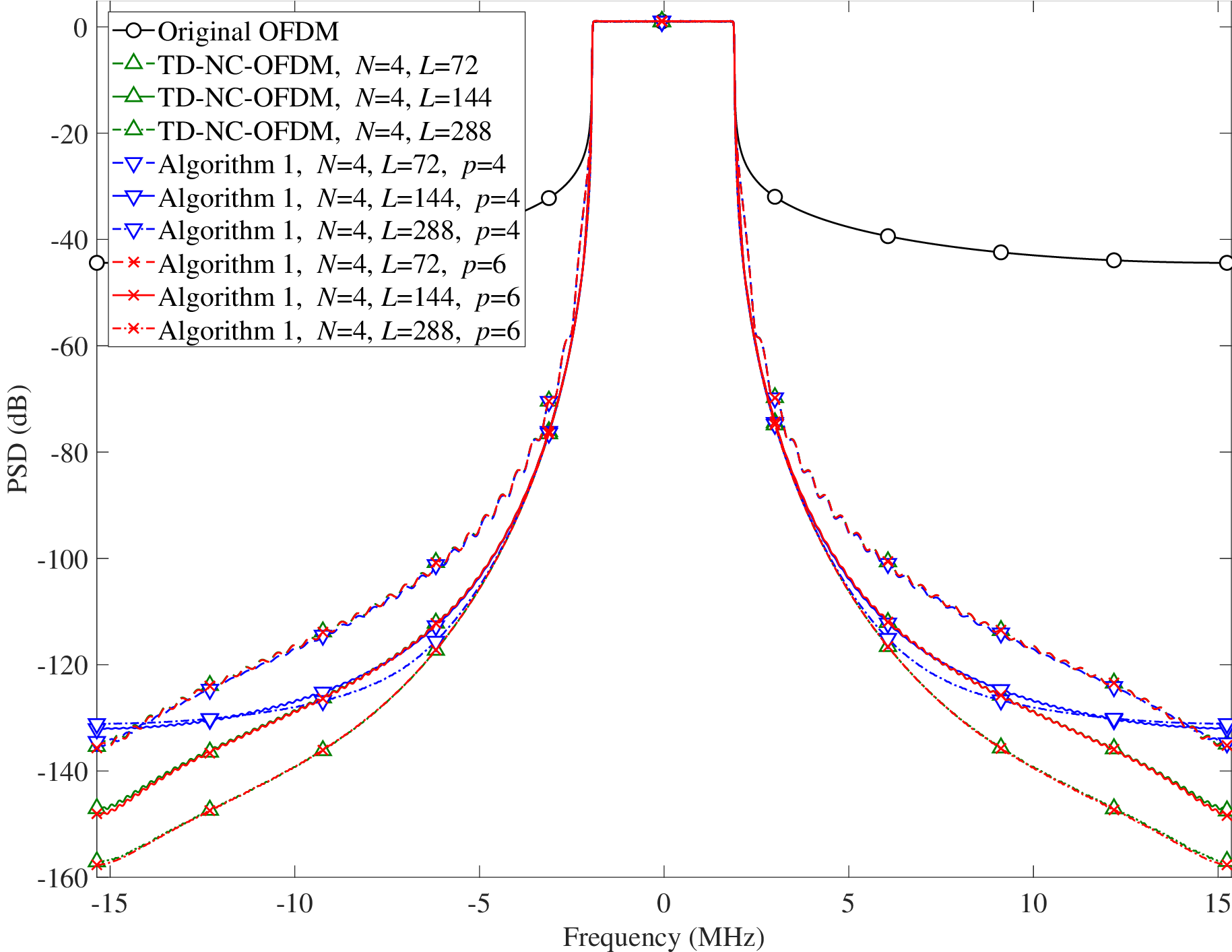}
    \caption{PSD for Algorithm~\ref{alg:alg1} at different accuracy orders ($N=4$).}
    \label{fig:fig4}
  \end{figure}

  Fig.~\ref{fig:fig4} compares Algorithm~\ref{alg:alg1} with low-interference TD-NC-OFDM using exact derivatives for $N=4$, $p=4,6$, and $L=72,144,288$. Smoothing reduces the out-of-band PSD relative to conventional OFDM in every case. At $L=72$, both $p=4$ and $p=6$ closely reproduce the reference spectrum. At 144 and 288 samples, the spectral tails flatten for $p=4$ but retain the reference slope for $p=6$. The difference between the two accuracy orders is thus most apparent for longer corrections.

\begin{figure}[!tbp]
    \centering
    \includegraphics[width=.96\linewidth]{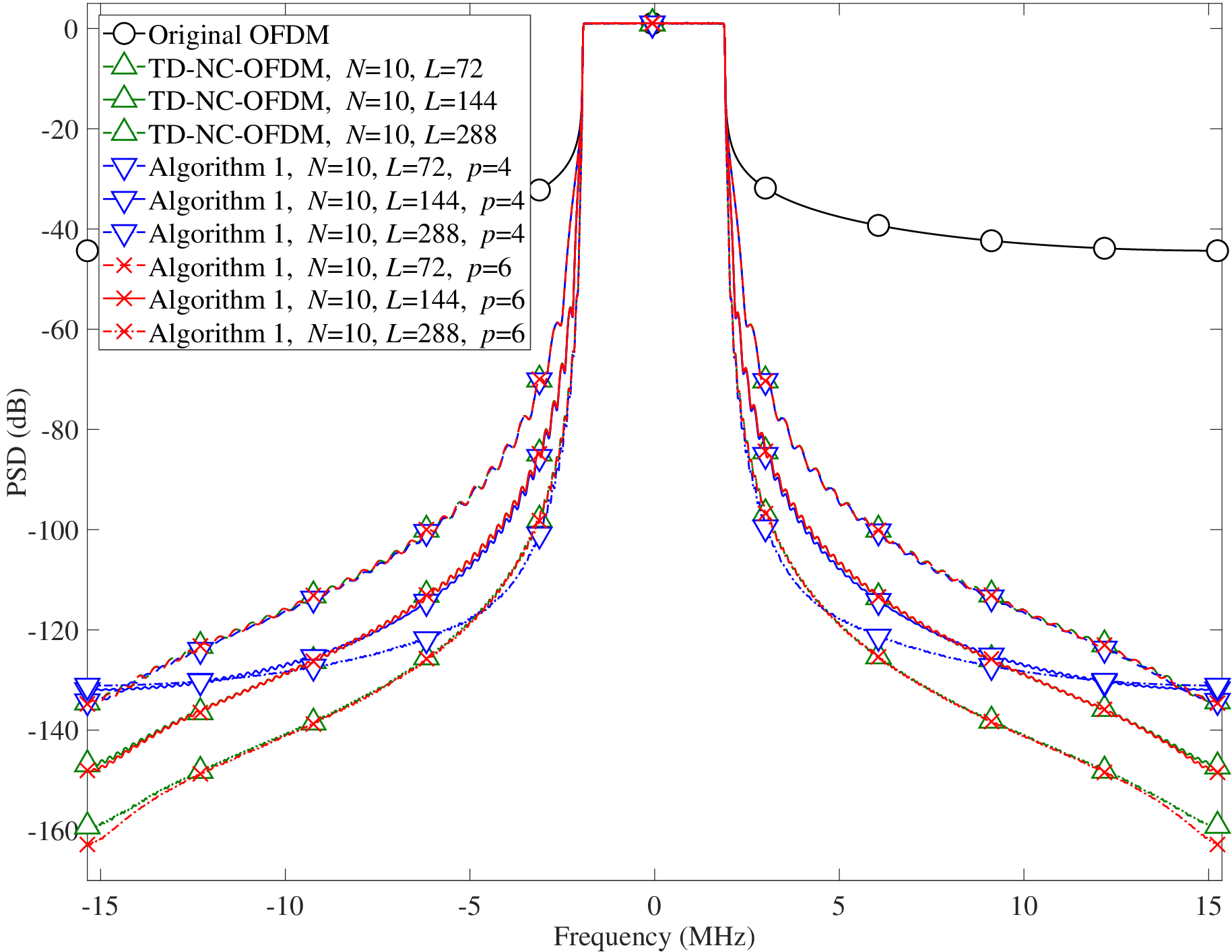}
    \caption{PSD for Algorithm~\ref{alg:alg1} at different accuracy orders ($N=10$).}
    \label{fig:fig5}
  \end{figure}

  At $N=10$ (Fig.~\ref{fig:fig5}), the same pattern persists. As in Fig.~\ref{fig:fig4}, the discrepancy between $p=4$ and the exact-derivative reference becomes visible at large frequency offsets for $L=144,288$. With $p=6$, Algorithm~\ref{alg:alg1} closely follows the reference spectrum at every length tested. We use $p=6$ in the remaining simulations unless stated otherwise.

\begin{figure}[!tbp]
    \centering
    \includegraphics[width=.96\linewidth]{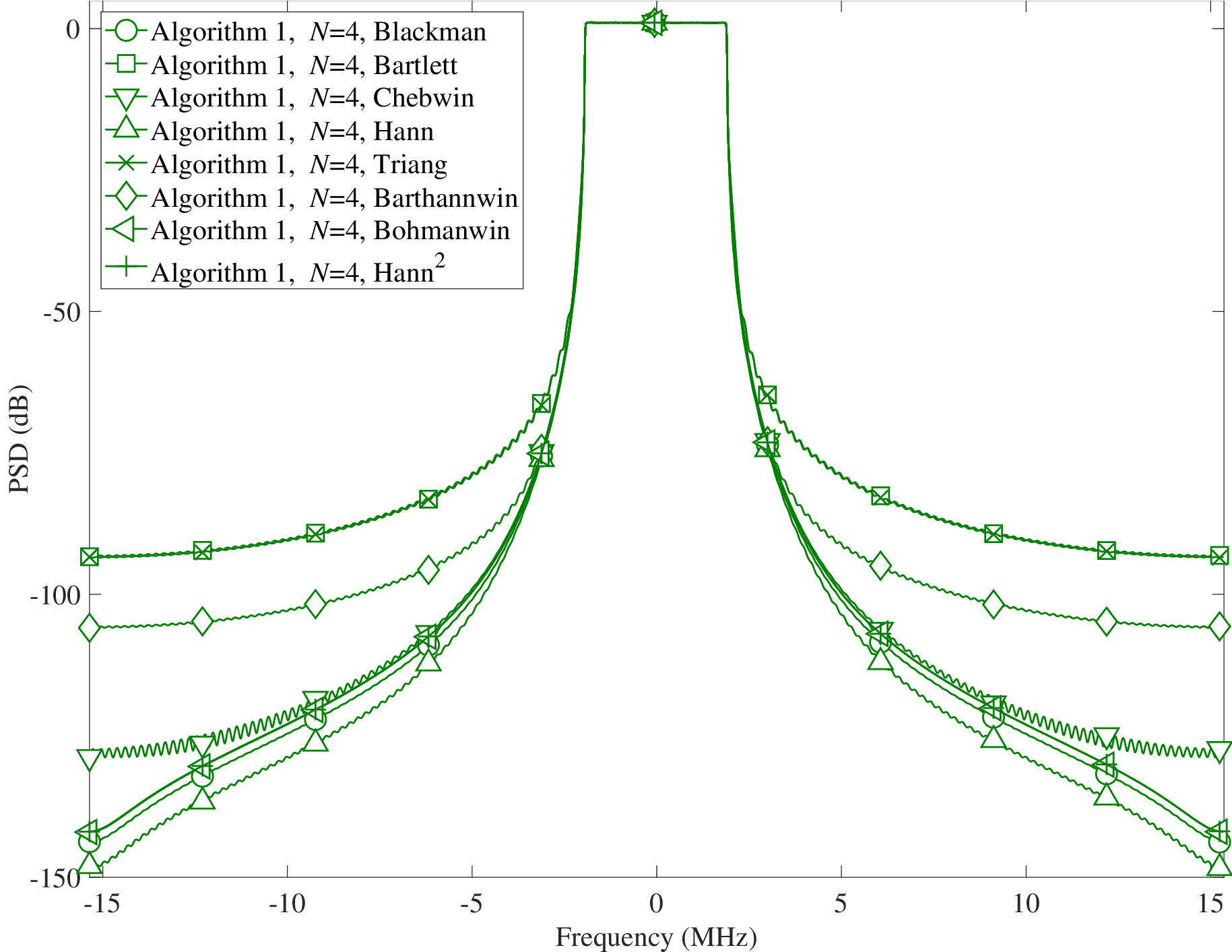}
    \caption{PSD for Algorithm~\ref{alg:alg1} with different truncation windows ($N=4$, $p=6$, $L=144$).}
    \label{fig:fig6}
  \end{figure}

\begin{figure}[!tbp]
    \centering
    \includegraphics[width=.96\linewidth]{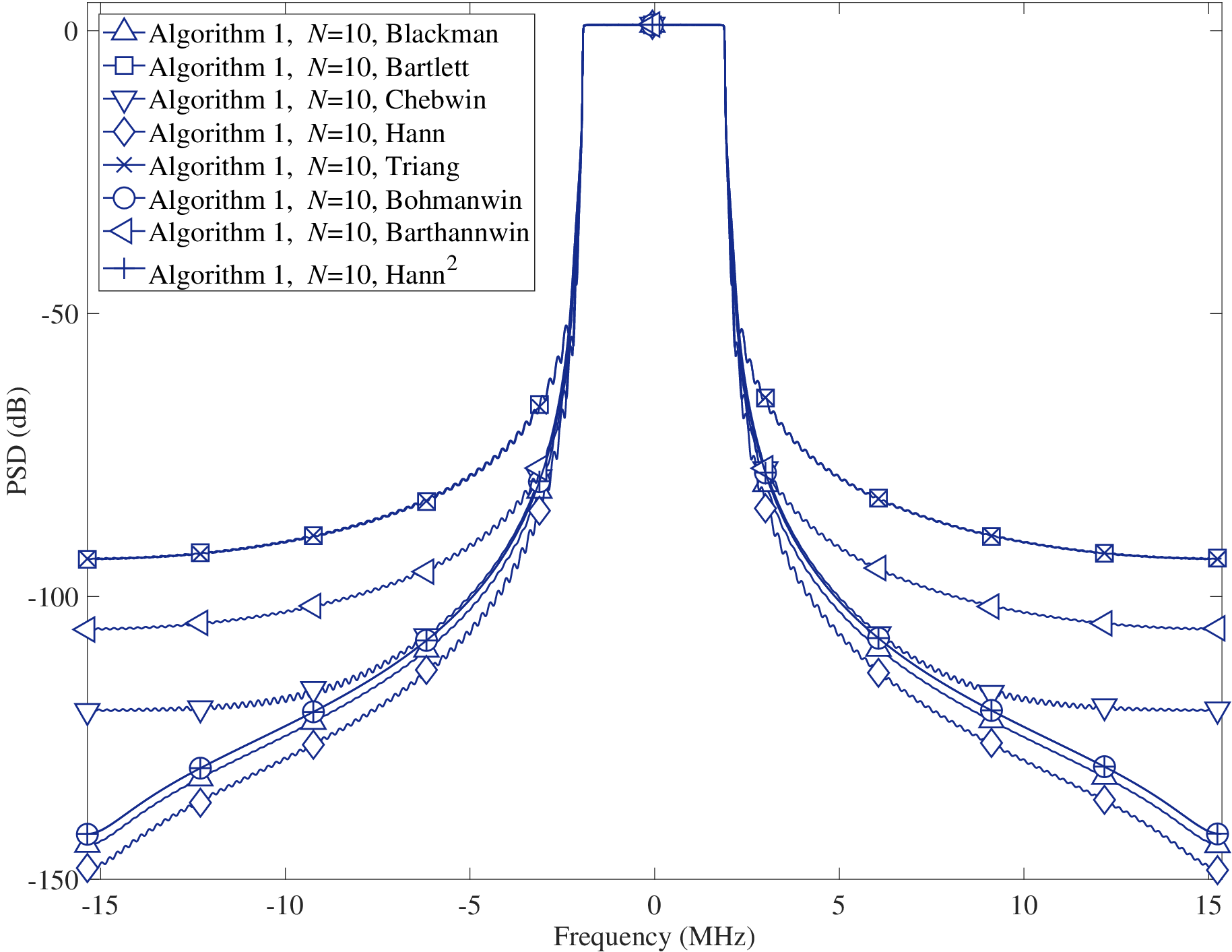}
    \caption{PSD for Algorithm~\ref{alg:alg1} with different truncation windows ($N=10$, $p=6$, $L=144$).}
    \label{fig:fig7}
  \end{figure}

  To isolate the effect of the truncation window $g_{1}(m)$ in Algorithm~\ref{alg:alg1}, we hold the smoothing length fixed. Figs.~\ref{fig:fig6} and~\ref{fig:fig7} compare the resulting spectra at $N=4$ and $N=10$, respectively.

  In Fig.~\ref{fig:fig6}, at $p=6$, $L=144$, and $N=4$, the Hann, Blackman, Bohman, and squared Hann windows suppress sidelobes over much of the plotted frequency range. The Bartlett and triangular (Triang) windows give a higher PSD at large offsets. At both frequency extremes, the Chebyshev curve approaches $-128$~dB, above the Hann curve. Even for windows of equal length with the same endpoint values, the shape of the taper affects the spectral tails.

  At $N=10$ (Fig.~\ref{fig:fig7}), the PSD with a Hann window falls to about $-148$~dB at both frequency extremes. The Blackman, Bohman, and squared Hann windows give similar results. The Bartlett, Triang, and Barthann windows yield higher PSDs at large offsets. We use the Hann window as the reference in the comparisons that follow.

  The Hann window also limits continuity at the end of the correction. Let $s$ denote the distance to a zero endpoint of the continuous window. A Taylor expansion of the cosine gives a window amplitude of $O(s^{2})$ near that endpoint. For a smooth unwindowed basis function, the product and its first derivative vanish there, but its second derivative can be nonzero. Matching more derivatives at the symbol boundary in Algorithm~\ref{alg:alg1} therefore need not improve continuity at the other end of the correction.

\begin{figure}[!tbp]
    \centering
    \includegraphics[width=.96\linewidth]{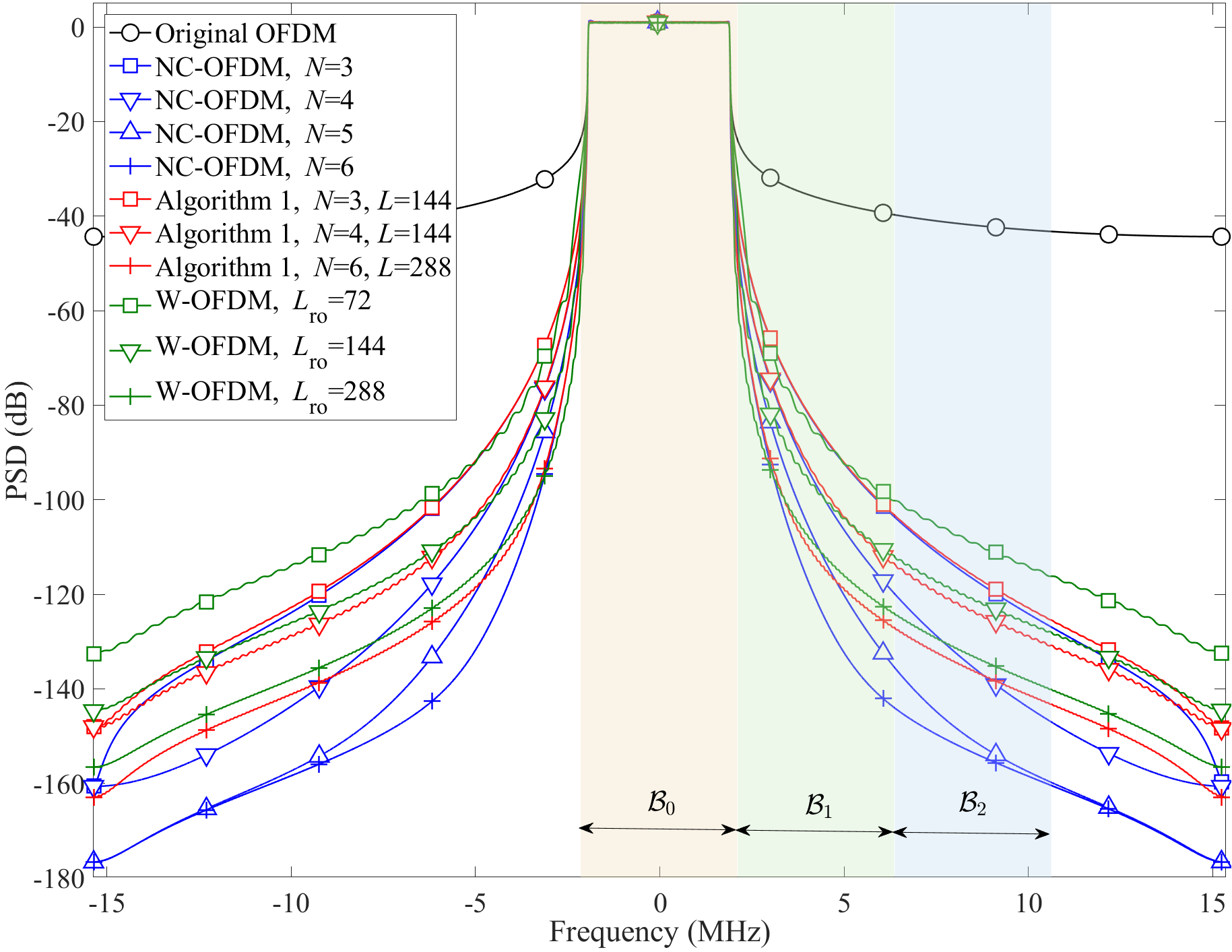}
    \caption{PSDs of Algorithm~\ref{alg:alg1} and the reference waveforms. The shaded regions indicate the ACLR integration bands.}
    \label{fig:fig8}
  \end{figure}

  Fig.~\ref{fig:fig8} compares conventional OFDM, W-OFDM, NC-OFDM, and Algorithm~\ref{alg:alg1}. At $(N,L)=(3,144)$, the spectrum of Algorithm~\ref{alg:alg1} closely follows that of NC-OFDM at the same order. At $N=4$ and $L=144$, Algorithm~\ref{alg:alg1} yields a higher PSD at some large offsets. Both $N$ and $L$ vary across the plotted configurations. Because the spectra cross, the ranking at a single frequency can differ from the ranking over an entire band. We therefore compare the average PSDs in the main band $\mathcal{B}_{0}$ and adjacent band $\mathcal{B}_{r}$ using the ACLR in decibels, defined as
  \begin{equation}\label{equ:equ22}
    \textrm{ACLR}=10\log_{10}\left(\frac{\dfrac{1}{|\mathcal{B}_{0}|}\int_{f\in \mathcal{B}_{0}} P(f)df}{\dfrac{1}{|\mathcal{B}_{r}|}\int_{f\in \mathcal{B}_{r}} P(f)df}\right).
  \end{equation}

  Here, $|\mathcal{B}_{0}|$ denotes the main-band width and $P(f)$ the PSD at frequency $f$. A higher ACLR indicates less leakage relative to the main band. We use the nominal 5~MHz channel and 15~kHz spacing in 3GPP TS 38.101-1~\cite{TS38101V18111} as a reference. The integration band contains 256 data bins and 14 guard bins on each side, or 284 bins in $\mathcal{B}_{0}=\{-142\Delta f,\ldots ,0,\ldots ,141\Delta f\}$ with $\Delta f=15$~kHz. Data and guard bins account for 90.14\% and 9.86\% of the band, respectively. The integration bandwidth is $284\Delta f=4.26$~MHz, of which 3.84~MHz carries data.

  On the positive-frequency side of Fig.~\ref{fig:fig8}, $r=1$ and $2$ index the nearer and farther adjacent bands, $\mathcal{B}_{1}$ and $\mathcal{B}_{2}$, respectively. These contiguous bands have the same width as $\mathcal{B}_{0}$, so~\eqref{equ:equ22} also gives the ratio of integrated powers in decibels. The resulting ACLRs characterize the linear baseband waveforms and do not establish transmitter compliance.

\begin{figure}[!tbp]
    \centering
    \includegraphics[width=.96\linewidth]{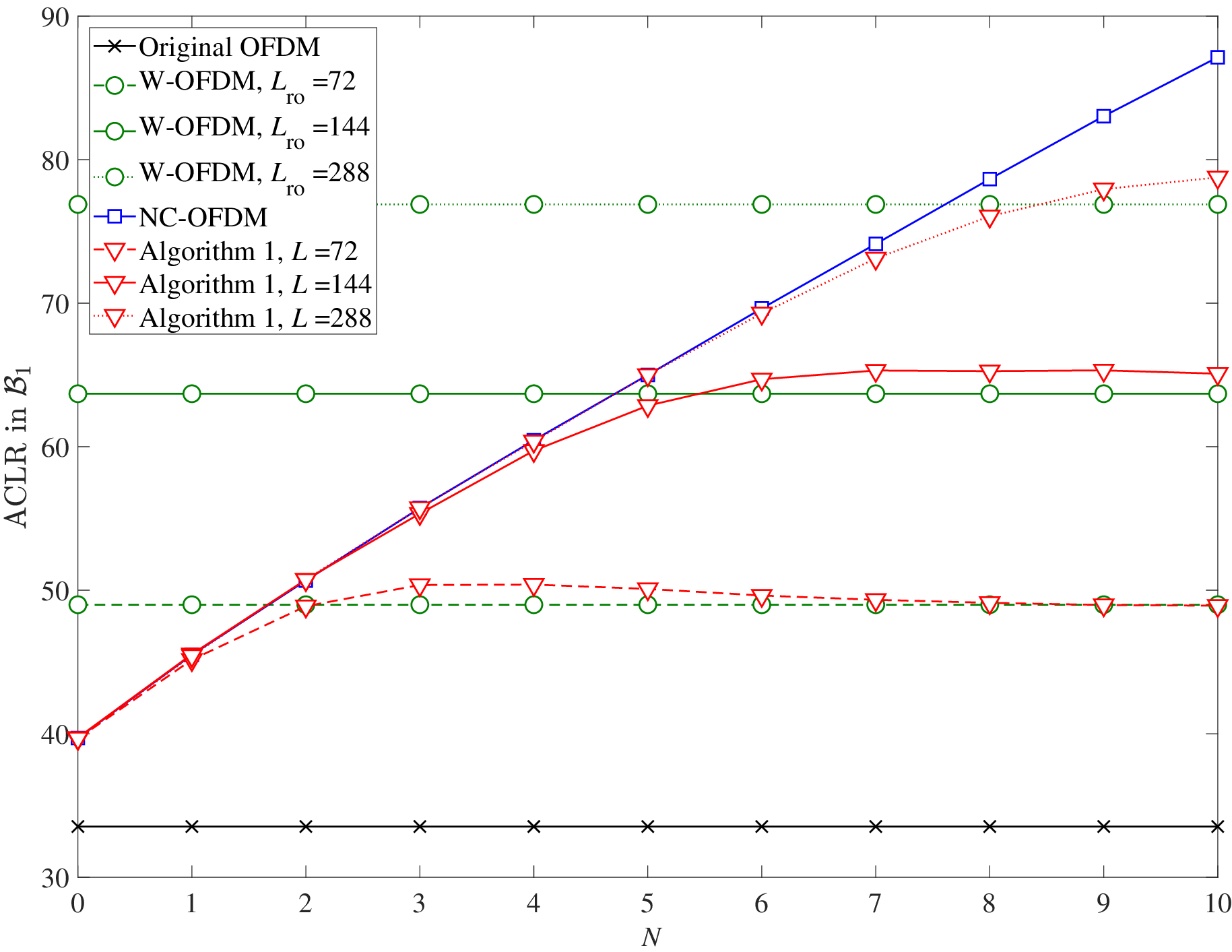}
    \caption{ACLR for Algorithm~\ref{alg:alg1} and the reference waveforms in the nearer adjacent band $\mathcal{B}_{1}$.}
    \label{fig:fig9}
  \end{figure}

  In the nearer band $\mathcal{B}_{1}$ (Fig.~\ref{fig:fig9}), the ACLR is about 33.5~dB for conventional OFDM and 49, 64, and 77~dB for W-OFDM at $L_{\rm ro}=72,144,288$, respectively. For Algorithm~\ref{alg:alg1}, the gain from increasing $N$ depends on the smoothing length. At $L=72$, ACLR peaks near 51~dB at low to intermediate orders and then approaches 49~dB. Orders $N\geq 2$ give results comparable to W-OFDM at $L_{\rm ro}=72$. At $L=144$, orders 5 and 6 approach the W-OFDM result for $L_{\rm ro}=144$, and ACLR approaches 65~dB at higher orders. At $L=288$, the gains persist over a wider range of orders. Algorithm~\ref{alg:alg1} nearly matches W-OFDM at $L_{\rm ro}=288$ for $N=8$ and reaches 78--79~dB at orders 9 and 10. NC-OFDM reaches about 87~dB at $N=10$. Once the smoothing length limits ACLR in $\mathcal{B}_{1}$, increasing $N$ adds cost with little benefit.

\begin{figure}[!tbp]
    \centering
    \includegraphics[width=.96\linewidth]{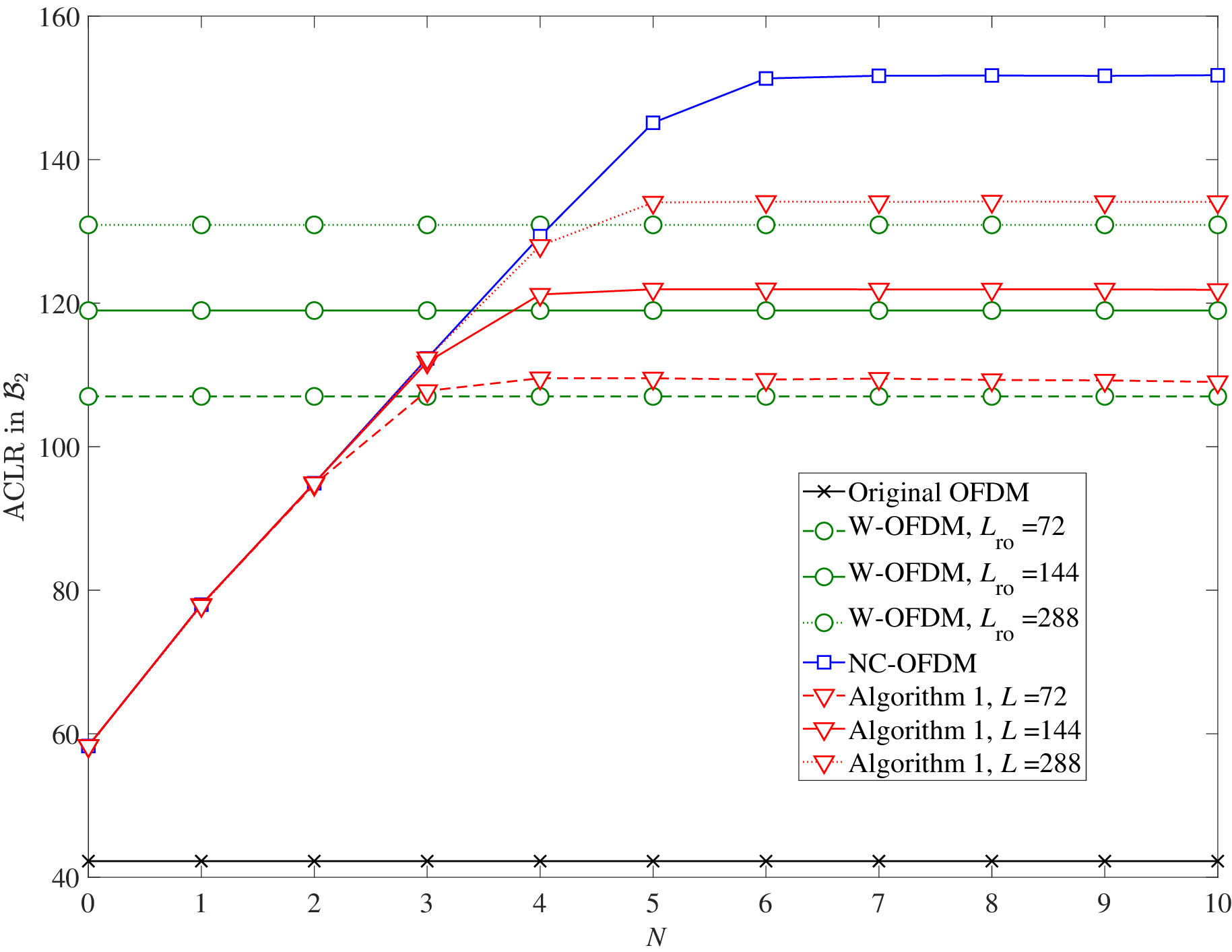}
    \caption{ACLR for Algorithm~\ref{alg:alg1} and the reference waveforms in the farther adjacent band $\mathcal{B}_{2}$.}
    \label{fig:fig10}
  \end{figure}

  In the farther band $\mathcal{B}_{2}$ (Fig.~\ref{fig:fig10}), conventional OFDM achieves about 42~dB, and W-OFDM achieves 107, 119, and 131~dB at the three roll-off lengths. The ACLR of Algorithm~\ref{alg:alg1} levels off at lower orders than in Fig.~\ref{fig:fig9}. For $L=72$, it reaches 108~dB at $N=3$, close to W-OFDM at $L_{\rm ro}=72$, and then approaches 109~dB. For $L=144$, it reaches 121~dB at $N=4$ and approaches 122~dB at higher orders. At $L=288$ and $N=4$, the ACLR is about 128~dB, slightly below that of W-OFDM at $L_{\rm ro}=288$. For $N\geq 5$, it reaches about 134~dB, roughly 3~dB above that reference. NC-OFDM approaches 152~dB for $N\geq 6$. Because~\eqref{equ:equ22} integrates the PSD over each band separately, the far-out spectral decay in Fig.~\ref{fig:fig8} alone cannot predict the near-band ranking in Fig.~\ref{fig:fig9}.

  \subsubsection{Computational Complexity}\label{sec:sec3.3.4}

  Table~\ref{tab:tab1} compares methods by the order of their additional complex multiplication counts. To distinguish the transmitter implementations used in the simulations, we now count real multiplications and additions separately. We exclude the common modulation chain, including the IFFT, and report setup costs separately. A complex product requires four real multiplications and two real additions. Multiplying a complex sample by a real weight requires two real multiplications. A complex sum requires two real additions, or one if one operand is real. We count divisions as multiplications and subtractions as additions. These counts exclude memory access and data movement.

  W-OFDM applies a real window to both ends of each symbol. Each roll-off spans $L_{\rm ro}$ samples ($L_{\rm ro}=\beta M$ for a raised-cosine window with roll-off factor $\beta$). The two tapers require $2L_{\rm ro}$ real-by-complex products, and overlap-add requires $L_{\rm ro}$ complex additions. The numbers of real multiplications and additions per symbol are
  \begin{equation}\label{equ:equ23}
    C_{\textrm{mul,W-OFDM}}=4L_{\rm ro},
  \end{equation}
  \begin{equation}\label{equ:equ24}
    C_{\textrm{add,W-OFDM}}=2L_{\rm ro}.
  \end{equation}

  The direct NC-OFDM precoder in~\cite{4753946} computes two dense matrix--vector products and adds the results. The corresponding numbers of real multiplications and additions are
  \begin{equation}\label{equ:equ25}
    C_{\textrm{mul,NC-OFDM}}=8K^{2},
  \end{equation}
  \begin{equation}\label{equ:equ26}
    C_{\textrm{add,NC-OFDM}}=8K^{2}-2K.
  \end{equation}

  For low-interference TD-NC-OFDM, let $L_{\rm w}$ denote the correction length in samples~\cite{7405731}. With the fixed matrices precomputed, the real operation counts per symbol are
  \begin{equation}\label{equ:equ27}
    C_{\textrm{mul,TD-NC-OFDM}}=8NK+4(N+1)L_{\rm w},
  \end{equation}
  \begin{equation}\label{equ:equ28}
    C_{\textrm{add,TD-NC-OFDM}}=8NK+4(N+1)L_{\rm w}-2(N-1).
  \end{equation}

  The dense precoder in~\eqref{equ:equ25} and~\eqref{equ:equ26} has quadratic cost in the number of active subcarriers. Factored precoders reduce this cost, as shown in Table~\ref{tab:tab1}. For TD-NC-OFDM, shortening the correction in~\eqref{equ:equ27} and~\eqref{equ:equ28} reduces the synthesis cost, but the derivative sums still scale linearly with the allocation size for any positive order.

  The order of matrix multiplication in~\eqref{equ:equ18} determines how much work Algorithm~\ref{alg:alg1} performs per symbol. Computing the products separately exploits the sparsity of the central-difference matrix. Combining the fixed matrices before transmission eliminates one matrix--vector product but loses that sparsity.

  \textit{Implementation~1 (separate products).} For each symbol, we compute $\left(\mathbf{Q}_{f}\mathbf{P}_{f}^{-1}\right)\left(\mathbf{A}_{p}\left(\tilde{\mathbf{x}}_{i-1}-\tilde{\mathbf{x}}_{i}\right)\right)$.

  We subtract the two length-$U$ sample vectors once and reuse the differences for all derivative orders. For $n=0$, we simply copy the center difference. An odd-order stencil has $n+p$ positions and a zero center weight. An even-order stencil with $n\geq 2$ has $n+p-1$ positions, all with nonzero weights. Counting symmetric terms separately gives $n+p-1$ products for either parity at each positive order.

  Computing $\mathbf{A}_{p}\left(\tilde{\mathbf{x}}_{i-1}-\tilde{\mathbf{x}}_{i}\right)$ requires $\sum_{l=1}^{N} \left(l+p-1\right)=\frac{N}{2}(N+2p-1)$ real-by-complex products and $U+\sum_{l=1}^{N} \left(l+p-2\right)=\frac{N}{2}(N+2p-3)+U$ complex additions. Multiplying the precomputed $L\times (N+1)$ matrix $\mathbf{Q}_{f}\mathbf{P}_{f}^{-1}$ by $\mathbf{A}_{p}\left(\tilde{\mathbf{x}}_{i-1}-\tilde{\mathbf{x}}_{i}\right)$ requires $L(N+1)$ real-by-complex products and $LN$ complex additions. Adding the correction in~\eqref{equ:equ20} takes another $L$ complex additions. The total real operation counts for Implementation~1 are
  \begin{equation}\label{equ:equ29}
    C_{\textrm{mul,S-OFDM}}=2L(N+1)+N(N+2p-1),
  \end{equation}
  \begin{equation}\label{equ:equ30}
    C_{\textrm{add,S-OFDM}}=2L(N+1)+N(N+2p-3)+2U.
  \end{equation}

  For derivative order $N$, accuracy order $p$, and smoothing length $L$ in samples,~\eqref{equ:equ29} and~\eqref{equ:equ30} give an additional cost of $O(N(N+p)+L(N+1))$ per symbol. Since the stencil width in~\eqref{equ:equ12} depends only on the two orders, fixing these three parameters makes the cost independent of $K$. Increasing $N$ or $L$ still raises the cost at a given bandwidth. For a smoothing or roll-off interval fixed in seconds, a higher sampling rate increases the number of samples processed by either method.

  Dense precoding can still cost less for small allocations. For $N=8$, $p=6$, and $L=144$,~\eqref{equ:equ29} and~\eqref{equ:equ30} give 2744 real multiplications and 2754 real additions per symbol. With 16 active subcarriers, the dense precoder in~\cite{4753946} requires only 2048 multiplications and 2016 additions. At 256 active subcarriers, these counts rise to 524288 and 523776, respectively, while the S-OFDM counts remain unchanged.

  \textit{Implementation~2 (combined product).} For each symbol, we compute $\left(\mathbf{Q}_{f}\mathbf{P}_{f}^{-1}\mathbf{A}_{p}\right)\left(\tilde{\mathbf{x}}_{i-1}-\tilde{\mathbf{x}}_{i}\right)$.

  We precompute $\mathbf{Q}_{f}\mathbf{P}_{f}^{-1}\mathbf{A}_{p}$ as a single $L\times U$ matrix. We apply this matrix to the sample differences in~\eqref{equ:equ18} and add the correction in~\eqref{equ:equ20}. The resulting numbers of real multiplications and additions per symbol are
  \begin{equation}\label{equ:equ31}
    \bar{C}_{\textrm{mul,S-OFDM}}=2LU,
  \end{equation}
  \begin{equation}\label{equ:equ32}
    \bar{C}_{\textrm{add,S-OFDM}}=2(L+1)U.
  \end{equation}

  At $N=0$, both implementations have the same operation counts, $C_{\textrm{mul,S-OFDM}}=\bar{C}_{\textrm{mul,S-OFDM}}=2L$ and $C_{\textrm{add,S-OFDM}}=\bar{C}_{\textrm{add,S-OFDM}}=2L+2$.

  For $N\geq 1$, the stencil width depends on whether the order is odd or even. Define $\kappa =\left\{\begin{array}{@{}ll@{}}\displaystyle 0, & \textrm{odd }N,\\[3pt]\displaystyle 1, & \textrm{even }N.\end{array}\right.$ Then $U=N+p-\kappa$. Subtracting the counts for Implementation~1 from those for Implementation~2 gives
  \begin{equation}\label{equ:equ33}
    \bar{C}_{\textrm{mul,S-OFDM}} \!-\! C_{\textrm{mul,S-OFDM}}=2L(p \!-\! 1 \!-\! \kappa )-N(N \!+\! 2p \!-\! 1),
  \end{equation}
  \begin{equation}\label{equ:equ34}
    \bar{C}_{\textrm{add,S-OFDM}} \!-\! C_{\textrm{add,S-OFDM}}=2L(p \!-\! 1 \!-\! \kappa )-N(N \!+\! 2p \!-\! 3).
  \end{equation}

  To find the orders at which the two implementations have equal cost, we set $\bar{C}_{\textrm{mul,S-OFDM}}-C_{\textrm{mul,S-OFDM}}=0$ and $\bar{C}_{\textrm{add,S-OFDM}}-C_{\textrm{add,S-OFDM}}=0$. We solve each quadratic in $N$ separately for odd and even orders. For positive integers $L$ and $N$ and a positive even integer $p$, the nonnegative roots are
  \begin{equation}\label{equ:equ35}
    N_{\textrm{mul,}\kappa }^{*}=\frac{\sqrt{(2p-1)^{2}+8L(p-1-\kappa )}-(2p-1)}{2},
  \end{equation}
  \begin{equation}\label{equ:equ36}
    N_{\textrm{add,}\kappa }^{*}=\frac{\sqrt{(2p-3)^{2}+8L(p-1-\kappa )}-(2p-3)}{2}.
  \end{equation}

  For each positive derivative order, we use the threshold of matching parity. The multiplication and addition thresholds need not coincide.
  \begin{itemize}
    \item For an integer threshold $N_{\textrm{mul,}\kappa }^{*}$ (or $N_{\textrm{add,}\kappa }^{*}$), $1\leq N<N_{\textrm{mul,}\kappa }^{*}$ (or $1\leq N<N_{\textrm{add,}\kappa }^{*}$) implies $\bar{C}_{\textrm{mul,S-OFDM}}>C_{\textrm{mul,S-OFDM}}$ (or $\bar{C}_{\textrm{add,S-OFDM}}>C_{\textrm{add,S-OFDM}}$). At $N=N_{\textrm{mul,}\kappa }^{*}$ (or $N=N_{\textrm{add,}\kappa }^{*}$), the counts coincide, giving $\bar{C}_{\textrm{mul,S-OFDM}}=C_{\textrm{mul,S-OFDM}}$ (or $\bar{C}_{\textrm{add,S-OFDM}}=C_{\textrm{add,S-OFDM}}$). Above the threshold, $N>N_{\textrm{mul,}\kappa }^{*}$ (or $N>N_{\textrm{add,}\kappa }^{*}$) implies $\bar{C}_{\textrm{mul,S-OFDM}}<C_{\textrm{mul,S-OFDM}}$ (or $\bar{C}_{\textrm{add,S-OFDM}}<C_{\textrm{add,S-OFDM}}$).
    \item For a noninteger threshold $N_{\textrm{mul,}\kappa }^{*}$ (or $N_{\textrm{add,}\kappa }^{*}$), $1\leq N\leq \left\lfloor N_{\textrm{mul,}\kappa }^{*}\right\rfloor$ (or $1\leq N\leq \left\lfloor N_{\textrm{add,}\kappa }^{*}\right\rfloor$) implies $\bar{C}_{\textrm{mul,S-OFDM}}>C_{\textrm{mul,S-OFDM}}$ (or $\bar{C}_{\textrm{add,S-OFDM}}>C_{\textrm{add,S-OFDM}}$). For $N\geq \left\lfloor N_{\textrm{mul,}\kappa }^{*}\right\rfloor +1$ (or $N\geq \left\lfloor N_{\textrm{add,}\kappa }^{*}\right\rfloor +1$), the inequality reverses, giving $\bar{C}_{\textrm{mul,S-OFDM}}<C_{\textrm{mul,S-OFDM}}$ (or $\bar{C}_{\textrm{add,S-OFDM}}<C_{\textrm{add,S-OFDM}}$).
  \end{itemize}

  Thus, for positive orders $N\leq \left\lfloor N_{\textrm{mul,}\kappa }^{*}\right\rfloor$ (or $N\leq \left\lfloor N_{\textrm{add,}\kappa }^{*}\right\rfloor$), Implementation~1 requires no more multiplications (or additions) than Implementation~2. Equality requires an integer threshold of matching parity.
  For $N\geq \left\lfloor N_{\textrm{mul,}\kappa }^{*}\right\rfloor +1$ (or $N\geq \left\lfloor N_{\textrm{add,}\kappa }^{*}\right\rfloor +1$), Implementation~2 requires fewer operations of the corresponding type. If the thresholds favor different implementations, the choice depends on the relative hardware costs of multiplication and addition.

  In Figs.~\ref{fig:fig4}, \ref{fig:fig5}, \ref{fig:fig9}, and~\ref{fig:fig10}, we use $p=4$ or $6$ and $L\geq 72$. The range $4\leq N\leq 10$ lies below both thresholds. The smallest values of $N_{\textrm{mul,}\kappa }^{*}$ and $N_{\textrm{add,}\kappa }^{*}$ occur at $p=4$ and $L=72$ for even $N$, giving $N_{\textrm{mul,1}}^{*}\approx 13.83>13$ and $N_{\textrm{add,1}}^{*}\approx 14.65>14$, respectively. Both exceed the largest simulated $N$. We therefore use Implementation~1 for all positive orders in the simulations.

  The cost of generating the central-difference weights depends on how often the configuration changes. The transmitter can store the weights or recompute them as needed. Symmetry reduces the dimensions of the linear systems in the Appendix. Expanding~\eqref{equ:equ59} and~\eqref{equ:equ60} gives the multiplication and addition counts in~\eqref{equ:equ37} and~\eqref{equ:equ38} for Gaussian elimination.

  \begin{figure*}[!b]
    \normalsize \par\hrule\vspace{2pt}
    \begin{equation}\label{equ:equ37}
      \bar{C}_{\textrm{mul,coef}}=\left\{\begin{array}{@{}ll@{}}\displaystyle\rule[-11pt]{0pt}{27pt} \frac{N^{4}}{96}+\frac{p+2}{24}N^{3}+\frac{3p^{2}+12p-2}{48}N^{2}+\frac{p^{3}+6p^{2}-2p+4}{24}N, & \textrm{even }N,\\[1pt]\displaystyle\rule[-11pt]{0pt}{27pt} \frac{N^{4}}{96}+\frac{p+2}{24}N^{3}+\frac{3p^{2}+12p-5}{48}N^{2}+\frac{p^{3}+6p^{2}-5p-2}{24}N-\frac{2p^{2}+8p-3}{32}, & \textrm{odd }N.\end{array}\right.
    \end{equation}
    \begin{equation}\label{equ:equ38}
      \bar{C}_{\textrm{add,coef}}=\left\{\begin{array}{@{}ll@{}}\displaystyle\rule[-11pt]{0pt}{27pt} \frac{N^{4}}{96}+\frac{p+1}{24}N^{3}+\frac{3p^{2}+6p-8}{48}N^{2}+\frac{p^{3}+3p^{2}-8p+2}{24}N, & \textrm{even }N,\\[1pt]\displaystyle\rule[-11pt]{0pt}{27pt} \frac{N^{4}}{96}+\frac{p+1}{24}N^{3}+\frac{3p^{2}+6p-11}{48}N^{2}+\frac{p^{3}+3p^{2}-11p-1}{24}N-\frac{2p^{2}+4p-7}{32}, & \textrm{odd }N.\end{array}\right.
    \end{equation}
    \end{figure*}

  Alternatively, a single pass of Fornberg's recursion~\cite{Fornberg1988} over $U$ nodes supplies the weights for all orders. Starting at the center, we add nodes in symmetric pairs and retain the weights for order $n$ after $2u_{n}+1$ nodes. For $N\geq 1$, the multiplication and addition counts are given by~\eqref{equ:equ39} and~\eqref{equ:equ40}, respectively.

  \begin{figure*}[!b]
    \normalsize \par\hrule\vspace{2pt}
    \begin{equation}\label{equ:equ39}
      C_{\textrm{mul,coef}}=\left\{\begin{array}{@{}ll@{}}\displaystyle\rule[-11pt]{0pt}{27pt} N^{3}+(3p-1)N^{2}+\frac{3p^{2}+5p-8}{2}N+\frac{3p^{2}-3p-6}{2}, & \textrm{even }N,\\[1pt]\displaystyle\rule[-11pt]{0pt}{27pt} N^{3}+(3p+2)N^{2}+\frac{3p^{2}+11p}{2}N+\frac{3p^{2}+3p-6}{2}, & \textrm{odd }N.\end{array}\right.
    \end{equation}
    \begin{equation}\label{equ:equ40}
      C_{\textrm{add,coef}}=\left\{\begin{array}{@{}ll@{}}\displaystyle\rule[-11pt]{0pt}{27pt} \frac{2}{3}N^{3}+(2p-1)N^{2}+\frac{3p^{2}+3p-8}{3}N+p^{2}-2p, & \textrm{even }N,\\[1pt]\displaystyle\rule[-11pt]{0pt}{27pt} \frac{2}{3}N^{3}+(2p+1)N^{2}+\frac{3p^{2}+9p-2}{3}N+p^{2}-1, & \textrm{odd }N.\end{array}\right.
    \end{equation}
    \end{figure*}

  For positive integer orders, the operation counts in~\eqref{equ:equ37}--\eqref{equ:equ40} satisfy the following bounds.
  \begin{itemize}
    \item For $p=4$, the reduced system satisfies $\bar{C}_{\textrm{mul,coef}}<C_{\textrm{mul,coef}}$ for $N\leq 83$ and $\bar{C}_{\textrm{add,coef}}<C_{\textrm{add,coef}}$ for $N\leq 55$.
    \item For $p=6$, the corresponding inequalities are $\bar{C}_{\textrm{mul,coef}}<C_{\textrm{mul,coef}}$ for $N\leq 81$ and $\bar{C}_{\textrm{add,coef}}<C_{\textrm{add,coef}}$ for $N\leq 53$.
  \end{itemize}

\begin{figure}[!tbp]
    \centering
    \includegraphics[width=.96\linewidth]{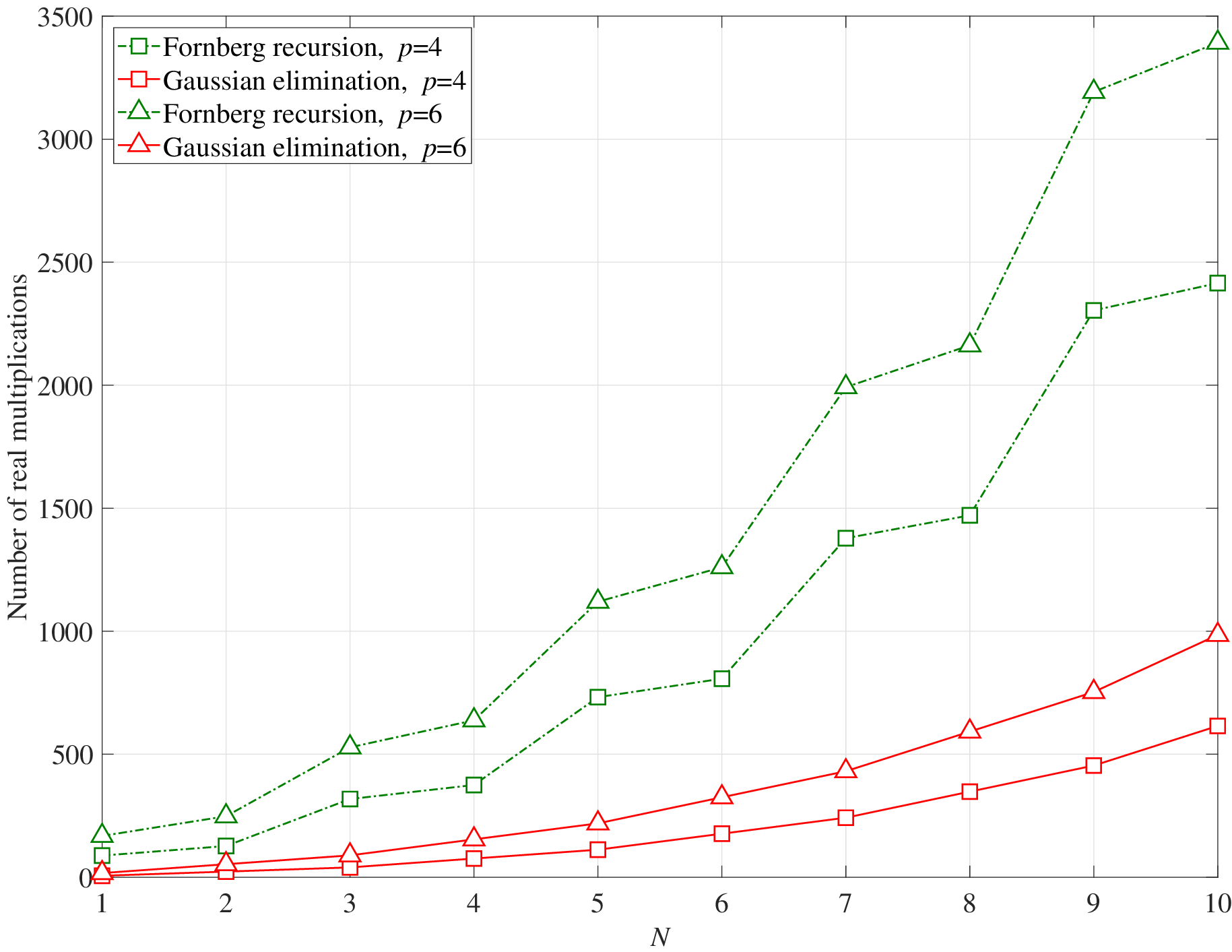}
    \caption{Real multiplications per weight update for Fornberg's recursion and Gaussian elimination with symmetry reduction. Counts include divisions.}
    \label{fig:fig11}
  \end{figure}

  Fig.~\ref{fig:fig11} compares the cumulative multiplication counts in~\eqref{equ:equ37} and~\eqref{equ:equ39} for $p=4,6$ and derivative orders from zero through $N$, with $N=1,\ldots ,10$. Gaussian elimination on the reduced systems requires fewer multiplications than Fornberg's recursion throughout this range. At $N=10$, the respective counts are 615 and 2415 for $p=4$ and 985 and 3392 for $p=6$. Increasing $p$ raises the cost of both methods. If $N$ and $p$ remain fixed, the transmitter computes the weights only once.

\begin{figure}[!tbp]
    \centering
    \includegraphics[width=.96\linewidth]{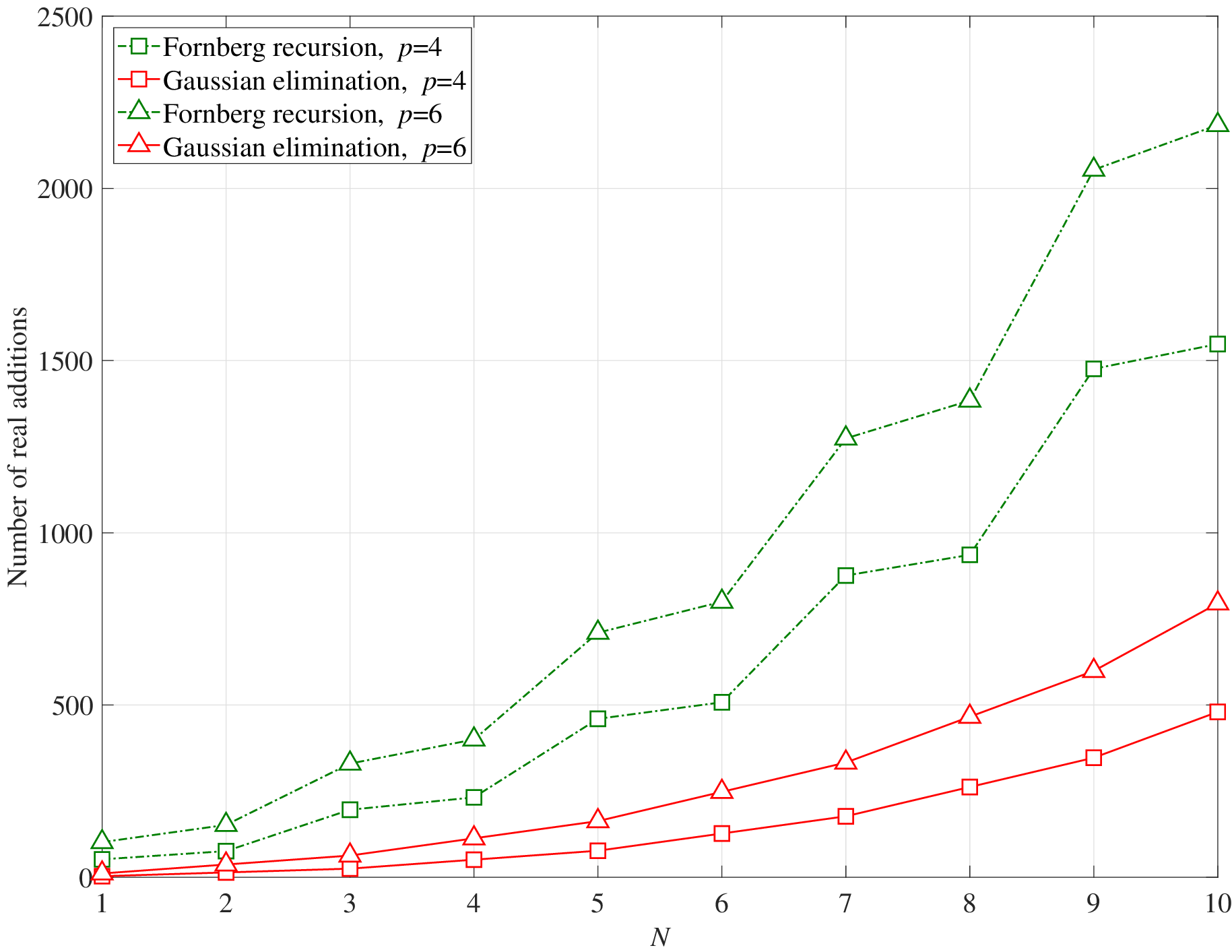}
    \caption{Real additions per weight update for Fornberg's recursion and Gaussian elimination with symmetry reduction. Counts include subtractions.}
    \label{fig:fig12}
  \end{figure}

  The reduction in system size also lowers the addition count over $N=1,\ldots ,10$ (Fig.~\ref{fig:fig12}). At $N=10$, Gaussian elimination and Fornberg's recursion require 480 and 1548 additions for $p=4$ and 795 and 2184 for $p=6$, respectively. The slopes alternate because each odd order shares its stencil with the next even order, after which the recursion adds two nodes. We use Gaussian elimination on the reduced systems to account for the cost of a weight update.

\begin{figure}[!tbp]
    \centering
    \includegraphics[width=.96\linewidth]{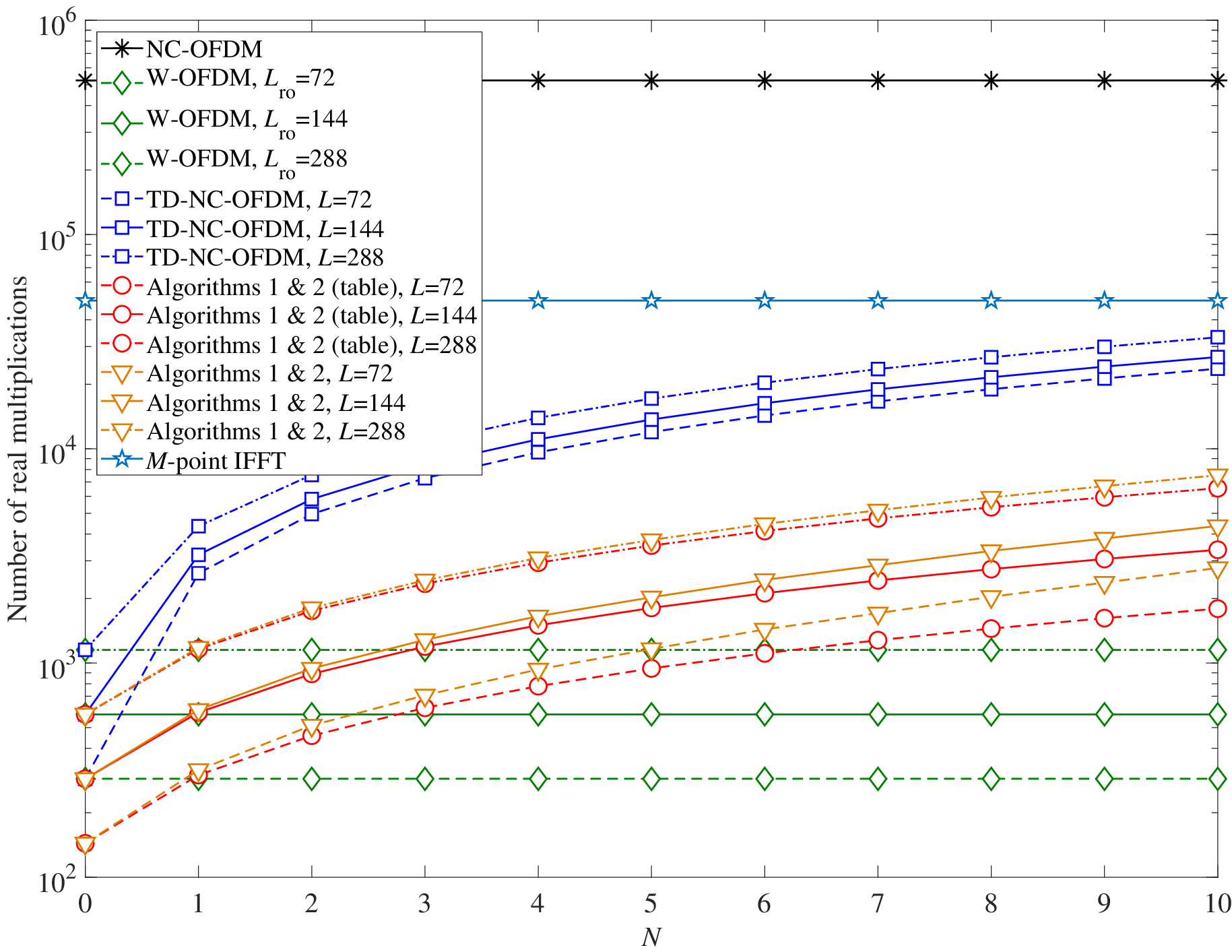}
    \caption{Real multiplications per symbol with stored weights or one weight update per symbol. The IFFT count provides a reference.}
    \label{fig:fig13}
  \end{figure}

  Fig.~\ref{fig:fig13} compares real multiplications per symbol. Curves labeled \emph{table} use stored S-OFDM weights. The other S-OFDM curves include a full weight update. Dense NC-OFDM requires the most multiplications for this allocation. TD-NC-OFDM reduces the count, but its cost still grows with $N$. At equal correction lengths, S-OFDM with stored weights uses fewer multiplications than the TD-NC-OFDM implementation shown. Algorithms~\ref{alg:alg1} and~\ref{alg:alg2} have identical per-symbol counts after precomputation.

  W-OFDM requires 288, 576, and 1152 real multiplications at $L_{\rm ro}=72,144,288$, respectively, regardless of $N$. For S-OFDM, the count depends on both $N$ and $L$. We first compare configurations with similar multiplication counts, allowing their ACLRs to differ.

  At $L_{\rm ro}=72$, the W-OFDM count is close to that of S-OFDM at $(N,L)=(0,144)$ or $(1,72)$, with or without a weight update. At $L_{\rm ro}=144$, comparable S-OFDM configurations with stored weights are $(0,288)$, $(1,144)$, and $(3,72)$. With an update, the first two pairs still apply, and the 72-sample correction can use either $N=2$ or $N=3$. At $L_{\rm ro}=288$, the corresponding pairs are $(1,288)$, $(3,144)$, and $(6,72)$ with stored weights. Recomputing the weights changes the last pair to $(5,72)$.

  For larger $N$ or $L$, the IFFT provides a useful reference for the cost of smoothing. We count one complex product per radix-2 butterfly and include final scaling separately. An $M$-point IFFT requires $2M\log_{2}(M)+2M$ real multiplications, or 49152 for $M=2048$. Across the plotted configurations, S-OFDM requires at most 6546 real multiplications with stored weights (13.3\% of the IFFT count) and 7531 with a full update (15.3\%).

\begin{figure}[!tbp]
    \centering
    \includegraphics[width=.96\linewidth]{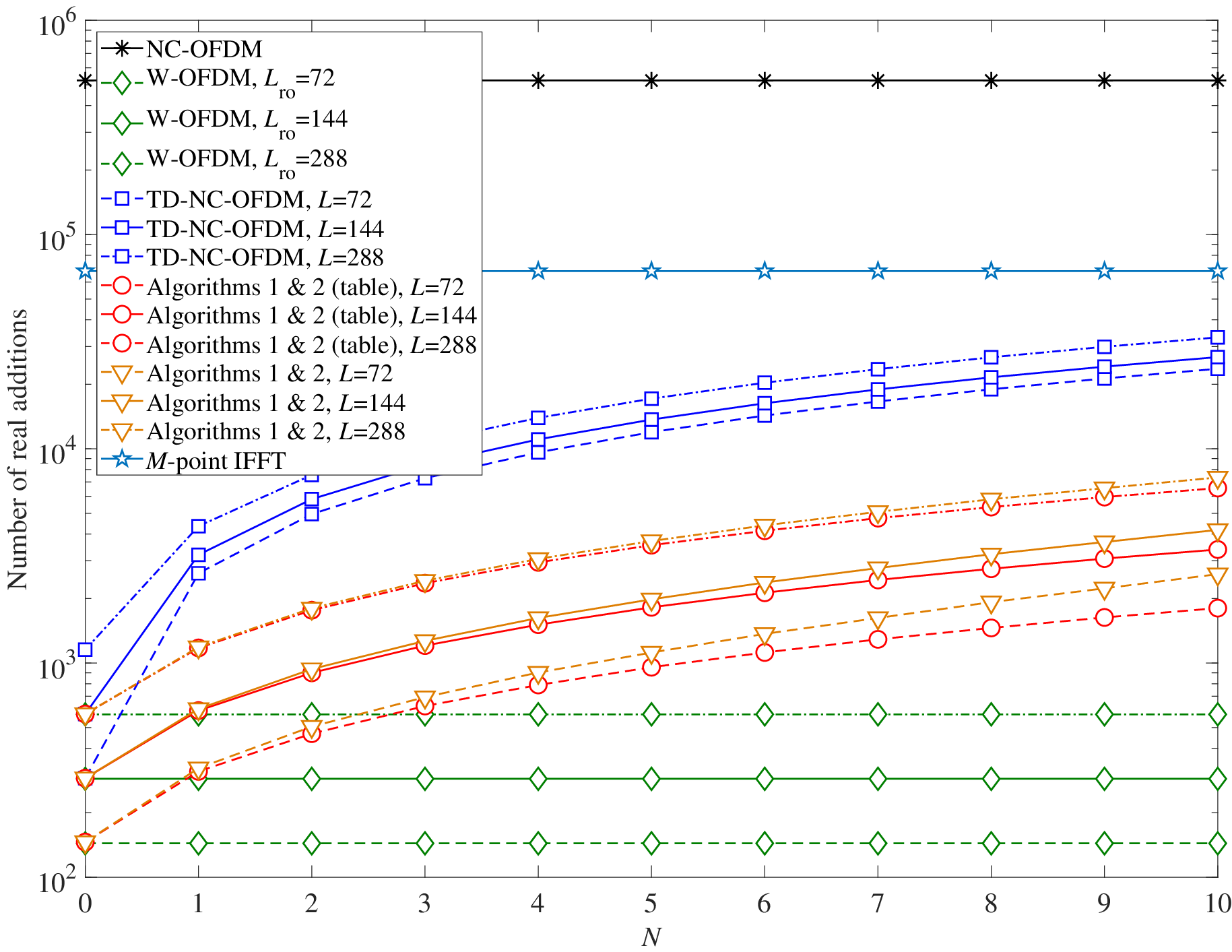}
    \caption{Real additions per symbol under the counting conventions of Fig.~\ref{fig:fig13}.}
    \label{fig:fig14}
  \end{figure}

  W-OFDM requires 144, 288, and 576 real additions at the three roll-off lengths in Fig.~\ref{fig:fig14}. With stored weights, the S-OFDM count at $(N,L)=(0,72)$ is close to that of W-OFDM at $L_{\rm ro}=72$. At $L_{\rm ro}=144$, the comparable pairs are $(0,144)$ and $(1,72)$. At $L_{\rm ro}=288$, they are $(0,288)$, $(1,144)$, and $(3,72)$.

  Updating the weights becomes more costly as $N$ increases. At the higher orders shown, both S-OFDM algorithms require fewer additions than dense NC-OFDM. They also use fewer additions than TD-NC-OFDM at matched correction lengths. An $M$-point IFFT requires $3M\log_{2}(M)$ real additions, or 67584 for $M=2048$. The maximum S-OFDM counts are 6556 with stored weights and 7351 with a full update, about 9.7\% and 10.9\% of the IFFT count, respectively. As in Fig.~\ref{fig:fig13}, storing the weights saves the most work at high orders.

  At high $N$, Figs.~\ref{fig:fig13} and~\ref{fig:fig14} show the savings from replacing the subcarrier sums in TD-NC-OFDM with local differences. For short corrections at low orders, the cost of S-OFDM can approach that of W-OFDM. Long, high-order corrections can require several times as many operations. Even with a full update, the plotted counts remain below about 16\% and 12\% of the respective multiplication and addition counts for the reference $M$-point IFFT. Section~\ref{sec:sec5} examines how much ACLR each method achieves for a given number of multiplications.

  \subsubsection{PAPR}\label{sec:sec3.3.5}

\begin{figure}[!tbp]
    \centering
    \includegraphics[width=.96\linewidth]{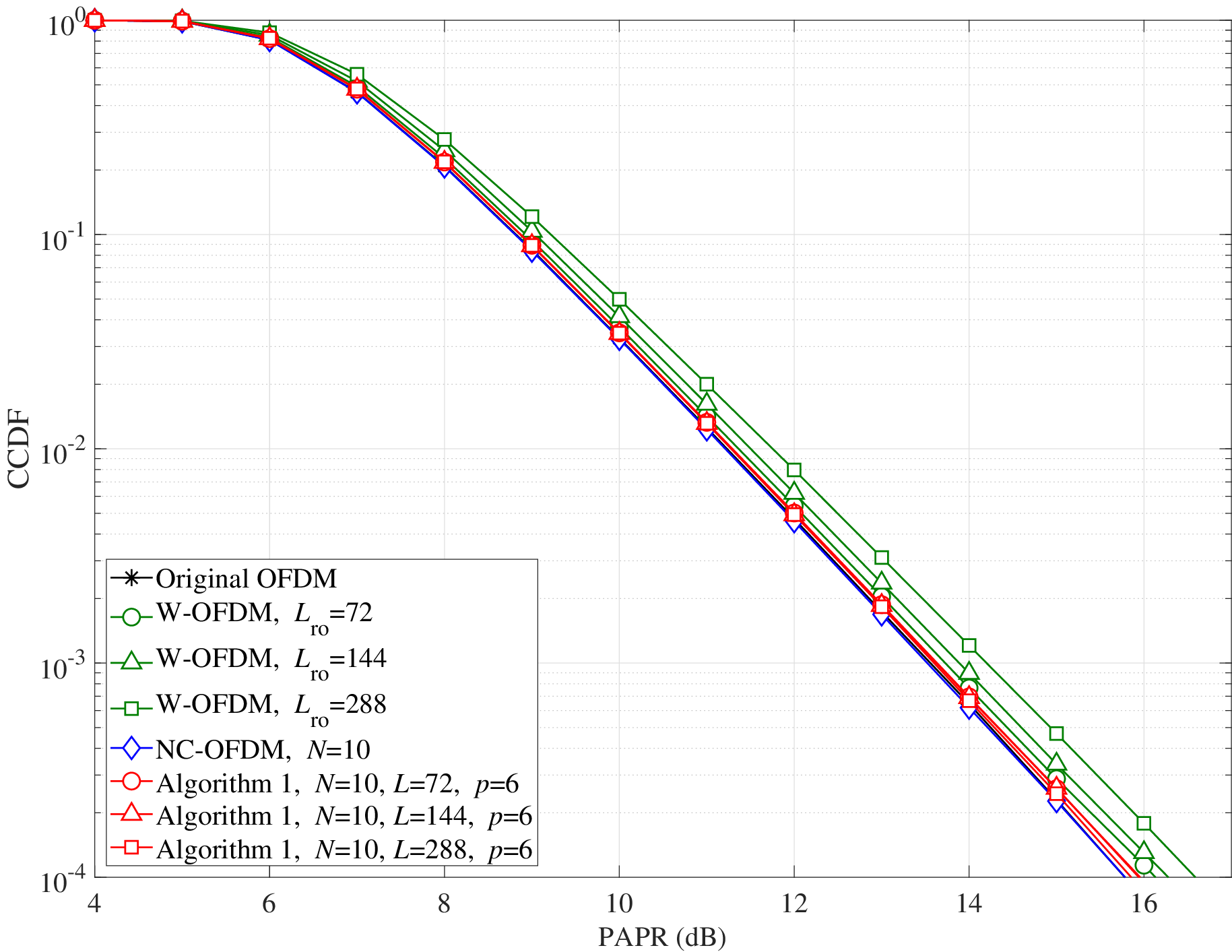}
    \caption{PAPR-CCDF for a single OFDM symbol with and without sidelobe suppression.}
    \label{fig:fig15}
  \end{figure}

\begin{figure}[!tbp]
    \centering
    \includegraphics[width=.96\linewidth]{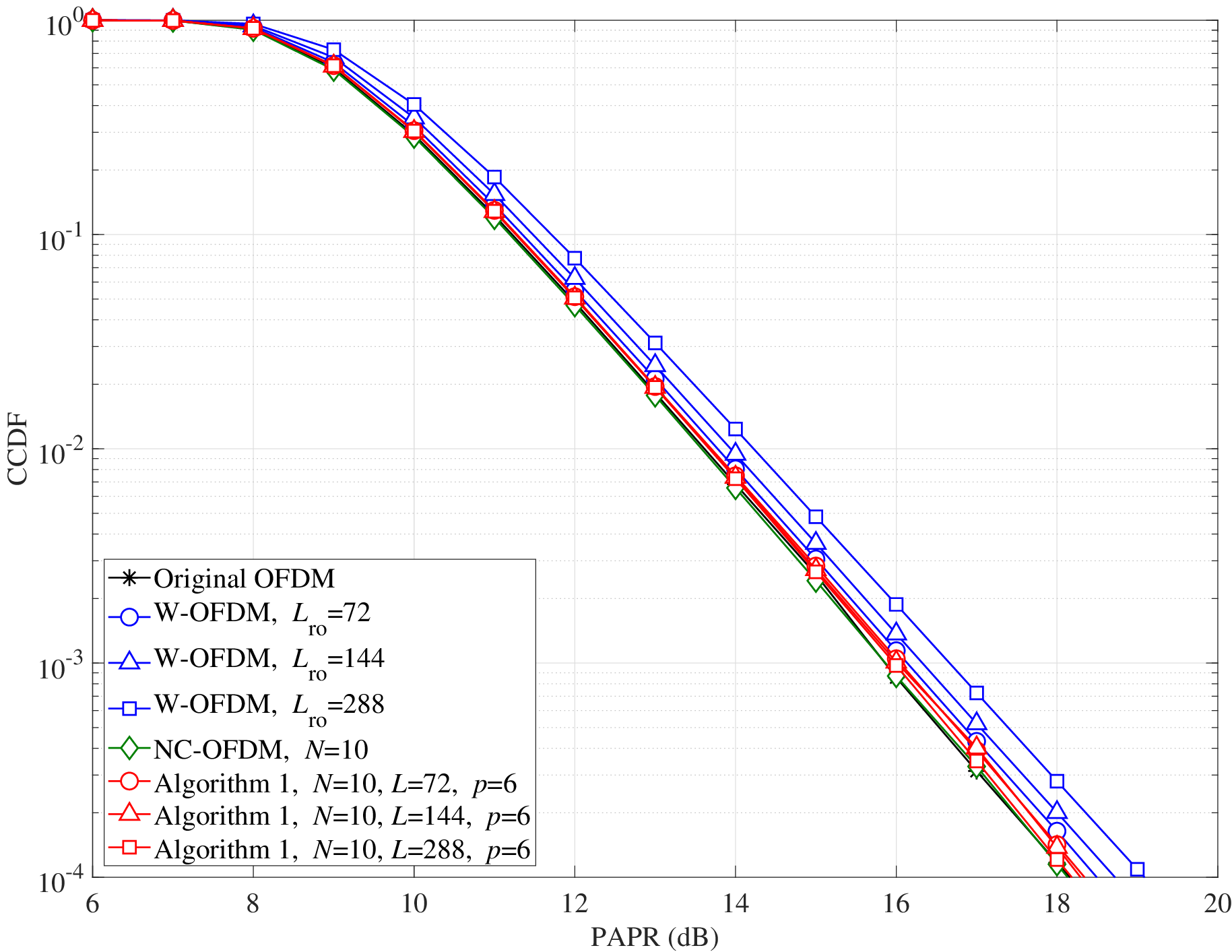}
    \caption{PAPR-CCDF over 10 consecutive OFDM symbols with and without sidelobe suppression.}
    \label{fig:fig16}
  \end{figure}

  Figs.~\ref{fig:fig15} and~\ref{fig:fig16} show the complementary cumulative distribution functions (CCDFs) of PAPR over one and 10 consecutive OFDM symbols, respectively. We omit some curves for $N<10$ to show NC-OFDM at $N=10$ and Algorithm~\ref{alg:alg1} at $N=10$ more clearly. For each of the three smoothing lengths, we use the same observation interval for the test and reference waveforms.

  At $\textrm{CCDF}=10^{-3}$ in Fig.~\ref{fig:fig15}, the NC-OFDM curve nearly coincides with that of conventional OFDM. For $L=72,144,288$, Algorithm~\ref{alg:alg1} increases PAPR by 0.04--0.08~dB across the three lengths. For $L_{\rm ro}=72,144,288$, W-OFDM increases PAPR by about 0.17, 0.33, and 0.64~dB, respectively. Algorithm~\ref{alg:alg1} thus incurs a smaller peak power penalty at each matched length.

  Extending the observation interval to 10 symbols shifts all the curves in Fig.~\ref{fig:fig16} toward higher PAPR. At $\textrm{CCDF}=10^{-3}$, the PAPR of conventional OFDM rises from about 13.6 to 15.9~dB. Relative to this baseline, the increase is about 0.11--0.19~dB for Algorithm~\ref{alg:alg1} and 0.28, 0.47, and 0.80~dB for W-OFDM. NC-OFDM remains close to conventional OFDM.

  The longer observation interval raises the absolute PAPR but preserves the ordering of the waveforms in Figs.~\ref{fig:fig15} and~\ref{fig:fig16}.

  \subsubsection{BER}\label{sec:sec3.3.6}

\begin{figure}[!tbp]
    \centering
    \includegraphics[width=.96\linewidth]{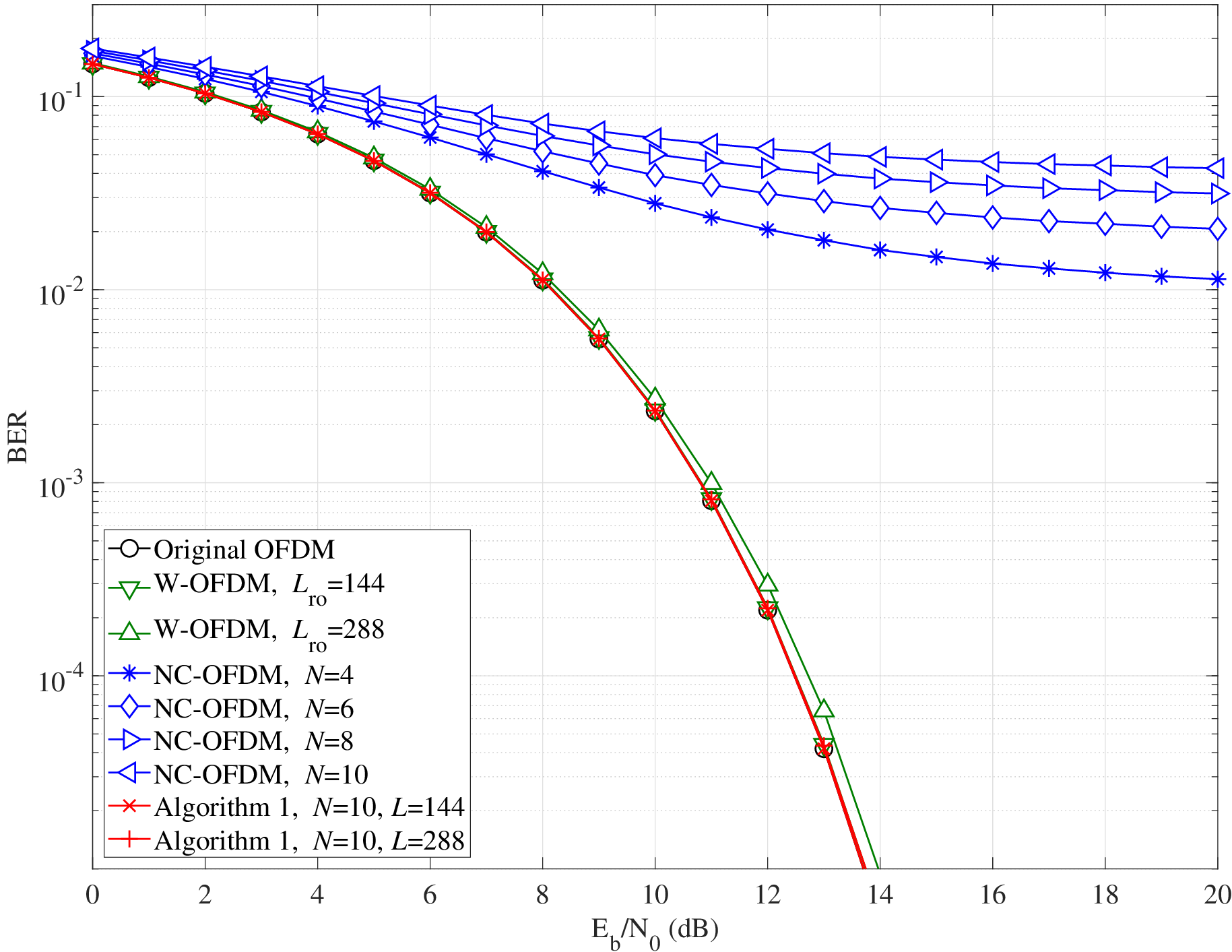}
    \caption{BER in AWGN with the same conventional receiver for all waveforms.}
    \label{fig:fig17}
  \end{figure}

  Fig.~\ref{fig:fig17} isolates the effect of waveform shaping in additive white Gaussian noise (AWGN). The conventional receiver leaves the NC-OFDM precoding perturbation uncompensated, and the BER curves flatten as the signal-to-noise ratio (SNR) per bit $\textrm{E}_{\textrm{b}}\textrm{/N}_{\textrm{0}}$ increases. For $N$ equal to 4, 6, 8, and 10, the BERs at $\textrm{E}_{\textrm{b}}\textrm{/N}_{\textrm{0}}=20$~dB are approximately $1.1\times 10^{-2}$, $2.1\times 10^{-2}$, $3.2\times 10^{-2}$, and $4.4\times 10^{-2}$, respectively. Algorithm~\ref{alg:alg1} at $N=10$ and $L=144,288$ closely follows conventional OFDM. W-OFDM at $L_{\rm ro}=144$ also follows this baseline, whereas $L_{\rm ro}=288$ incurs a penalty of about 0.2~dB at $\textrm{BER}=10^{-3}$.

\begin{figure}[!tbp]
    \centering
    \includegraphics[width=.96\linewidth]{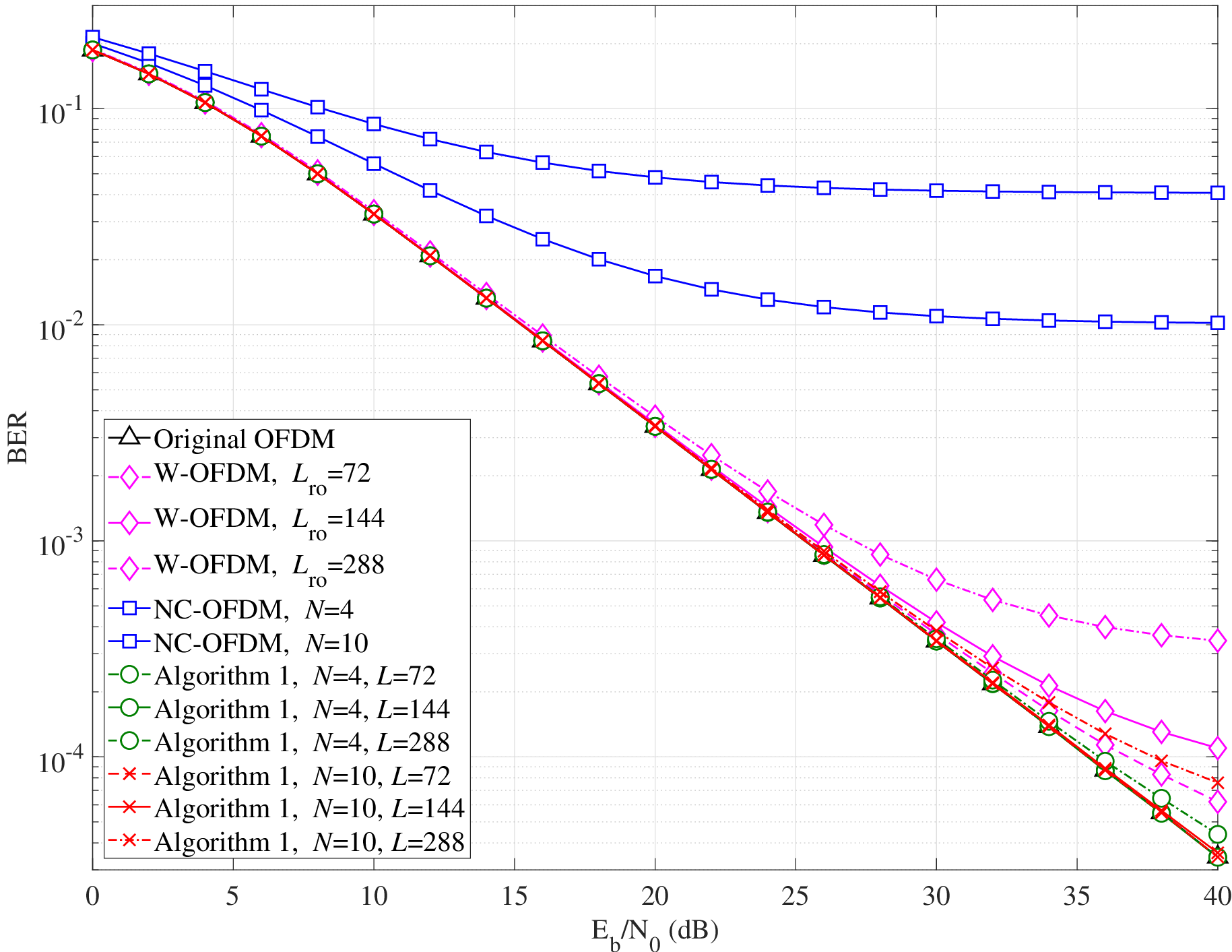}
    \caption{BER of the basic S-OFDM algorithm and the reference waveforms in EVA Rayleigh fading ($f_{\textrm{D}}=0$~Hz).}
    \label{fig:fig18}
  \end{figure}

\begin{figure}[!tbp]
    \centering
    \includegraphics[width=.96\linewidth]{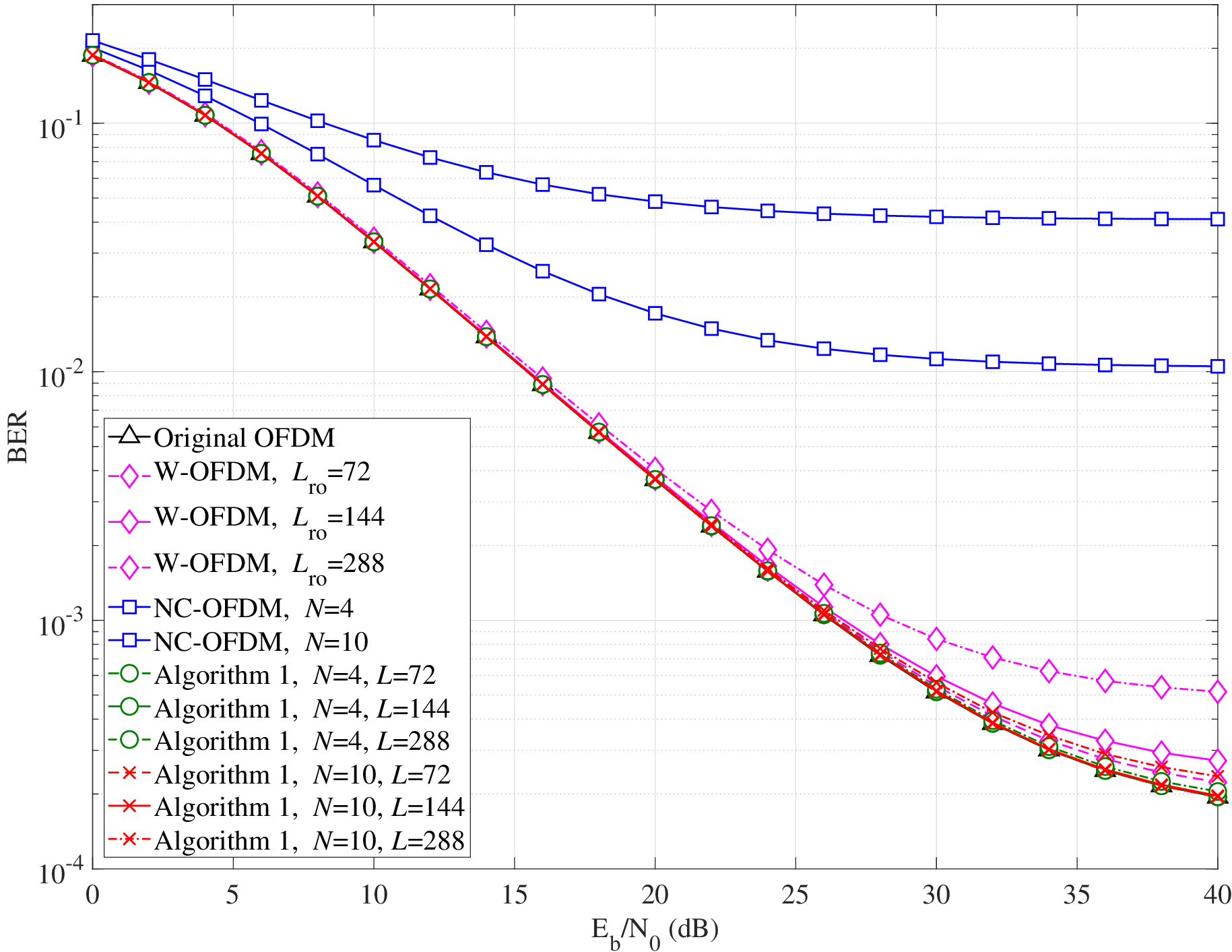}
    \caption{BER of the basic S-OFDM algorithm and the reference waveforms in EVA Rayleigh fading ($f_{\textrm{D}}=111.11$~Hz).}
    \label{fig:fig19}
  \end{figure}

  Figs.~\ref{fig:fig18} and~\ref{fig:fig19} compare the waveforms over the Extended Vehicular A (EVA) channel of 3GPP TS 36.101. The maximum Doppler shift is $f_{\textrm{D}}=0$~Hz in Fig.~\ref{fig:fig18} and $f_{\textrm{D}}=111.11$~Hz in Fig.~\ref{fig:fig19}. The latter corresponds to 60~km/h at the simulated carrier frequency. For Algorithm~\ref{alg:alg1}, we test maximum derivative orders $N=4,10$ and smoothing lengths $L=72,144,288$. The nine path delays are $[0,30,150,310,370,710,1090,1730,2510]$~ns. In order of increasing delay, the mean path powers in decibels are $[0,-1.5,-1.4,-3.6,-0.6,-9.1,-7.0,-12.0,-16.9]$.

  In Fig.~\ref{fig:fig18}, the NC-OFDM curves for $N=4,10$ approach BERs of $10^{-2}$ and $4\times 10^{-2}$, respectively. Algorithm~\ref{alg:alg1} closely follows conventional OFDM for $N=4,10$ and $L=72,144,288$. At $\textrm{BER}=10^{-3}$, the additional $\textrm{E}_{\textrm{b}}\textrm{/N}_{\textrm{0}}$ required for $N=4$ and $N=10$ is about 0--0.1~dB and 0--0.2~dB, respectively. At the same BER, W-OFDM roll-off lengths $L_{\rm ro}=72,144,288$ incur $\textrm{E}_{\textrm{b}}\textrm{/N}_{\textrm{0}}$ penalties of about 0.1, 0.4, and 1.8~dB.

  The differences widen at $\textrm{BER}=10^{-4}$. Long corrections incur a penalty at $(N,L)=(4,288)$ and $(N,L)=(10,288)$, reaching about 2.3~dB in the latter case. W-OFDM with $L_{\rm ro}=144$ loses about 5~dB, and the curve for $L_{\rm ro}=288$ levels off at $\textrm{BER}=3\times 10^{-4}$.

  Fig.~\ref{fig:fig19} shows the results for $f_{\textrm{D}}=111.11$~Hz. At $\textrm{BER}=10^{-3}$, the penalty of Algorithm~\ref{alg:alg1} relative to conventional OFDM depends on the derivative order. For $N=4$ and $N=10$, the additional $\textrm{E}_{\textrm{b}}\textrm{/N}_{\textrm{0}}$ is about 0--0.1~dB and 0--0.3~dB, respectively. W-OFDM at $L_{\rm ro}=72,144,288$ incurs penalties of about 0.2, 0.4, and 2.2~dB, respectively. The BER of NC-OFDM remains high, particularly at $N=10$ compared with $N=4$. Relative to Fig.~\ref{fig:fig18}, the BER decreases more slowly at high $\textrm{E}_{\textrm{b}}\textrm{/N}_{\textrm{0}}$ for both conventional OFDM and Algorithm~\ref{alg:alg1}. The small separation between the curves at the target BER indicates that Algorithm~\ref{alg:alg1} accounts for little of this degradation.

  In Figs.~\ref{fig:fig17}--\ref{fig:fig19}, Algorithm~\ref{alg:alg1} stays close to conventional OFDM at the target BER. A longer correction can improve sidelobe suppression but may extend into the useful symbol and increase the penalty at lower BERs. We therefore examine whether imposing conditions at the end of the correction can improve suppression without extending the smoothing interval.

  \section{Smoothing With Terminal Constraints}\label{sec:sec4}

  \subsection{Joint Basis Function Design}\label{sec:sec4.1}

  Algorithm~\ref{alg:alg1} uses $w_{i}(m)$ in~\eqref{equ:equ5}--\eqref{equ:equ7} to match the estimated boundary conditions. At the last corrected sample $M_{\textrm{w}}$, however, the derivatives of $w_{i}(m)$ need not vanish. Extending the correction by zero can therefore introduce a discontinuity of order $N$ or lower. Following~\cite{WeiOptimizedSmoothing}, we retain the initial conditions in~\eqref{equ:equ5} and require the enhanced smoothing signal $\bar{w}_{i}(m)$ to satisfy
  \begin{equation}\label{equ:equ41}
    \left.\bar{w}_{i}^{(n)}(m)\right|_{m=M_{\textrm{w}}}=0,\textrm{ }n\in \left\{0,1,\ldots ,N\right\}.
  \end{equation}

  Suppose the window $g(m)$ ensures continuity through order $N_{1}$ where the correction meets its zero extension at $M_{\textrm{w}}$. If $N\leq N_{1}$, Algorithm~\ref{alg:alg1} already satisfies the terminal conditions. If $N>N_{1}$, we introduce $N-N_{1}$ additional basis functions to control the remaining derivatives at $M_{\textrm{w}}$. Combining~\eqref{equ:equ5}--\eqref{equ:equ7} with~\eqref{equ:equ41} gives the enhanced smoothing signal $\bar{w}_{i}(m)$ as
  \begin{equation}\label{equ:equ42}
    \bar{w}_{i}(m)=\left\{\begin{array}{@{}ll@{}}\displaystyle \sum_{n=0}^{N} b_{i,n}f_{n}(m)+\sum_{n=0}^{\tilde{N}} \tilde{b}_{i,n}\tilde{f}_{n}(m), & m\in \mathcal{L},\\[3pt]\displaystyle 0, & m\in \mathcal{M}\backslash \mathcal{L}.\end{array}\right.
  \end{equation}

  Here, $\tilde{N}=N-N_{1}-1$, and~\eqref{equ:equ43} defines the additional basis functions $\tilde{f}_{n}(m)$.

  \begin{figure*}[!t]
    \normalsize
    \begin{equation}\label{equ:equ43}
      \tilde{f}_{n}(m)=\left\{\begin{array}{@{}ll@{}}\displaystyle g_{2}\left(m+M_{\textrm{cp}}\right)\frac{(j2\pi )^{n}}{M^{n+1}}\sum_{l_{k}\in \mathcal{K}} l_{k}^{n}e^{j2\pi \frac{M_{\textrm{cp}}-L}{M}l_{k}}e^{\frac{j2\pi }{M}l_{k}m}, & m\in \mathcal{L},\\[3pt]\displaystyle 0, & m\in \mathcal{M}\backslash \mathcal{L}.\end{array}\right.
    \end{equation}
    \par\vspace{2pt}\hrule\end{figure*}

  The windows $g_{1}(m)$ and $g_{2}(m)$ have the same support $\{0,1,\ldots ,2L-2\}$. As in~\eqref{equ:equ7}, we use a symmetric frequency set in~\eqref{equ:equ43} to obtain real basis functions. The original basis uses the trailing half of its window, whereas the additional basis uses the leading half of its window. Both bases therefore span the same smoothing interval.

  Substituting~\eqref{equ:equ42} into~\eqref{equ:equ5} and~\eqref{equ:equ41} and stacking the conditions at the two endpoints gives
  \begin{equation}\label{equ:equ44}
    \left[\begin{matrix}\mathbf{P}_{f} & \mathbf{P}_{\tilde{f}}\\\mathbf{P}_{f_{\textrm{w}}} & \mathbf{P}_{\tilde{f}_{\textrm{w}}}\end{matrix}\right]\left[\begin{matrix}\mathbf{b}_{i}\\\tilde{\mathbf{b}}_{i}\end{matrix}\right]=\left[\begin{matrix}\Delta \mathbf{x}_{i}\\0_{(N+1)\times 1}\end{matrix}\right].
  \end{equation}

  The remaining blocks are $\mathbf{P}_{\tilde{f}}$ of size $(N+1)\times (\tilde{N}+1)$, $\mathbf{P}_{f_{\textrm{w}}}$ of size $(N+1)\times (N+1)$, and $\mathbf{P}_{\tilde{f}_{\textrm{w}}}$ of size $(N+1)\times (\tilde{N}+1)$. We define their entries as
  \begin{equation}\label{equ:equ45}
    \scalebox{0.94}{$\displaystyle \mathbf{P}_{\tilde{f}}=\left[\begin{matrix}\tilde{f}_{0}(-M_{\textrm{cp}}) & \tilde{f}_{1}(-M_{\textrm{cp}}) & \cdots  & \tilde{f}_{\tilde{N}}(-M_{\textrm{cp}})\\\tilde{f}_{0}^{(1)}(-M_{\textrm{cp}}) & \tilde{f}_{1}^{(1)}(-M_{\textrm{cp}}) & \cdots  & \tilde{f}_{\tilde{N}}^{(1)}(-M_{\textrm{cp}})\\\vdots  & \vdots  &  & \vdots \\\tilde{f}_{0}^{(N)}(-M_{\textrm{cp}}) & \tilde{f}_{1}^{(N)}(-M_{\textrm{cp}}) & \cdots  & \tilde{f}_{\tilde{N}}^{(N)}(-M_{\textrm{cp}})\end{matrix}\right],$}
  \end{equation}
  \begin{equation}\label{equ:equ46}
    \mathbf{P}_{f_{\textrm{w}}}=\left[\begin{matrix}f_{0}(M_{\textrm{w}}) & f_{1}(M_{\textrm{w}}) & \cdots  & f_{N}(M_{\textrm{w}})\\f_{0}^{(1)}(M_{\textrm{w}}) & f_{1}^{(1)}(M_{\textrm{w}}) & \cdots  & f_{N}^{(1)}(M_{\textrm{w}})\\\vdots  & \vdots  &  & \vdots \\f_{0}^{(N)}(M_{\textrm{w}}) & f_{1}^{(N)}(M_{\textrm{w}}) & \cdots  & f_{N}^{(N)}(M_{\textrm{w}})\end{matrix}\right],
  \end{equation}
  \begin{equation}\label{equ:equ47}
    \mathbf{P}_{\tilde{f}_{\textrm{w}}}=\left[\begin{matrix}\tilde{f}_{0}(M_{\textrm{w}}) & \tilde{f}_{1}(M_{\textrm{w}}) & \cdots  & \tilde{f}_{\tilde{N}}(M_{\textrm{w}})\\\tilde{f}_{0}^{(1)}(M_{\textrm{w}}) & \tilde{f}_{1}^{(1)}(M_{\textrm{w}}) & \cdots  & \tilde{f}_{\tilde{N}}^{(1)}(M_{\textrm{w}})\\\vdots  & \vdots  &  & \vdots \\\tilde{f}_{0}^{(N)}(M_{\textrm{w}}) & \tilde{f}_{1}^{(N)}(M_{\textrm{w}}) & \cdots  & \tilde{f}_{\tilde{N}}^{(N)}(M_{\textrm{w}})\end{matrix}\right].
  \end{equation}

  Denote the Moore--Penrose pseudoinverse of $\left[\begin{matrix}\mathbf{P}_{f} & \mathbf{P}_{\tilde{f}}\\\mathbf{P}_{f_{\textrm{w}}} & \mathbf{P}_{\tilde{f}_{\textrm{w}}}\end{matrix}\right]$ by $\left[\begin{matrix}\mathbf{P}_{f} & \mathbf{P}_{\tilde{f}}\\\mathbf{P}_{f_{\textrm{w}}} & \mathbf{P}_{\tilde{f}_{\textrm{w}}}\end{matrix}\right]^{\dagger }$. The minimum-norm least-squares solution is
  \begin{equation}\label{equ:equ48}
    \scalebox{0.94}{$\displaystyle \left[\begin{matrix}\mathbf{b}_{i}\\\tilde{\mathbf{b}}_{i}\end{matrix}\right]=\left[\begin{matrix}\mathbf{P}_{f} & \mathbf{P}_{\tilde{f}}\\\mathbf{P}_{f_{\textrm{w}}} & \mathbf{P}_{\tilde{f}_{\textrm{w}}}\end{matrix}\right]^{\dagger }\left[\begin{matrix}\Delta \mathbf{x}_{i}\\\mathbf{0}_{(N+1)\times 1}\end{matrix}\right]=\mathbf{P}\mathbf{A}_{p}\left(\tilde{\mathbf{x}}_{i-1}-\tilde{\mathbf{x}}_{i}\right).$}
  \end{equation}

  The $(N+\tilde{N}+2)\times (N+1)$ matrix $\mathbf{P}$ consists of the leading columns of $\left[\begin{matrix}\mathbf{P}_{f} & \mathbf{P}_{\tilde{f}}\\\mathbf{P}_{f_{\textrm{w}}} & \mathbf{P}_{\tilde{f}_{\textrm{w}}}\end{matrix}\right]^{\dagger }$. Because the terminal targets are zero, only these $N+1$ columns contribute to the solution. Let the coefficient matrix in~\eqref{equ:equ44} be $\mathbf{B}=\left[\begin{matrix}\mathbf{P}_{f} & \mathbf{P}_{\tilde{f}}\\\mathbf{P}_{f_{\textrm{w}}} & \mathbf{P}_{\tilde{f}_{\textrm{w}}}\end{matrix}\right]$ and its right-hand side be $\mathbf{y}$. The system has $2(N+1)$ rows and $2N-N_{1}+1$ columns. Its least-squares residual is $(\mathbf{I}-\mathbf{B}\mathbf{B}^{\dagger })\mathbf{y}$. Both sets of conditions hold exactly if and only if $\mathbf{y}\in {\rm range}(\mathbf{B})$, where ${\rm range}(\mathbf{B})$ is the column space of $\mathbf{B}$. Full column rank of $\mathbf{B}$ ensures uniqueness of the least-squares solution.

  The fitting residual is distinct from the derivative estimation error in Section~\ref{sec:sec3.2}. Even if the fit is exact, the finite-difference error remains at the initial boundary. An inconsistent system introduces a further mismatch at one or both endpoints.

  In vector form, the enhanced smoothing signal $\bar{\mathbf{w}}_{i}$ is
  \begin{equation}\label{equ:equ49}
    \bar{\mathbf{w}}_{i}=[\begin{matrix}\mathbf{Q}_{f} & \mathbf{Q}_{\tilde{f}}\end{matrix}]\mathbf{P}\mathbf{A}_{p}\left(\tilde{\mathbf{x}}_{i-1}-\tilde{\mathbf{x}}_{i}\right),
  \end{equation}
  where the $L\times (\tilde{N}+1)$ matrix $\mathbf{Q}_{\tilde{f}}$ of additional basis function samples is given by
  {\setlength{\arraycolsep}{3pt}
    \begin{equation}\label{equ:equ50}
      \mathbf{Q}_{\tilde{f}} \!=\! \left[\begin{matrix}\tilde{f}_{0}(-M_{\textrm{cp}}) & \tilde{f}_{1}(-M_{\textrm{cp}}) & \cdots  & \tilde{f}_{\tilde{N}}(-M_{\textrm{cp}})\\\tilde{f}_{0}(-M_{\textrm{cp}} \!+\! 1) & \tilde{f}_{1}(-M_{\textrm{cp}} \!+\! 1) & \cdots  & \tilde{f}_{\tilde{N}}(-M_{\textrm{cp}} \!+\! 1)\\\vdots  & \vdots  &  & \vdots \\\tilde{f}_{0}(M_{\textrm{w}}) & \tilde{f}_{1}(M_{\textrm{w}}) & \cdots  & \tilde{f}_{\tilde{N}}(M_{\textrm{w}})\end{matrix}\right].
  \end{equation}}

  We extend the correction by zero outside the interval in Fig.~\ref{fig:fig2} and add it to the CP-extended symbol as in~\eqref{equ:equ20}. The dashed path in Fig.~\ref{fig:fig3} implements the enhanced algorithm.

  Algorithm~\ref{alg:alg2} uses the same sample buffer and central-difference weights as Algorithm~\ref{alg:alg1}. Only the synthesis matrix changes.

  \AlgorithmTwo

  For Algorithm~\ref{alg:alg2}, we precompute $[\begin{matrix}\mathbf{Q}_{f} & \mathbf{Q}_{\tilde{f}}\end{matrix}]\mathbf{P}$ as an $L\times (N+1)$ real matrix and evaluate~\eqref{equ:equ49} in the order $\left([\begin{matrix}\mathbf{Q}_{f} & \mathbf{Q}_{\tilde{f}}\end{matrix}]\mathbf{P}\right)\left(\mathbf{A}_{p}\left(\tilde{\mathbf{x}}_{i-1}-\tilde{\mathbf{x}}_{i}\right)\right)$. The additional basis functions enlarge the offline least-squares problem. The matrix used during transmission retains the dimensions of its counterpart in Algorithm~\ref{alg:alg1}. Under Implementation~1, the two algorithms therefore require the same numbers of multiplications and additions per symbol. The cost expressions in Section~\ref{sec:sec3.3.4} apply to both.

  \subsection{Effect of the Terminal Constraints}\label{sec:sec4.2}

  We use the simulation parameters, difference accuracy, channels, and receiver of Section~\ref{sec:sec3}. Unless stated otherwise, Algorithm~\ref{alg:alg2} uses a Hann window for each basis. Comparing the algorithms at equal smoothing lengths isolates the effect of the terminal constraints.

  \subsubsection{PSD and ACLR}\label{sec:sec4.2.1}

\begin{figure}[!tbp]
    \centering
    \includegraphics[width=.96\linewidth]{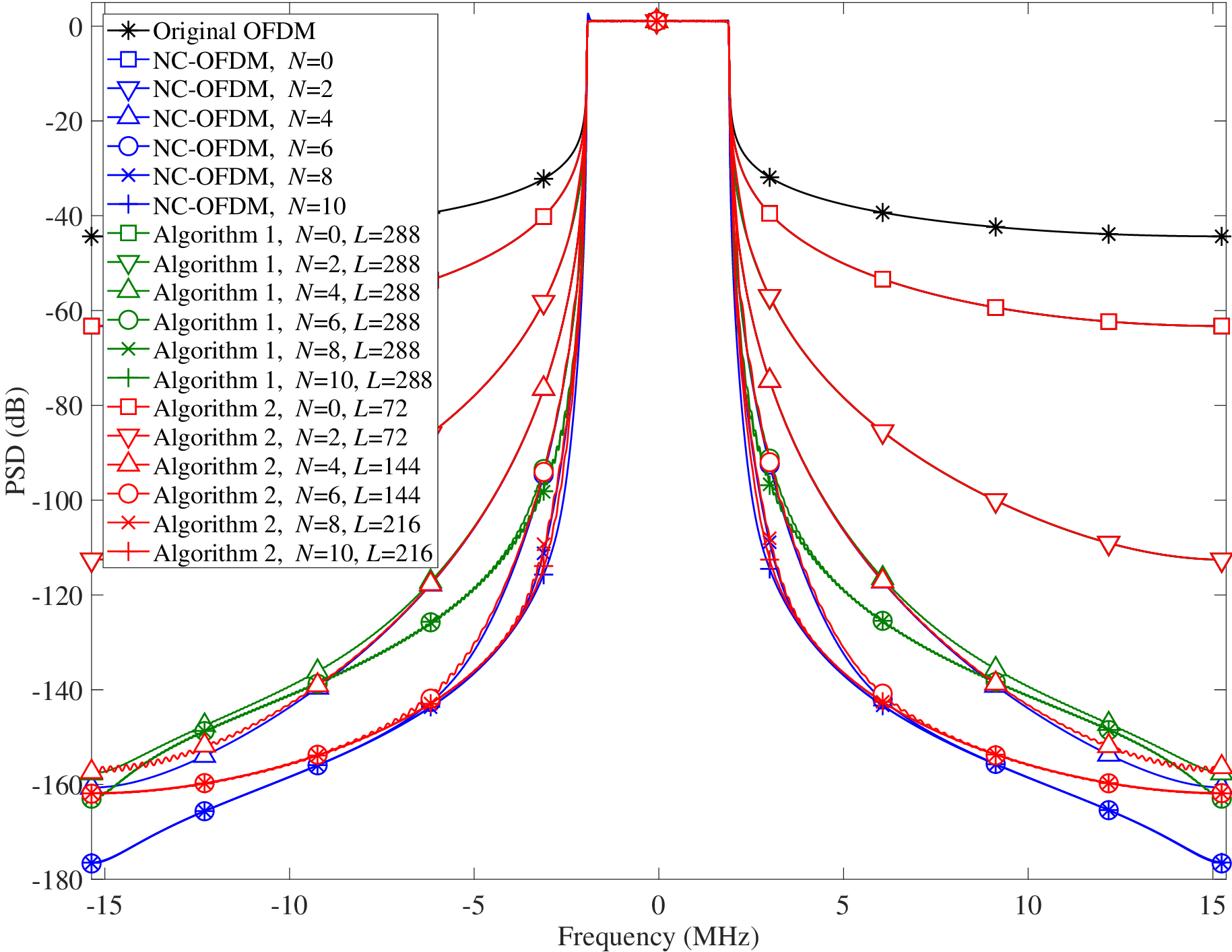}
    \caption{PSDs of NC-OFDM and the basic and enhanced S-OFDM algorithms.}
    \label{fig:fig20}
  \end{figure}

  Fig.~\ref{fig:fig20} compares NC-OFDM with Algorithms~\ref{alg:alg1} and~\ref{alg:alg2}. Algorithm~\ref{alg:alg1} uses $L=288$ throughout. For Algorithm~\ref{alg:alg2}, the smoothing lengths at $N=6,8,10$ are $L=144,216,216$, respectively. As $N$ increases, the spectrum of Algorithm~\ref{alg:alg2} approaches that of NC-OFDM over a broad frequency range and falls below that of Algorithm~\ref{alg:alg1} at large offsets. Because the lengths differ, the curves reflect the combined effects of smoothing length and terminal constraints.

\begin{figure}[!tbp]
    \centering
    \includegraphics[width=.96\linewidth]{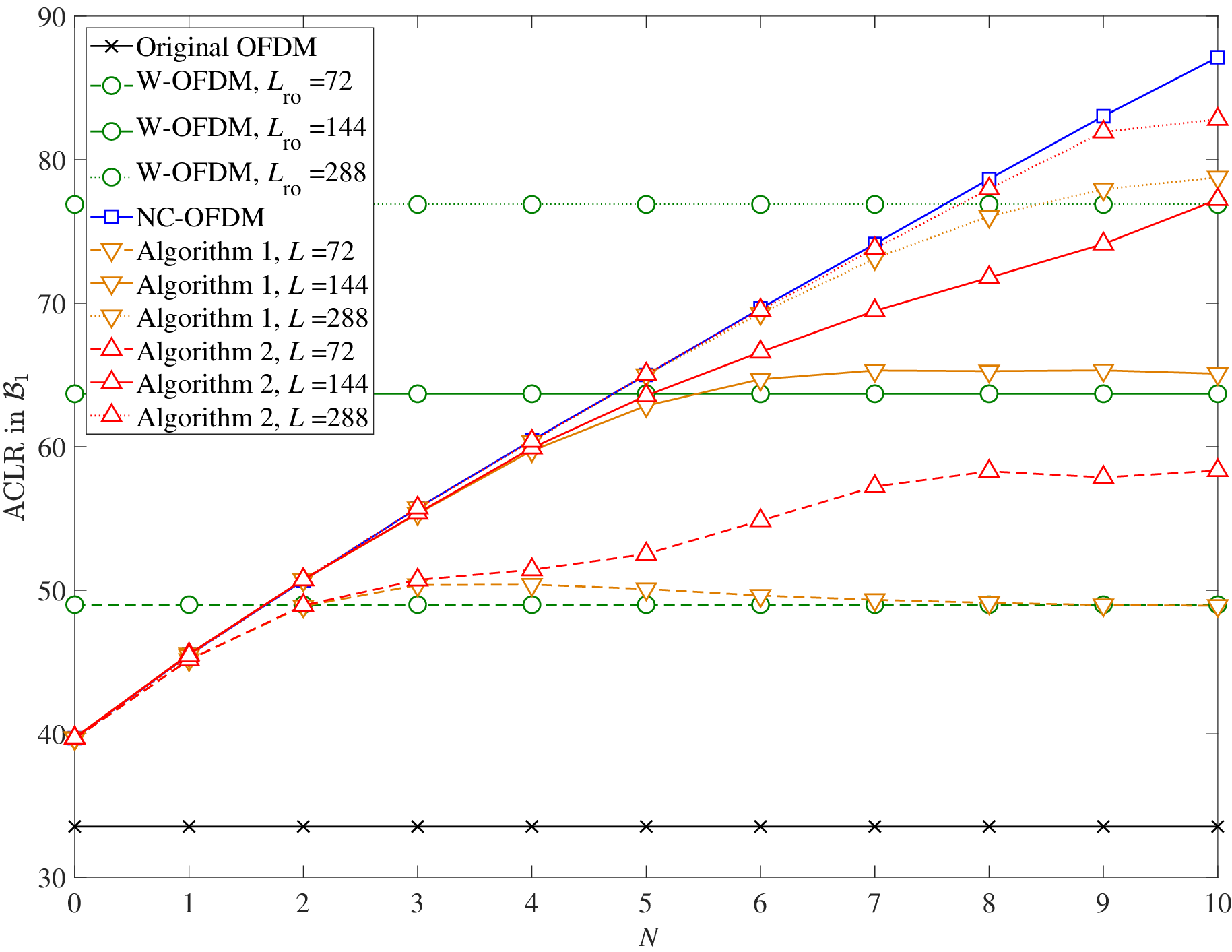}
    \caption{Near-band ACLR of the basic and enhanced algorithms in $\mathcal{B}_{1}$.}
    \label{fig:fig21}
  \end{figure}

\begin{figure}[!tbp]
    \centering
    \includegraphics[width=.96\linewidth]{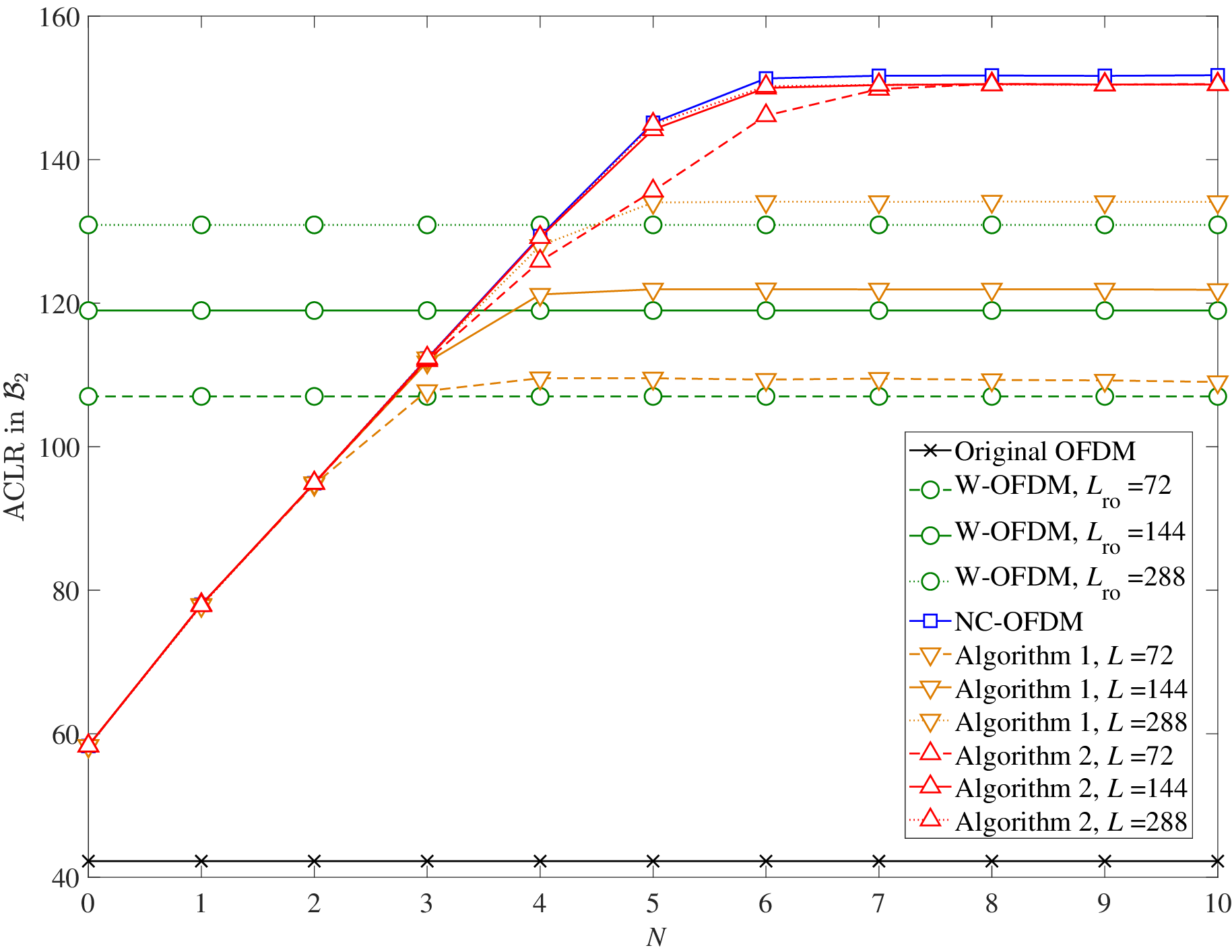}
    \caption{Far-band ACLR of the basic and enhanced algorithms in $\mathcal{B}_{2}$.}
    \label{fig:fig22}
  \end{figure}

  Figs.~\ref{fig:fig21} and~\ref{fig:fig22} compare Algorithms~\ref{alg:alg1} and~\ref{alg:alg2} at equal $L$ in $\mathcal{B}_{1}$ and $\mathcal{B}_{2}$, respectively. Conventional OFDM, W-OFDM, and NC-OFDM provide the reference levels.

  At low orders, the two algorithms yield similar near-band ACLRs for $L=72,144,288$ (Fig.~\ref{fig:fig21}). As $N$ increases, the ACLR of Algorithm~\ref{alg:alg2} continues to rise after that of Algorithm~\ref{alg:alg1} has leveled off. At $N=10$, Algorithm~\ref{alg:alg2} reaches 58.3, 77.2, and 82.8~dB, respectively, about 9, 12, and 4~dB above Algorithm~\ref{alg:alg1} at the same lengths.

  Algorithm~\ref{alg:alg2} approximately matches W-OFDM at $N=2,L=72$ and $N=5,L=144$. At $N=8,L=288$, its ACLR of about 78~dB slightly exceeds that of W-OFDM at $L_{\rm ro}=288$. At higher $N$, both $L=144$ and 288 can outperform the corresponding W-OFDM settings. Even with terminal constraints, the smoothing length still limits suppression in $\mathcal{B}_{1}$.

  The gain from Algorithm~\ref{alg:alg2} is larger in $\mathcal{B}_{2}$ than in $\mathcal{B}_{1}$ (Fig.~\ref{fig:fig22}). At low orders, both algorithms closely follow NC-OFDM. As $N$ increases, the ACLR of Algorithm~\ref{alg:alg1} approaches a limit set by $L$. The ACLR of Algorithm~\ref{alg:alg2} continues to rise. At $N=3,L=72$, it reaches 112--113~dB, about 5--6~dB above W-OFDM at $L_{\rm ro}=72$. At $N=4$, the ACLR for $L=144$ and 288 is about 129~dB, close to W-OFDM at $L_{\rm ro}=288$. For $N\geq 7$, Algorithm~\ref{alg:alg2} reaches 150--151~dB at all three lengths, close to the 152~dB of NC-OFDM. A longer correction can therefore improve suppression in $\mathcal{B}_{1}$ (Fig.~\ref{fig:fig21}) even when the shortest correction already approaches the high-order limit in $\mathcal{B}_{2}$.

  \subsubsection{BER}\label{sec:sec4.2.2}

\begin{figure}[!tbp]
    \centering
    \includegraphics[width=.96\linewidth]{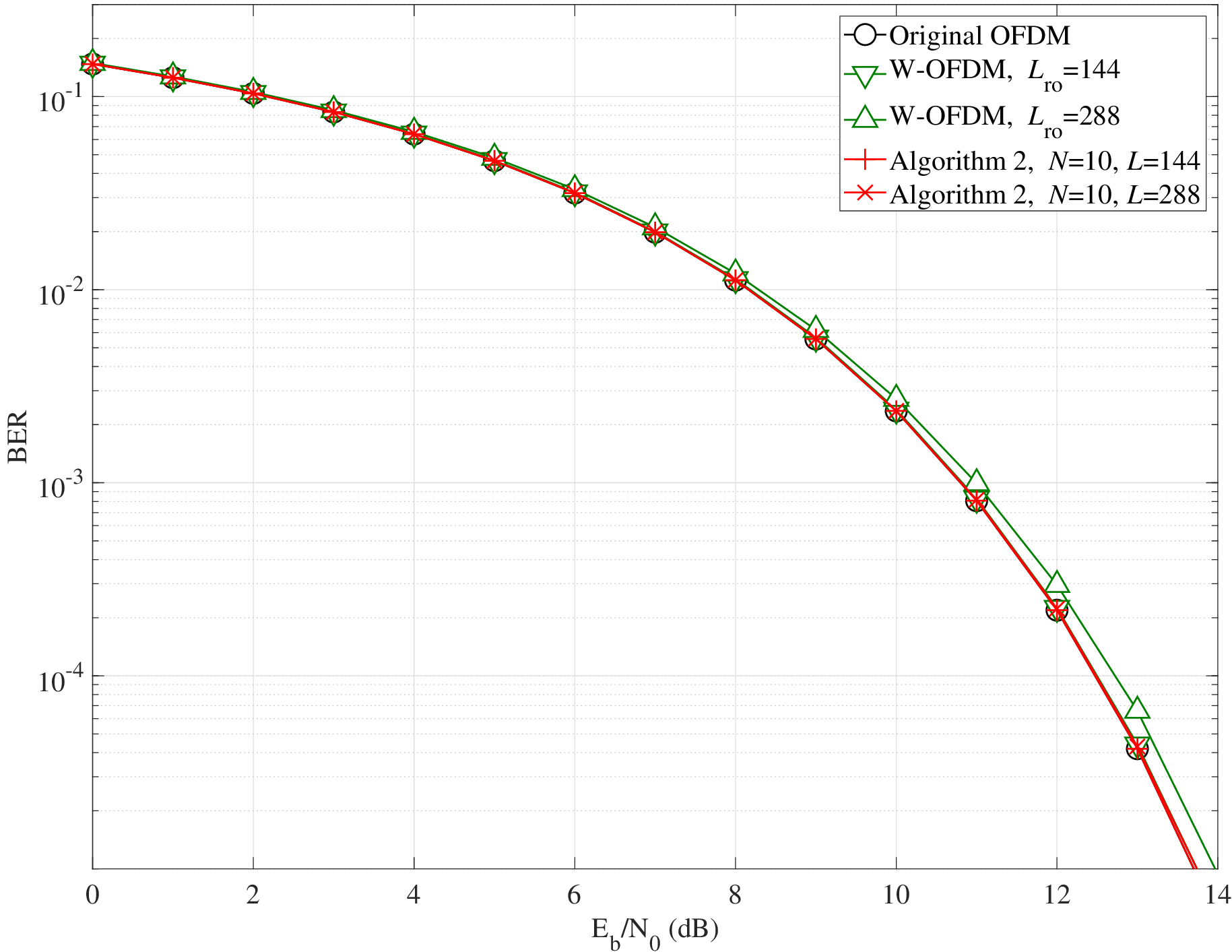}
    \caption{BER for Algorithm~\ref{alg:alg2} in AWGN.}
    \label{fig:fig23}
  \end{figure}

  For $N=10$ and $L=144,288$, the BER curves of Algorithm~\ref{alg:alg2} and conventional OFDM nearly coincide around $\textrm{BER}=10^{-3}$ in AWGN (Fig.~\ref{fig:fig23}). W-OFDM at $L_{\rm ro}=144$ also follows this baseline. At $L_{\rm ro}=288$, W-OFDM requires about 0.2~dB more $\textrm{E}_{\textrm{b}}\textrm{/N}_{\textrm{0}}$ to achieve $\textrm{BER}=10^{-3}$. Under these conditions, Algorithm~\ref{alg:alg2} achieves the ACLR gains in Figs.~\ref{fig:fig21} and~\ref{fig:fig22} with little change in BER.

\begin{figure}[!tbp]
    \centering
    \includegraphics[width=.96\linewidth]{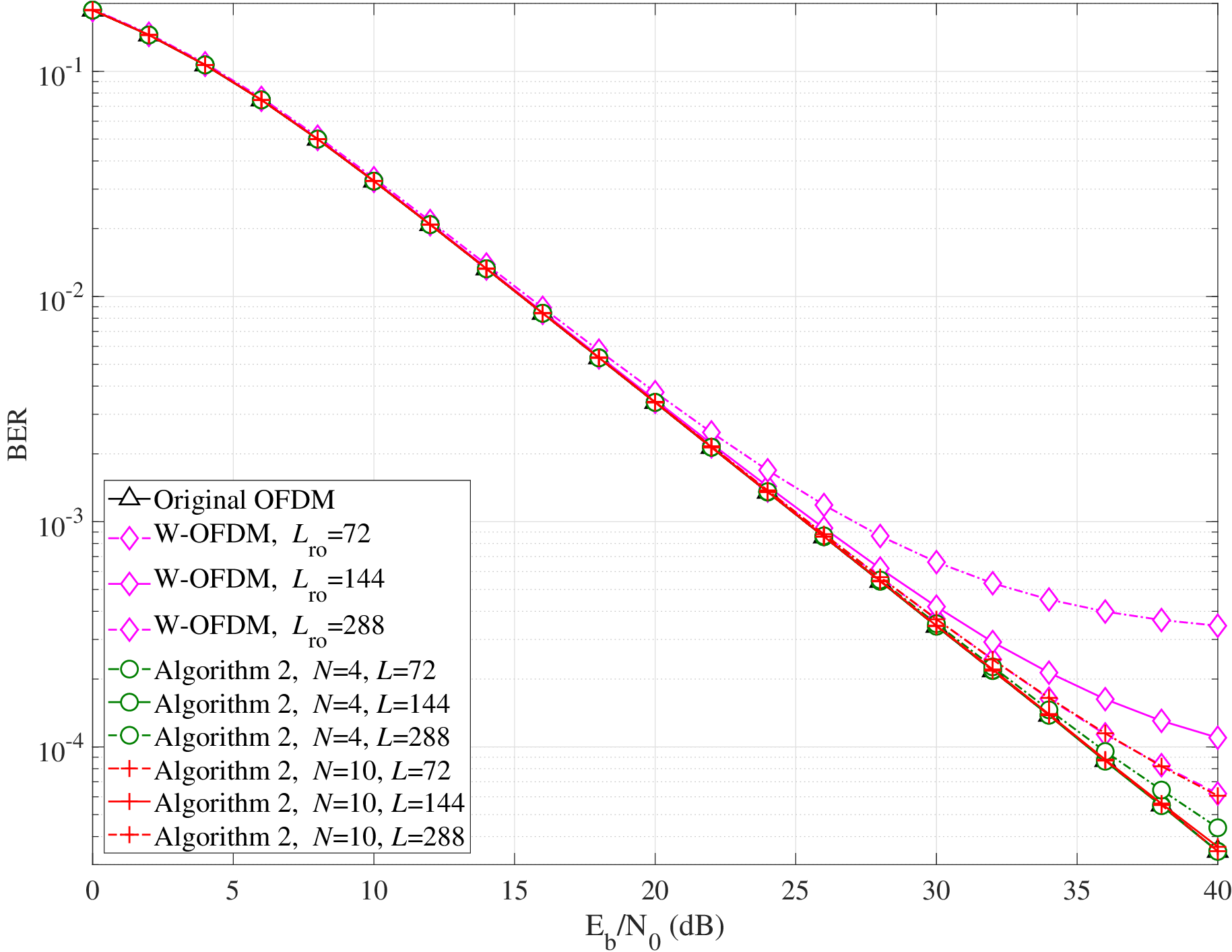}
    \caption{BER for Algorithm~\ref{alg:alg2} in EVA Rayleigh fading ($f_{\textrm{D}}=0$~Hz).}
    \label{fig:fig24}
  \end{figure}

\begin{figure}[!tbp]
    \centering
    \includegraphics[width=.96\linewidth]{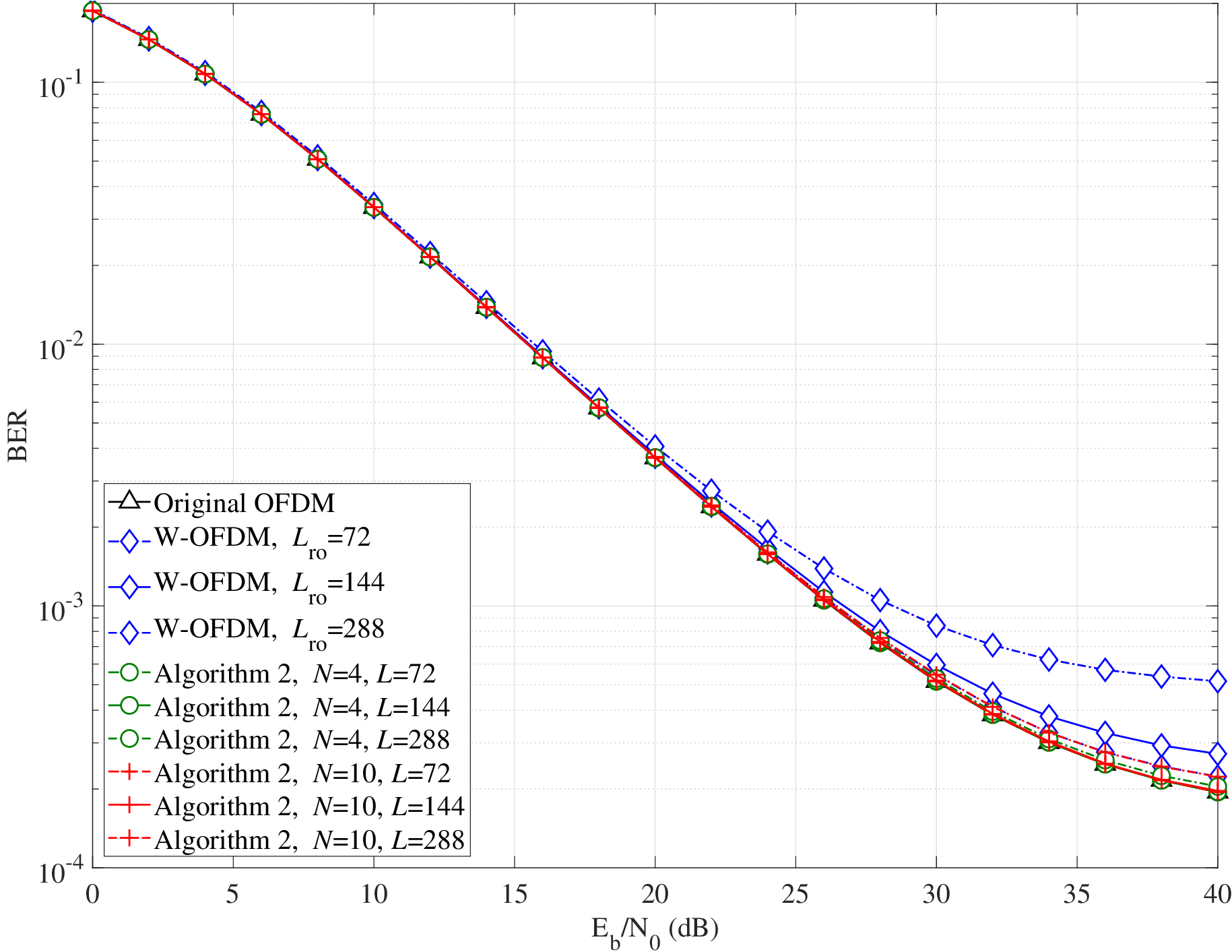}
    \caption{BER for Algorithm~\ref{alg:alg2} in EVA Rayleigh fading ($f_{\textrm{D}}=111.11$~Hz).}
    \label{fig:fig25}
  \end{figure}

  Figs.~\ref{fig:fig24} and~\ref{fig:fig25} compare conventional OFDM, W-OFDM, and Algorithm~\ref{alg:alg2} in static ($f_{\textrm{D}}=0$) and time-varying EVA fading (maximum Doppler shift $f_{\textrm{D}}=111.11$~Hz), respectively. We use $L_{\rm ro}=72,144,288$ for W-OFDM and test Algorithm~\ref{alg:alg2} at $N=4,10$ and $L=72,144,288$.

  At $\textrm{BER}=10^{-3}$ in the static channel (Fig.~\ref{fig:fig24}), Algorithm~\ref{alg:alg2} requires about 0--0.2~dB more $\textrm{E}_{\textrm{b}}\textrm{/N}_{\textrm{0}}$ than conventional OFDM. For W-OFDM at $L_{\rm ro}=72,144,288$, the corresponding $\textrm{E}_{\textrm{b}}\textrm{/N}_{\textrm{0}}$ penalties are about 0.1, 0.4, and 1.8~dB, respectively. At $\textrm{BER}=10^{-4}$, the penalty for Algorithm~\ref{alg:alg2} increases with the smoothing length. The additional $\textrm{E}_{\textrm{b}}\textrm{/N}_{\textrm{0}}$ required at $N=10$ and $L=288$ is about 1.4~dB. W-OFDM at $L_{\rm ro}=144$ requires about 5~dB more $\textrm{E}_{\textrm{b}}\textrm{/N}_{\textrm{0}}$, and the curve for $L_{\rm ro}=288$ levels off at $\textrm{BER}=3\times 10^{-4}$.

  In time-varying fading (Fig.~\ref{fig:fig25}), Algorithm~\ref{alg:alg2} at $N=4,10$ requires about 0--0.2~dB more bit SNR than conventional OFDM at $\textrm{BER}=10^{-3}$. W-OFDM at $L_{\rm ro}=72,144,288$ incurs penalties of about 0.2, 0.4, and 2.2~dB, respectively, with the largest loss at $L_{\rm ro}=288$. Compared with Fig.~\ref{fig:fig24}, time variation flattens the BER curves at high $\textrm{E}_{\textrm{b}}\textrm{/N}_{\textrm{0}}$ for both conventional OFDM and Algorithm~\ref{alg:alg2}. At all three lengths, Algorithm~\ref{alg:alg2} avoids most of the loss associated with a long W-OFDM roll-off.

  At both Doppler shifts, Algorithm~\ref{alg:alg2} incurs little loss at the target BER. The small separation between the BER curves, however, gives no indication of the peaks that a short correction can produce.

  \subsubsection{PAPR}\label{sec:sec4.2.3}

\begin{figure}[!tbp]
    \centering
    \includegraphics[width=.96\linewidth]{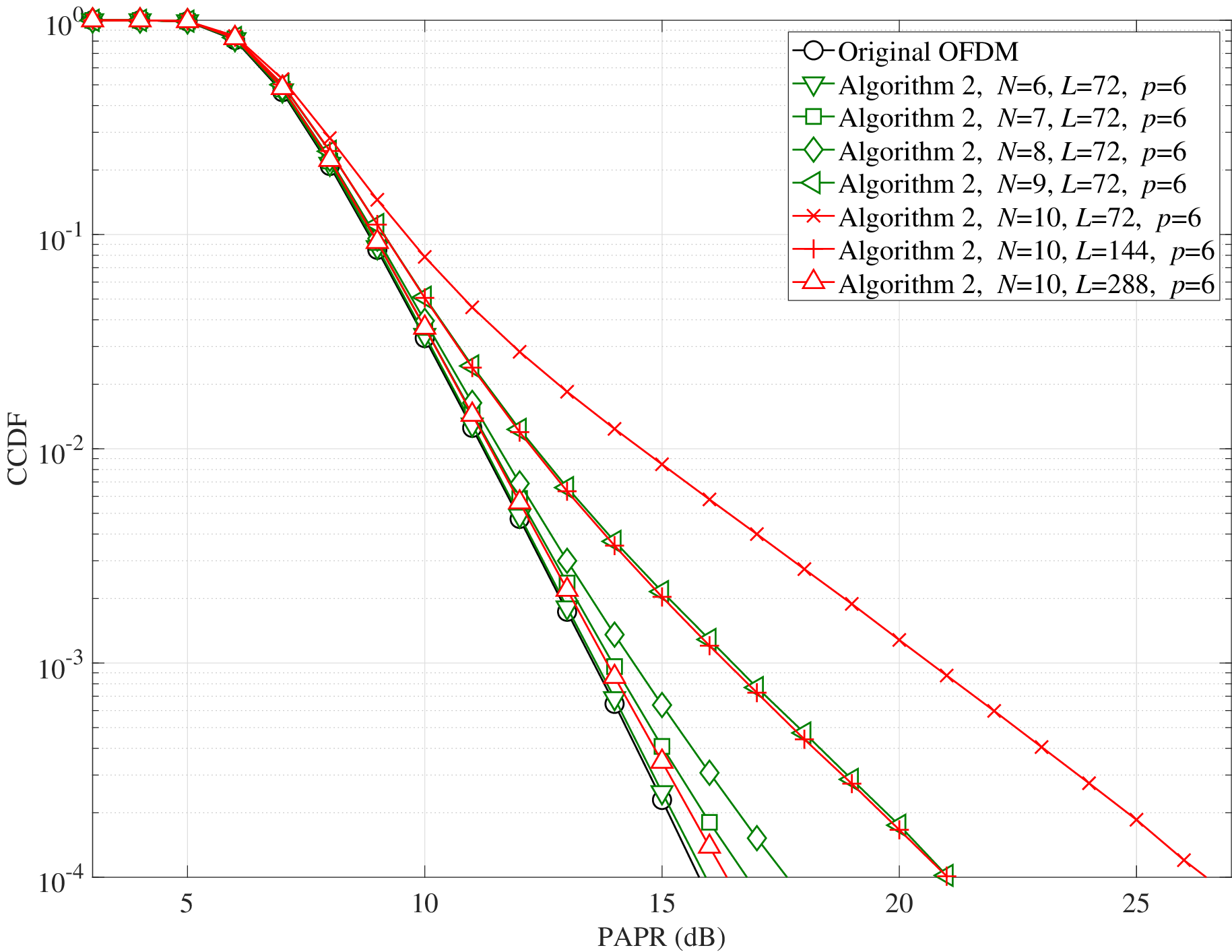}
    \caption{Single-symbol PAPR CCDFs for Algorithm~\ref{alg:alg2} at different $N$ and $L$.}
    \label{fig:fig26}
  \end{figure}

\begin{figure}[!tbp]
    \centering
    \includegraphics[width=.96\linewidth]{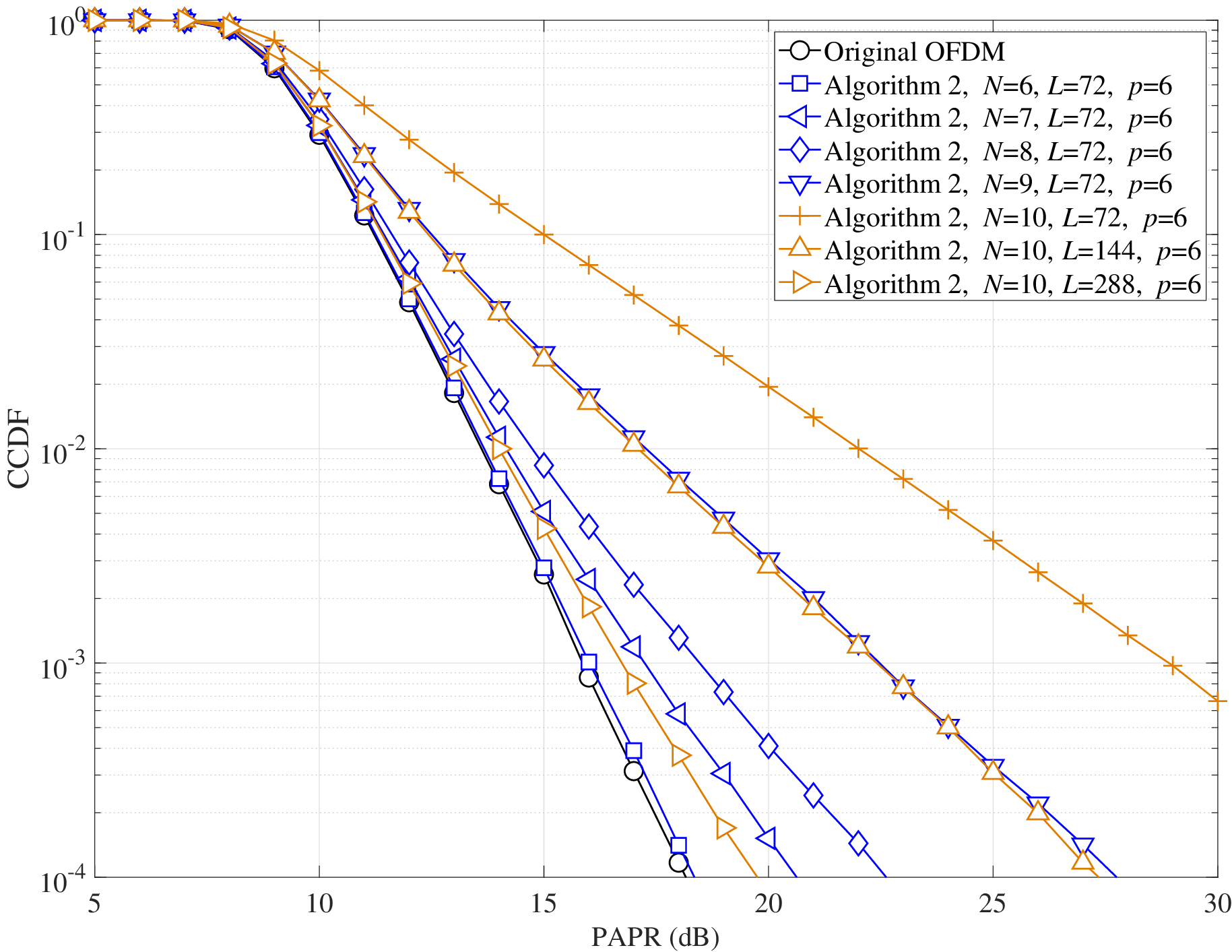}
    \caption{PAPR CCDFs over 10 consecutive symbols for Algorithm~\ref{alg:alg2} at different $N$ and $L$.}
    \label{fig:fig27}
  \end{figure}

  Figs.~\ref{fig:fig26} and~\ref{fig:fig27} compare the PAPR distributions of conventional OFDM and Algorithm~\ref{alg:alg2} over one and 10 symbols, respectively. To separate the effects of $N$ and $L$, we vary $N$ at $L=72$ and then vary $L$ at $N=10$.

  Short, high-order corrections produce the largest peaks in Algorithm~\ref{alg:alg2} (Fig.~\ref{fig:fig26}). At $\textrm{CCDF}=10^{-3}$ with $L=72$, the single-symbol PAPR for $N=6$ is close to that of conventional OFDM. For $N=7,8,9,10$, the increases are about 0.4, 0.8, 2.9, and 7.1~dB, respectively. The steepest rise occurs as $N$ increases from 9 to 10. At $N=10$, increasing $L$ from 72 to 144 and 288 reduces the penalty from about 7.1~dB to 2.8 and 0.3~dB, respectively.

  Over 10 symbols, the penalty is larger (Fig.~\ref{fig:fig27}). At $\textrm{CCDF}=10^{-3}$ with $L=72$, the increases in PAPR for $N=6,7,8,9$ are about 0.2, 1.4, 2.6, and 6.6~dB, reaching about 13.1~dB at $N=10$. With $N=10$ fixed, increasing $L$ to 144 and 288 reduces the penalty to about 6.5 and 0.9~dB, respectively. The single-symbol measurement in Fig.~\ref{fig:fig26} understates the penalty over a longer interval.

  At fixed $N$, increasing $L$ reduces the peak power penalty but raises the synthesis cost. For large $N$ and small $L$, changing the truncation window offers another way to limit the peaks.

  \subsection{Modified Hann Window}\label{sec:sec4.3}

  At large $N$ and small $L$, we reduce peaks by replacing the Hann window $g_{2}(m)$ of the second set of basis functions in Algorithm~\ref{alg:alg2} with its fifth power ($\textrm{Hann}^{5}$). This window belongs to the cosine-power family in~\cite{Harris1978}. We keep the first set of basis functions and recompute the second set and the pseudoinverse. Since the modification changes both the basis functions and their weights, we compare PAPR, ACLR, and BER at matched orders and lengths.

  \subsubsection{PAPR}\label{sec:sec4.3.1}

\begin{figure}[!tbp]
    \centering
    \includegraphics[width=.96\linewidth]{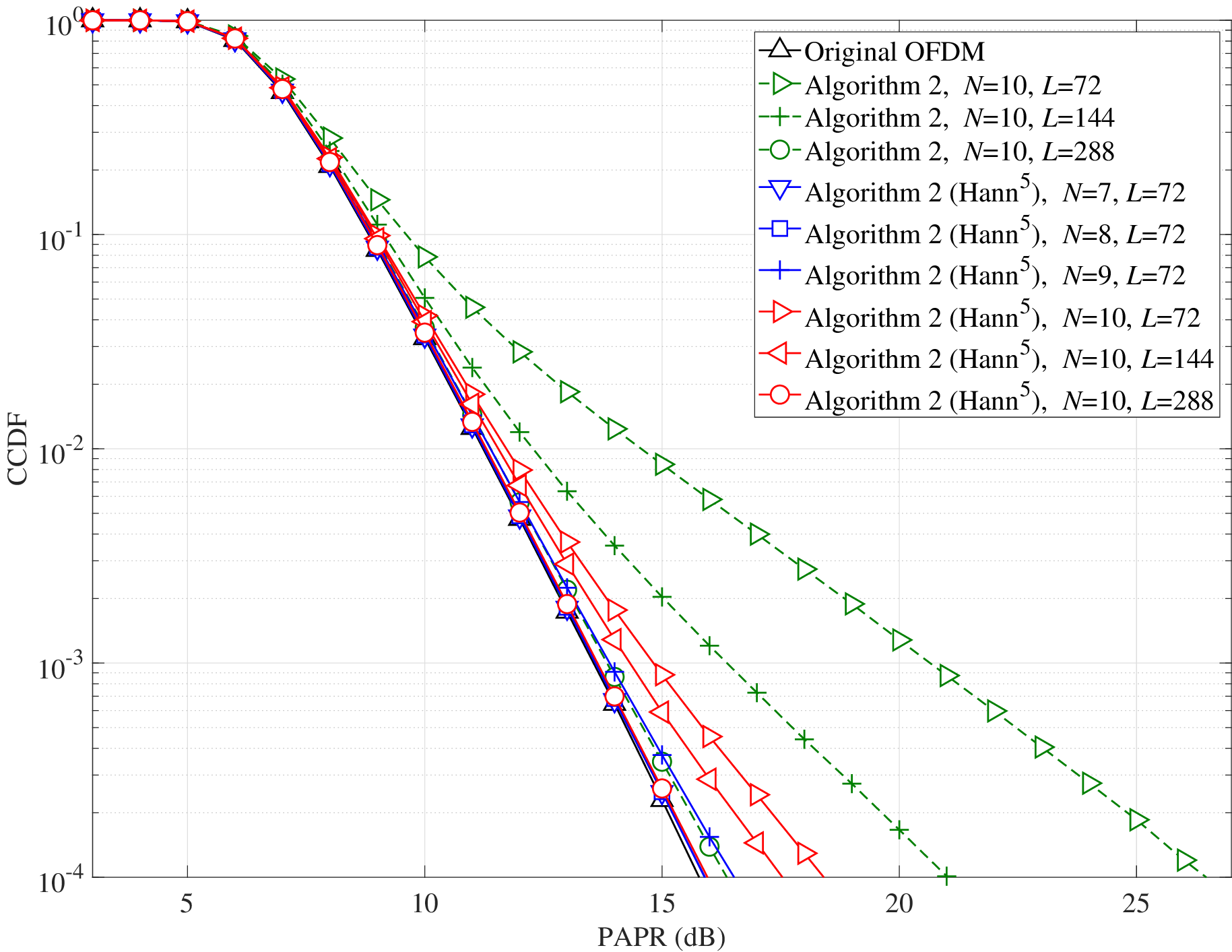}
    \caption{Single-symbol PAPR CCDFs for Algorithm~\ref{alg:alg2} with different windows on the second basis.}
    \label{fig:fig28}
  \end{figure}

\begin{figure}[!tbp]
    \centering
    \includegraphics[width=.96\linewidth]{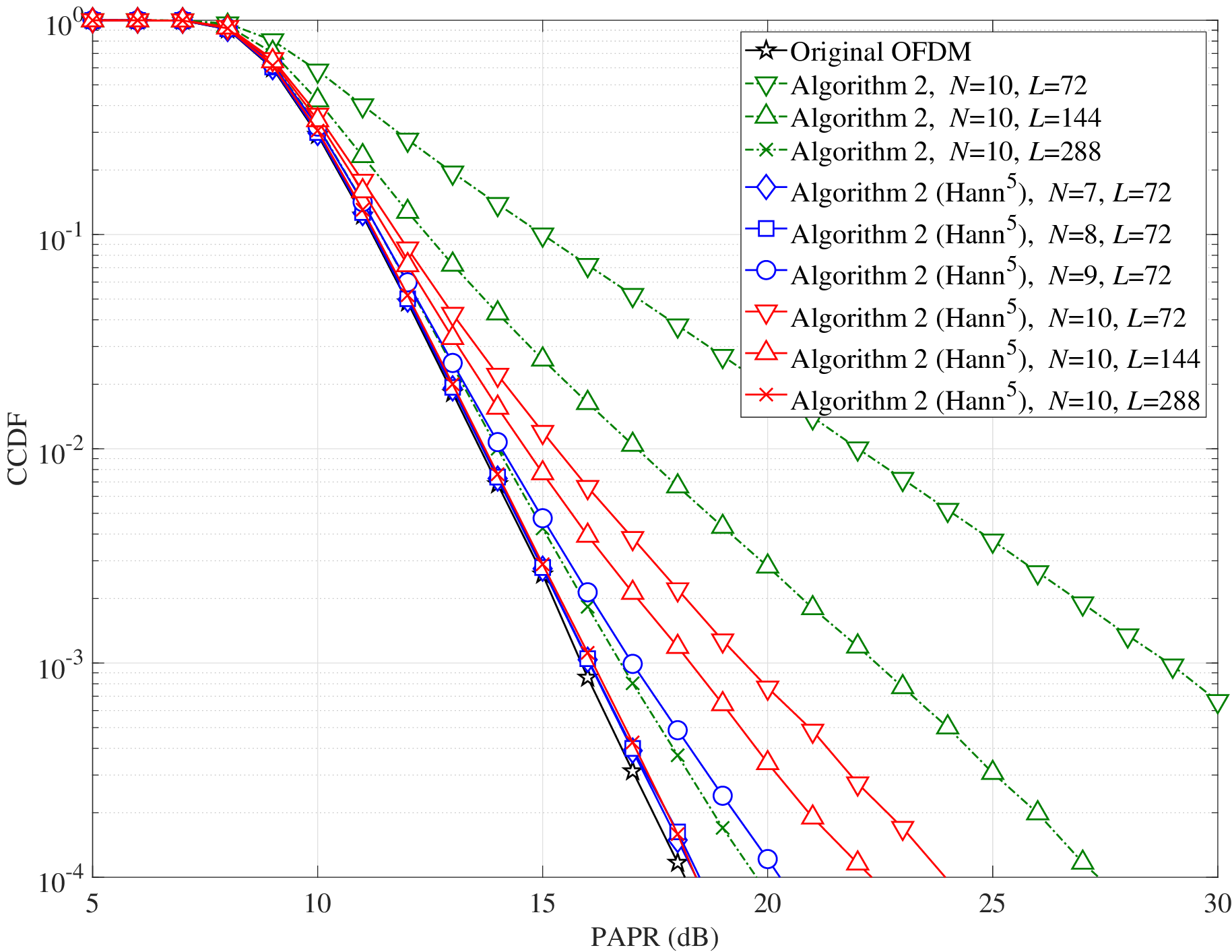}
    \caption{PAPR CCDFs over 10 consecutive symbols for Algorithm~\ref{alg:alg2} with different windows on the second basis.}
    \label{fig:fig29}
  \end{figure}

  Figs.~\ref{fig:fig28} and~\ref{fig:fig29} compare the PAPR of conventional OFDM and Algorithm~\ref{alg:alg2} with the Hann and $\textrm{Hann}^{5}$ windows over one and 10 consecutive symbols, respectively.

  For a single symbol (Fig.~\ref{fig:fig28}), the $\textrm{Hann}^{5}$ window keeps PAPR close to that of conventional OFDM at $L=72$ and $N=7,8$. At $N=9$, the increase at $\textrm{CCDF}=10^{-3}$ is about 0.3~dB. For $N=10$, the increases at $L=72,144,288$ and $\textrm{CCDF}=10^{-3}$ are about 1.3, 0.8, and 0.1~dB, respectively. At $N=10$, these penalties are about 5.8, 2.0, and 0.2~dB below those of Algorithm~\ref{alg:alg2} with the conventional Hann window. The largest reduction occurs at $L=72$, where PAPR still exceeds that of conventional OFDM by about 1.3~dB.

  Over 10 symbols (Fig.~\ref{fig:fig29}), the $\textrm{Hann}^{5}$ window at $L=72$ increases PAPR relative to conventional OFDM by about 0.2~dB for $N=7,8$ and 1.1~dB for $N=9$ at $\textrm{CCDF}=10^{-3}$. At $N=10$, the increases for $L=72,144,288$ are about 3.6, 2.4, and 0.3~dB. These penalties are 9.4, 4.1, and 0.6~dB smaller than those of Algorithm~\ref{alg:alg2} with the conventional Hann window. As in Fig.~\ref{fig:fig28}, the shortest correction benefits most from the modified window.

  The $\textrm{Hann}^{5}$ window limits peaks without extending the correction. Whether the reduction justifies the change in window depends on which adjacent band needs protection.

  \subsubsection{ACLR}\label{sec:sec4.3.2}

\begin{figure}[!tbp]
    \centering
    \includegraphics[width=.96\linewidth]{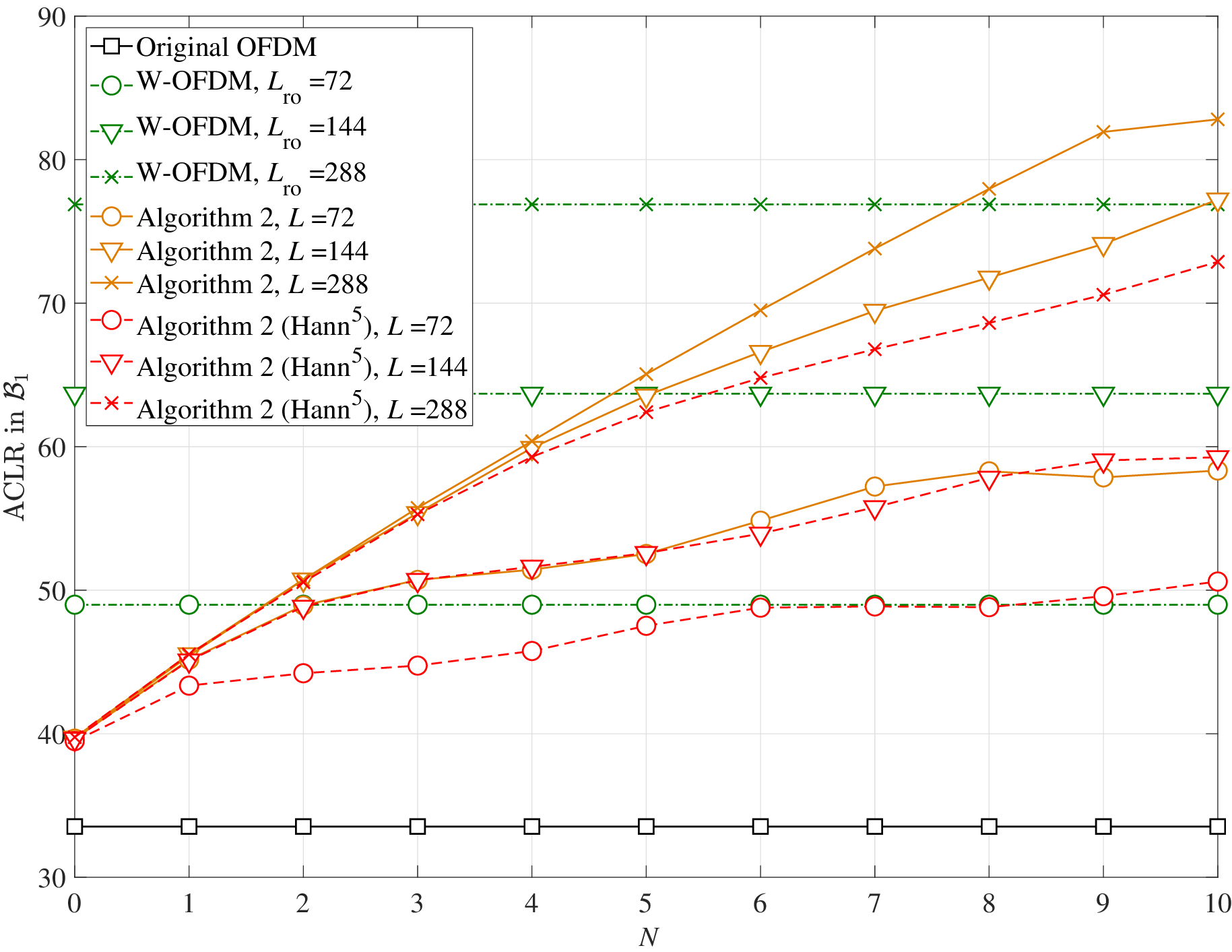}
    \caption{ACLR for Algorithm~\ref{alg:alg2} with different second windows in the nearer adjacent band $\mathcal{B}_{1}$.}
    \label{fig:fig30}
  \end{figure}

\begin{figure}[!tbp]
    \centering
    \includegraphics[width=.96\linewidth]{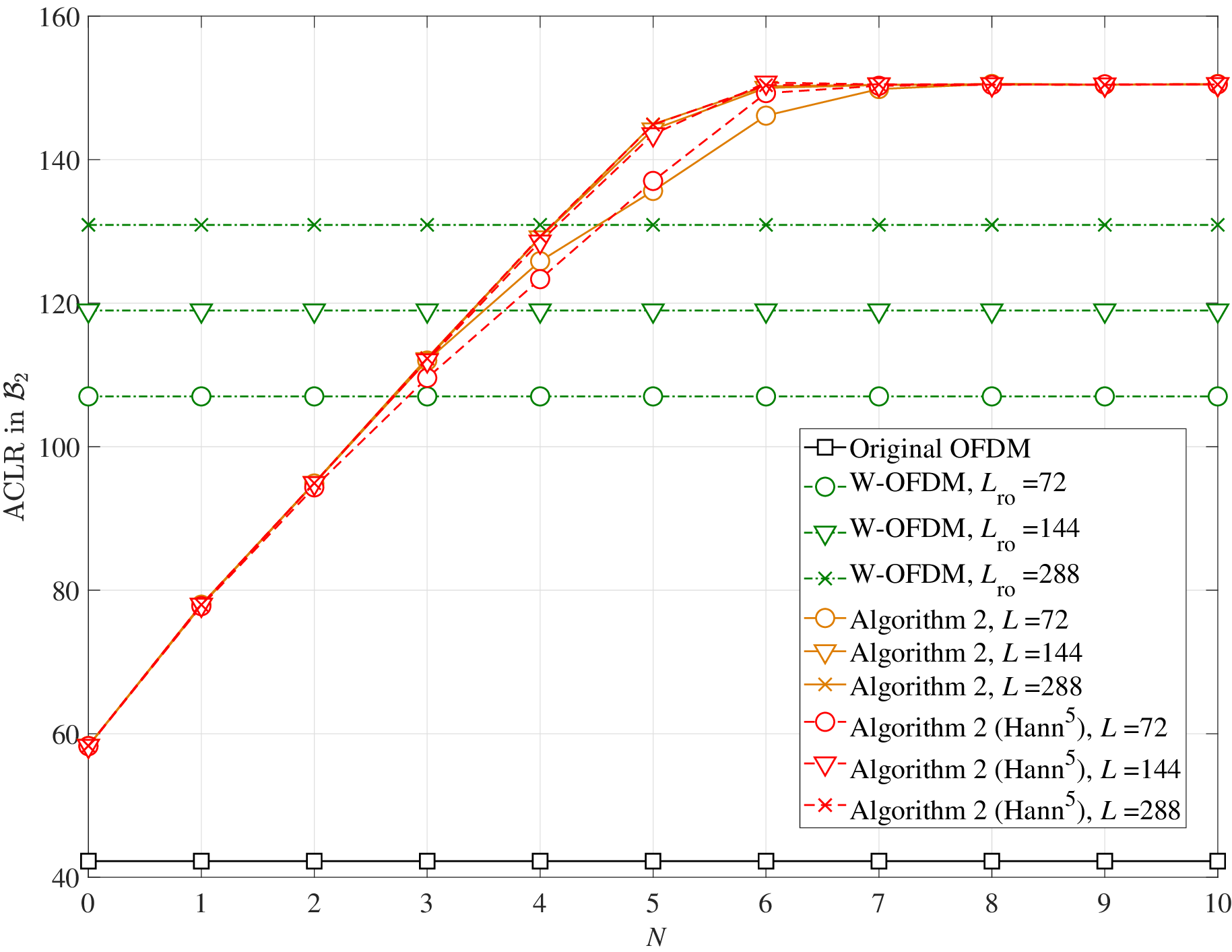}
    \caption{ACLR for Algorithm~\ref{alg:alg2} with different second windows in the farther adjacent band $\mathcal{B}_{2}$.}
    \label{fig:fig31}
  \end{figure}

  Figs.~\ref{fig:fig30} and~\ref{fig:fig31} compare the Hann and $\textrm{Hann}^{5}$ windows in Algorithm~\ref{alg:alg2} in $\mathcal{B}_{1}$ and $\mathcal{B}_{2}$, respectively. The first window remains fixed. Conventional OFDM and W-OFDM provide the reference levels.

  The peak reduction comes at the expense of near-band ACLR (Fig.~\ref{fig:fig30}). With the $\textrm{Hann}^{5}$ window at $N=10$, the ACLRs are 50.6, 59.3, and 72.9~dB for $L=72,144,288$, respectively. These values are about 7.7, 17.9, and 9.9~dB below the 58.3, 77.2, and 82.8~dB obtained with the conventional Hann window. All three still exceed the 33.5~dB of conventional OFDM.

  For example, $L=72$ with $N=6,7,8$ or $L=144$ with $N=2$ approaches W-OFDM at $L_{\rm ro}=72$. The setting $L=288$ with $N=6$ approaches W-OFDM at $L_{\rm ro}=144$. The longest W-OFDM roll-off, $L_{\rm ro}=288$, gives about 76.9~dB in $\mathcal{B}_{1}$. The modified design at $N=10$ and $L=288$ reaches about 72.9~dB, falling short by about 4.0~dB.

  The change in window affects the farther band (Fig.~\ref{fig:fig31}) less than the nearer band (Fig.~\ref{fig:fig30}). At $N=3,L=72$, the modified design reaches about 110~dB, roughly 3~dB above W-OFDM at $L_{\rm ro}=72$. At $N=4$ and $L=72$, it reaches about 124~dB and exceeds W-OFDM at $L_{\rm ro}=144$. At $N=4$ and $L=144,288$, it reaches about 129 and 130~dB, respectively, close to W-OFDM at $L_{\rm ro}=288$. As $N$ increases, the Hann and $\textrm{Hann}^{5}$ curves converge. At $N\geq 7$, both level off near 150--151~dB for all lengths.

  The tradeoff is clearest for Algorithm~\ref{alg:alg2} at $(N,L)=(10,72)$. Switching to $\textrm{Hann}^{5}$ reduces the 10-symbol PAPR by about 9.4~dB and lowers ACLR in $\mathcal{B}_{1}$ by about 7.7~dB. ACLR in $\mathcal{B}_{2}$ remains near 150~dB (Figs.~\ref{fig:fig29}, \ref{fig:fig30}, and~\ref{fig:fig31}). A stringent near-band requirement can therefore rule out the modified window even when it substantially reduces PAPR.

  \subsubsection{BER}\label{sec:sec4.3.3}

\begin{figure}[!tbp]
    \centering
    \includegraphics[width=.96\linewidth]{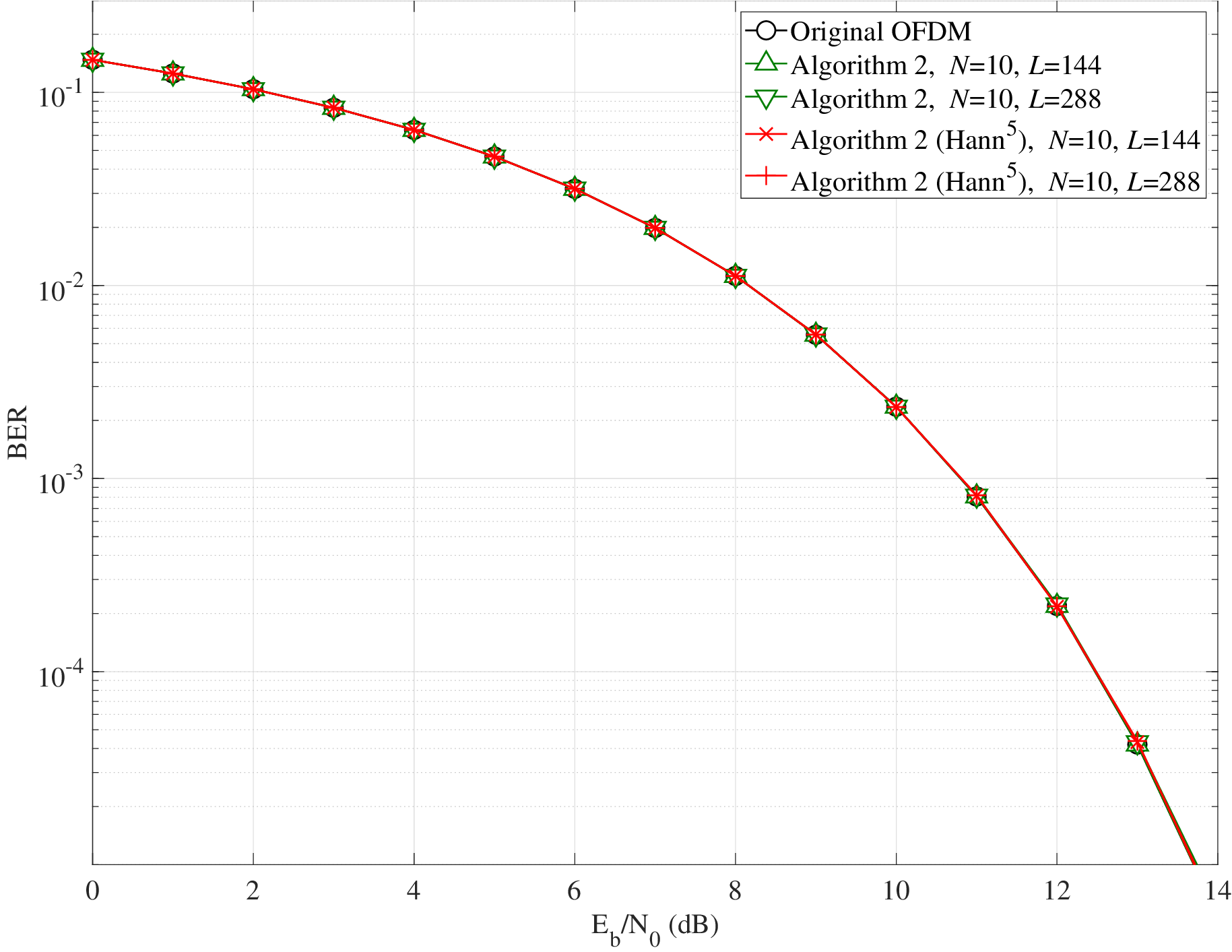}
    \caption{BER for Algorithm~\ref{alg:alg2} in AWGN with different windows on the second basis.}
    \label{fig:fig32}
  \end{figure}

  Fig.~\ref{fig:fig32} compares conventional OFDM with Algorithm~\ref{alg:alg2} using the Hann and $\textrm{Hann}^{5}$ windows in AWGN. For $N=10$ and $L=144,288$, all four S-OFDM curves coincide with conventional OFDM at the resolution shown. The peak reductions in Figs.~\ref{fig:fig28} and~\ref{fig:fig29} incur no discernible BER penalty in these AWGN tests.

\begin{figure}[!tbp]
    \centering
    \includegraphics[width=.96\linewidth]{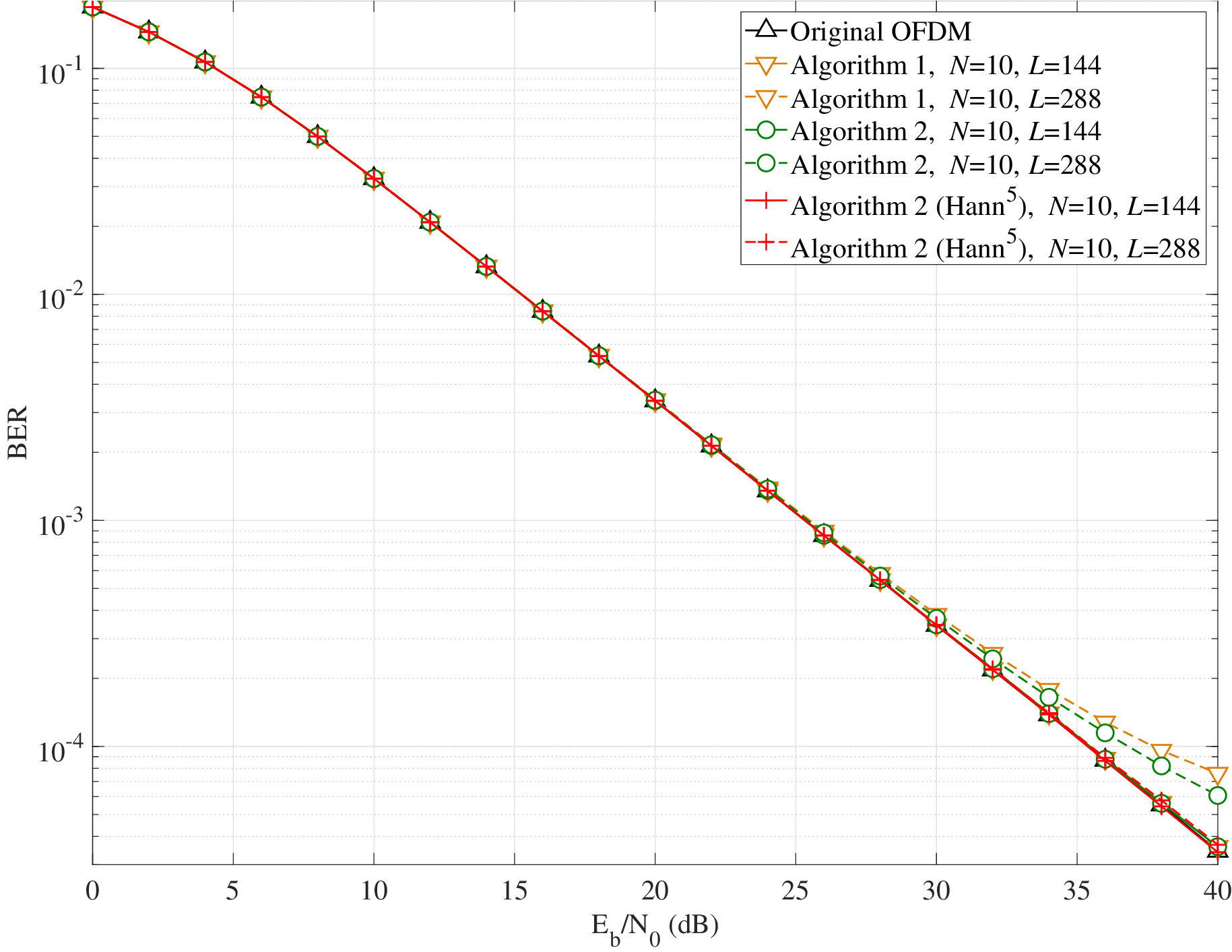}
    \caption{BER of the three S-OFDM variants in EVA Rayleigh fading ($f_{\textrm{D}}=0$~Hz).}
    \label{fig:fig33}
  \end{figure}

\begin{figure}[!tbp]
    \centering
    \includegraphics[width=.96\linewidth]{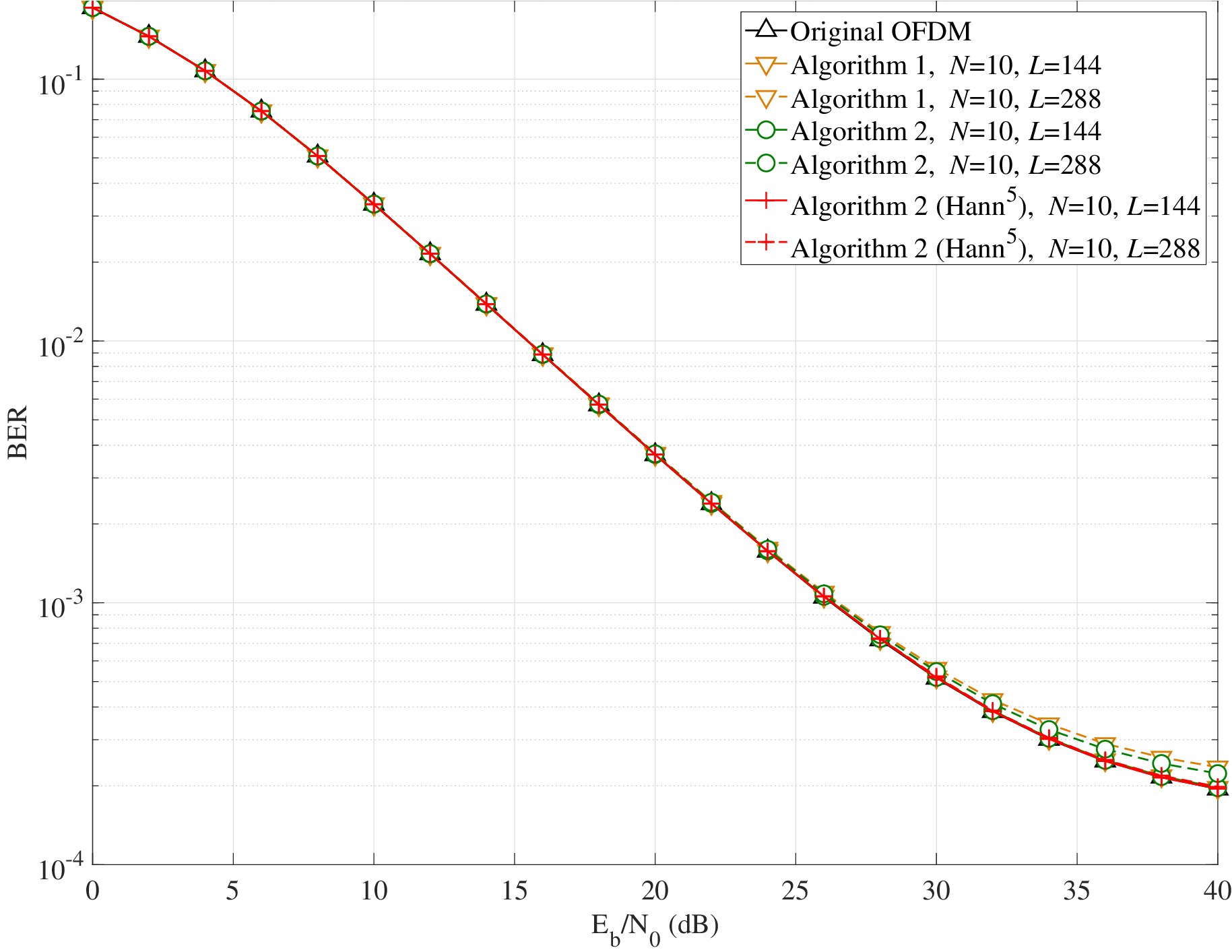}
    \caption{BER of the three S-OFDM variants in EVA Rayleigh fading ($f_{\textrm{D}}=111.11$~Hz).}
    \label{fig:fig34}
  \end{figure}

  Figs.~\ref{fig:fig33} and~\ref{fig:fig34} compare conventional OFDM, Algorithm~\ref{alg:alg1}, and Algorithm~\ref{alg:alg2} with the Hann and $\textrm{Hann}^{5}$ windows in EVA fading. The maximum Doppler shifts are $f_{\textrm{D}}=0$~Hz and $f_{\textrm{D}}=111.11$~Hz, respectively. All three S-OFDM variants use $N=10$ and $L=144,288$.

  At $\textrm{BER}=10^{-3}$ in static fading (Fig.~\ref{fig:fig33}), the additional $\textrm{E}_{\textrm{b}}\textrm{/N}_{\textrm{0}}$ is about 0--0.1~dB across the tested configurations. The differences widen at $\textrm{BER}=10^{-4}$. For $L=288$, Algorithm~\ref{alg:alg1} and Hann-windowed Algorithm~\ref{alg:alg2} require about 2.3 and 1.4~dB of additional $\textrm{E}_{\textrm{b}}\textrm{/N}_{\textrm{0}}$, respectively, whereas $L=144$ remains close to the baseline. With the $\textrm{Hann}^{5}$ window, Algorithm~\ref{alg:alg2} at $L=144,288$ incurs a penalty of at most about 0.1~dB at $\textrm{BER}=10^{-4}$.

  At $\textrm{BER}=10^{-3}$ in the time-varying channel (Fig.~\ref{fig:fig34}), all three variants again require about 0--0.1~dB more bit SNR than conventional OFDM. At $\textrm{BER}=3\times 10^{-4}$, Algorithm~\ref{alg:alg1} and Hann-windowed Algorithm~\ref{alg:alg2} incur penalties at $L=288$ of about 1.5 and 1.0~dB, respectively. Algorithm~\ref{alg:alg2} with the $\textrm{Hann}^{5}$ window loses about 0.1~dB. At $L=144$, the $\textrm{Hann}^{5}$ curve remains close to conventional OFDM. As in Fig.~\ref{fig:fig33}, the modified window offers the largest benefit at low BERs and long smoothing lengths.

  The conventional Hann window gives higher near-band ACLR. For the high-order configurations tested here, the $\textrm{Hann}^{5}$ window limits peaks and reduces the penalty at low BERs. Selecting a window therefore requires comparing the achievable ACLR at a given PAPR, BER, and computational cost.

  \section{ACLR Tradeoffs in OFDM}\label{sec:sec5}

  The preferred waveform depends on which band needs protection and which transmitter or link constraint is binding. We first compare achievable ACLR under separate limits on the multiplication count, PAPR increase, and bit SNR penalty. Configuration $a$ dominates $b$ if it yields at least as high an ACLR at no greater cost, with a strict improvement in at least one metric. We write this relation as
  \begin{align}\label{equ:equ51}
    a\succ b\Leftrightarrow & A_{a}\geq A_{b},\;C_{a}\leq C_{b}, \nonumber \\
    & \text{and at least one inequality is strict}.
  \end{align}

  Here, $A$ denotes the ACLR in the band of interest, and $C$ denotes the number of real multiplications, $\Delta \textrm{PAPR}$, or $\Delta \textrm{E}_{\textrm{b}}\textrm{/N}_{\textrm{0}}$. The distinct nondominated points in each panel form a Pareto frontier. We identify each S-OFDM configuration by $(N,L)$. Sections~\ref{sec:sec5.2} and~\ref{sec:sec5.3} measure PAPR and bit SNR penalties relative to conventional OFDM. Section~\ref{sec:sec5.4} compares S-OFDM directly with W-OFDM under all three constraints.

  \begin{figure*}[!t]
    \centering
    \subfloat[Nearer adjacent band $\mathcal{B}_{1}$.]{%
      \includegraphics[width=.487\textwidth]{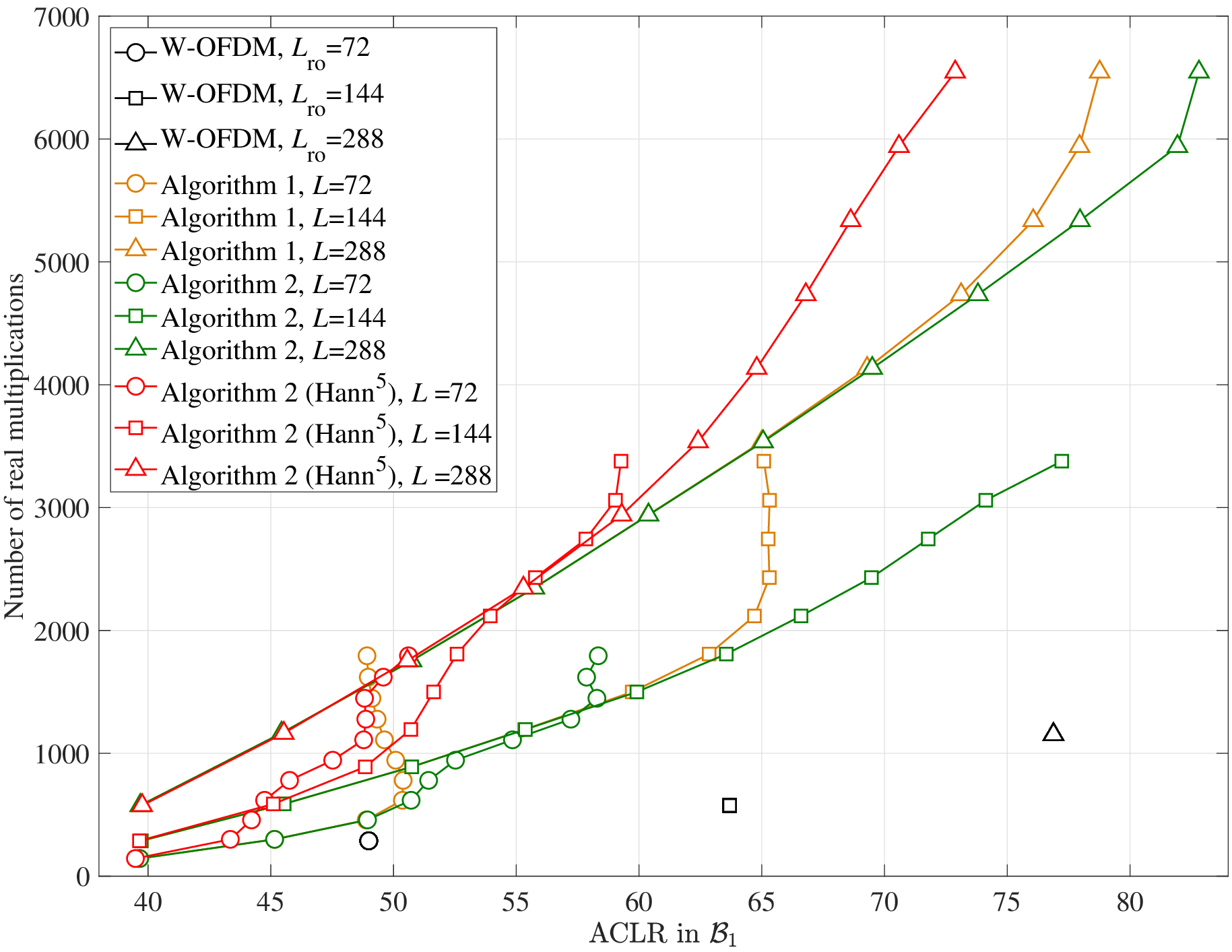}\label{fig:fig35a}}%
    \hfill
    \subfloat[Farther adjacent band $\mathcal{B}_{2}$.]{%
      \includegraphics[width=.487\textwidth]{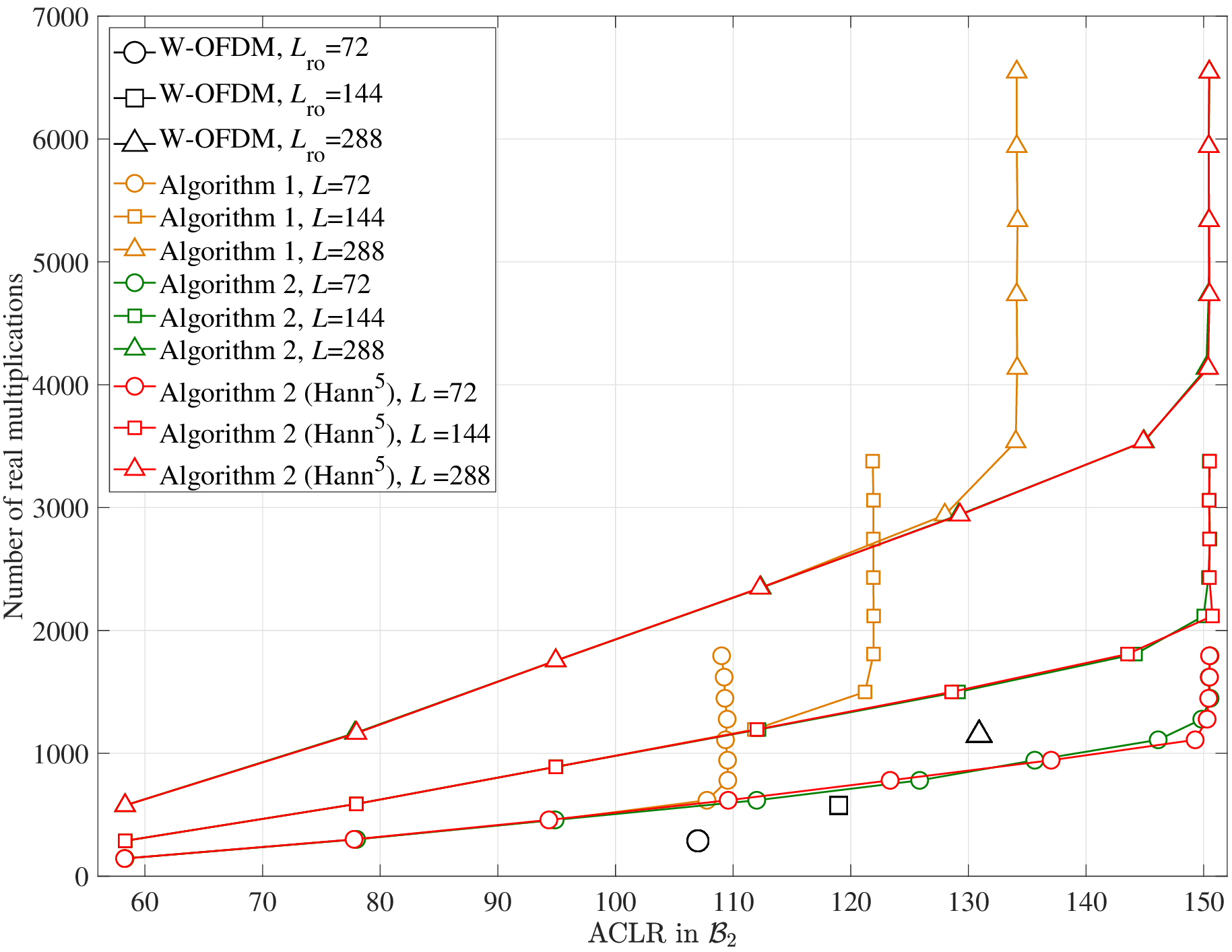}\label{fig:fig35b}}
    \caption{Real multiplications per symbol versus ACLR with stored weights. Counts exclude the common IFFT.}
    \label{fig:fig35}
  \end{figure*}

  \subsection{Multiplication Count}\label{sec:sec5.1}

  Fig.~\ref{fig:fig35} compares W-OFDM, Algorithm~\ref{alg:alg1}, and Algorithm~\ref{alg:alg2} with the Hann and $\textrm{Hann}^{5}$ windows. Figs.~\ref{fig:fig35}\subref{fig:fig35a} and~\ref{fig:fig35}\subref{fig:fig35b} show the multiplication counts and corresponding ACLRs in $\mathcal{B}_{1}$ and $\mathcal{B}_{2}$, respectively. We use $L_{\rm ro}=72,144,288$ for W-OFDM. For S-OFDM, we use stored weights with $p=6$, $L=72,144,288$, and $N=0,1,\ldots ,10$.

  All three W-OFDM configurations lie on the low-cost portion of the frontier in Fig.~\ref{fig:fig35}\subref{fig:fig35a}. At $L_{\rm ro}=72,144,288$, W-OFDM achieves 48.99, 63.69, and 76.88~dB for 288, 576, and 1152 real multiplications, respectively. Including the S-OFDM counts from~\eqref{equ:equ29} gives eight distinct points on the frontier. Algorithms~\ref{alg:alg1} and~\ref{alg:alg2} share one point at $(N,L)=(0,72)$ (39.66~dB, 144 multiplications). The remaining four points correspond to Hann-windowed Algorithm~\ref{alg:alg2} at $(N,L)=(10,144),(8,288),(9,288),(10,288)$. Their ACLRs are 77.22, 77.96, 81.93, and 82.81~dB for 3378, 5336, 5940, and 6546 multiplications, respectively.

  The highest ACLR, 82.81~dB, occurs for Algorithm~\ref{alg:alg2} at $(10,288)$. Compared with W-OFDM at $L_{\rm ro}=288$, the gain is about 5.93~dB, but the multiplication count rises from 1152 to 6546, a factor of 5.68. The $\textrm{Hann}^{5}$ window offers no advantage on the $\mathcal{B}_{1}$ frontier because the comparison assigns no value to its lower PAPR.

  In Fig.~\ref{fig:fig35}\subref{fig:fig35b}, W-OFDM at $L_{\rm ro}=72,144,288$ achieves 107.01, 118.97, and 130.91~dB for the same counts as in Fig.~\ref{fig:fig35}\subref{fig:fig35a}. Only two of the nine nondominated points correspond to W-OFDM, at $L_{\rm ro}=72,144$. Algorithm~\ref{alg:alg1} and Hann-windowed Algorithm~\ref{alg:alg2} share a third point at $(N,L)=(0,72)$ (58.30~dB, 144 multiplications). Hann-windowed Algorithm~\ref{alg:alg2} at $(N,L)=(4,72),(8,72)$ gives 125.86 and 150.55~dB for 780 and 1448 multiplications, respectively. Algorithm~\ref{alg:alg2} with $\textrm{Hann}^{5}$ at $(N,L)=(5,72),(6,72),(7,72),(6,144)$ gives 137.03, 149.27, 150.29, and 150.74~dB for 944, 1110, 1278, and 2118 multiplications, respectively.

  In $\mathcal{B}_{2}$, Algorithm~\ref{alg:alg2} can achieve higher ACLR than W-OFDM with fewer multiplications. The same configurations need not improve ACLR in $\mathcal{B}_{1}$. For example, Algorithm~\ref{alg:alg2} with $\textrm{Hann}^{5}$ at $(5,72)$ achieves 137.03~dB for 944 multiplications, a gain of about 6.12~dB with 18.1\% fewer multiplications than W-OFDM at $L_{\rm ro}=288$.

  The cost of a further gain rises sharply near 150--151~dB. At $(7,72)$, Algorithm~\ref{alg:alg2} with $\textrm{Hann}^{5}$ gives 150.29~dB for 1278 multiplications. Hann-windowed Algorithm~\ref{alg:alg2} at $(8,72)$ gives 150.55~dB for 1448. With $\textrm{Hann}^{5}$, Algorithm~\ref{alg:alg2} at $(6,144)$ requires 2118 multiplications for 150.74~dB.

  With the orders and lengths in samples fixed, widening the allocation changes neither the smoothing nor the windowing cost. The scaling advantage in Section~\ref{sec:sec3.3.4} applies to comparisons with methods that process the entire subcarrier allocation.

  \begin{figure*}[!t]
    \centering
    \subfloat[Nearer adjacent band $\mathcal{B}_{1}$.]{%
      \includegraphics[width=.487\textwidth]{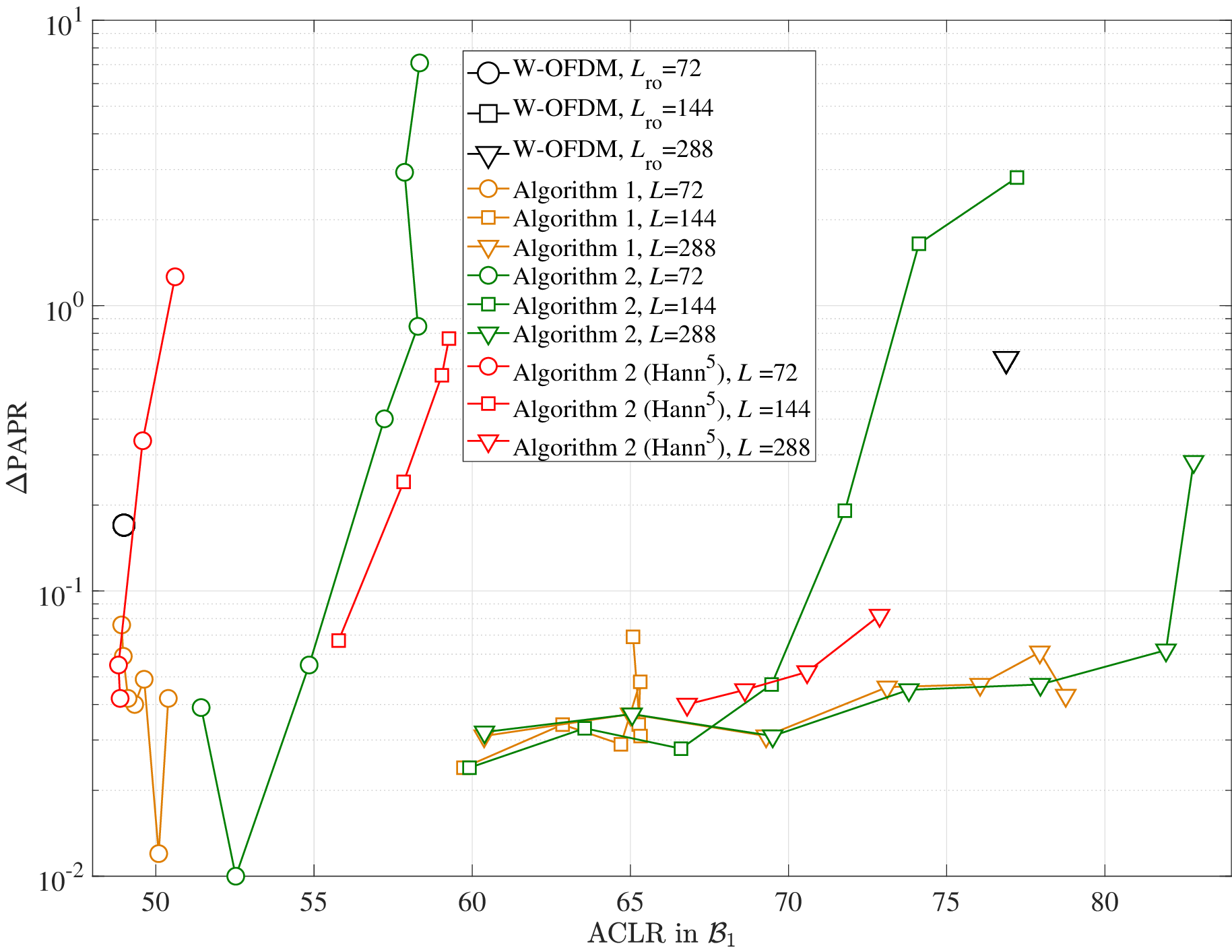}\label{fig:fig36a}}%
    \hfill
    \subfloat[Farther adjacent band $\mathcal{B}_{2}$.]{%
      \includegraphics[width=.487\textwidth]{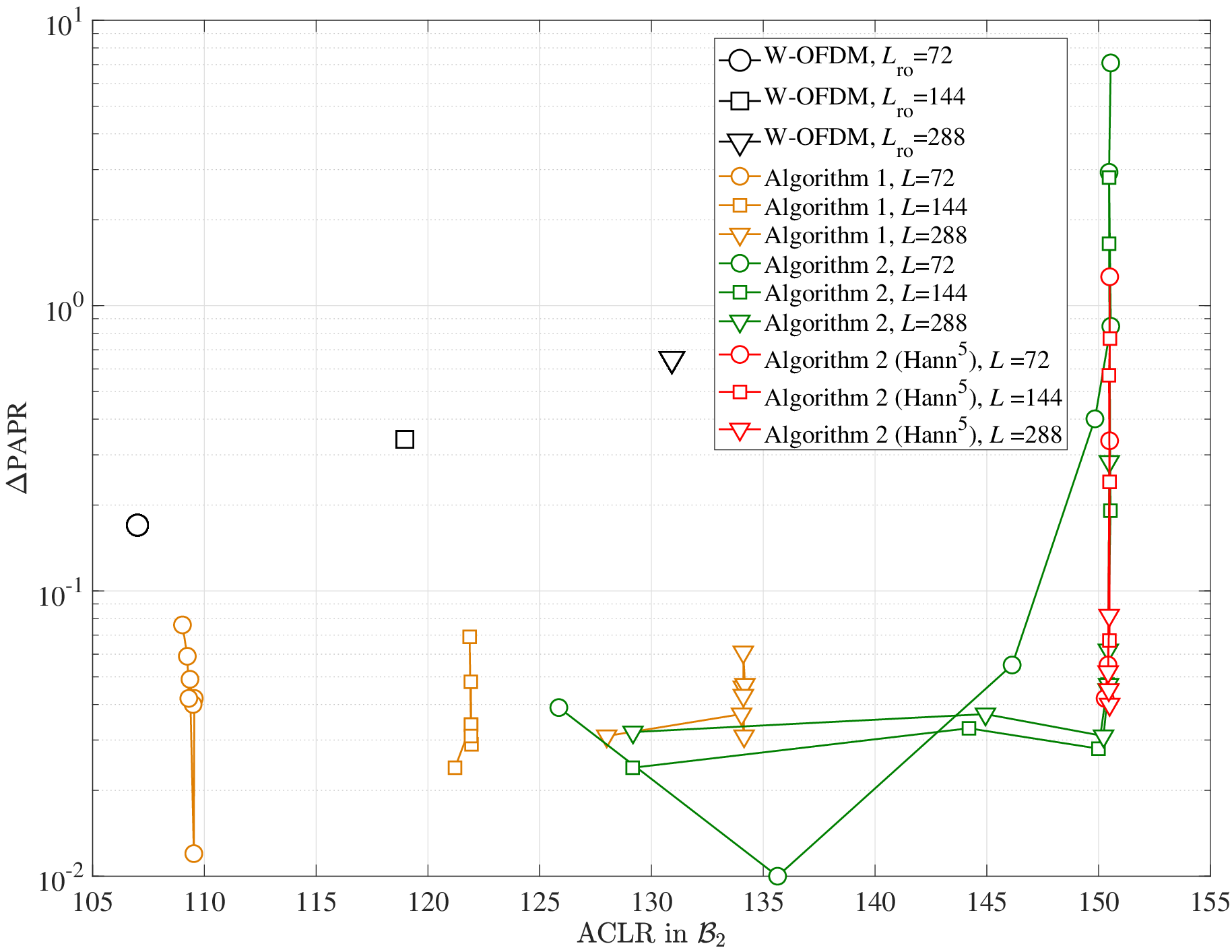}\label{fig:fig36b}}
    \caption{Increase in single-symbol PAPR, $\Delta \textrm{PAPR}$, relative to conventional OFDM at $\textrm{CCDF}=10^{-3}$ versus ACLR.}
    \label{fig:fig36}
  \end{figure*}

  \subsection{Peak Power Penalty}\label{sec:sec5.2}

  Fig.~\ref{fig:fig36} uses the increase in single-symbol PAPR, $\Delta \textrm{PAPR}$, relative to conventional OFDM at $\textrm{CCDF}=10^{-3}$ as the cost. We compare W-OFDM, Algorithm~\ref{alg:alg1}, and Algorithm~\ref{alg:alg2} with the Hann and $\textrm{Hann}^{5}$ windows. Figs.~\ref{fig:fig36}\subref{fig:fig36a} and~\ref{fig:fig36}\subref{fig:fig36b} correspond to $\mathcal{B}_{1}$ and $\mathcal{B}_{2}$, respectively. All S-OFDM configurations use $L=72,144,288$. We test Algorithm~\ref{alg:alg1} and Hann-windowed Algorithm~\ref{alg:alg2} at $N=4,5,\ldots ,10$, and Algorithm~\ref{alg:alg2} with $\textrm{Hann}^{5}$ at $N=7,8,9,10$.

  With PAPR as the constraint, all seven nondominated points in Fig.~\ref{fig:fig36}\subref{fig:fig36a} correspond to S-OFDM. For reference, W-OFDM at $L_{\rm ro}=72,144,288$ achieves 48.99, 63.69, and 76.88~dB with $\Delta \textrm{PAPR}$ of 0.17, 0.34, and 0.65~dB, respectively. Hann-windowed Algorithm~\ref{alg:alg2} at $(N,L)=(5,72)$, $(4,144)$, $(6,144)$, $(6,288)$, $(9,288)$, and $(10,288)$ gives ACLRs of 52.52, 59.91, 66.60, 69.50, 81.93, and 82.81~dB. The corresponding PAPR increases are 0.010, 0.024, 0.028, 0.031, 0.062, and 0.284~dB. Algorithm~\ref{alg:alg1} at $(N,L)=(10,288)$ gives 78.76~dB with a peak power penalty of about 0.043~dB.

  At least one S-OFDM configuration improves both metrics at each W-OFDM reference point. For example, Algorithm~\ref{alg:alg1} at $(10,288)$ achieves 78.76~dB with a rounded PAPR penalty of 0.04~dB. Relative to W-OFDM at $L_{\rm ro}=288$, ACLR rises by 1.88~dB and the peak power penalty falls by 0.61~dB. A peak power limit can thus favor Algorithm~\ref{alg:alg1} even when a multiplication limit favors W-OFDM. The lower near-band ACLR of Algorithm~\ref{alg:alg2} with $\textrm{Hann}^{5}$ keeps it off this frontier.

  The far-band frontier in Fig.~\ref{fig:fig36}\subref{fig:fig36b} contains six distinct points in $\mathcal{B}_{2}$. Five correspond to Hann-windowed Algorithm~\ref{alg:alg2} at $(N,L)=(5,72)$, $(6,144)$, $(6,288)$, $(8,144)$, and $(8,72)$. They achieve approximately 135.64, 150.00, 150.22, 150.53, and 150.55~dB with $\Delta \textrm{PAPR}$ of 0.010, 0.028, 0.031, 0.191, and 0.846~dB, respectively. Algorithm~\ref{alg:alg2} with $\textrm{Hann}^{5}$ at $(N,L)=(7,288)$ contributes the remaining point (150.49~dB, 0.04~dB).

  At $(5,72)$, Hann-windowed Algorithm~\ref{alg:alg2} reaches 135.64~dB with a PAPR penalty of about 0.01~dB, exceeding the highest W-OFDM ACLR shown. For a more stringent ACLR target, Algorithm~\ref{alg:alg2} with $\textrm{Hann}^{5}$ at $(7,288)$ gives 150.49~dB with a 0.04~dB penalty. Hann-windowed Algorithm~\ref{alg:alg2} at $(8,72)$ gives 150.55~dB with a penalty of about 0.85~dB. The additional 0.06~dB of far-band ACLR thus costs about 0.81~dB in single-symbol PAPR.

  \begin{figure*}[!t]
    \centering
    \subfloat[Nearer adjacent band $\mathcal{B}_{1}$.]{%
      \includegraphics[width=.487\textwidth]{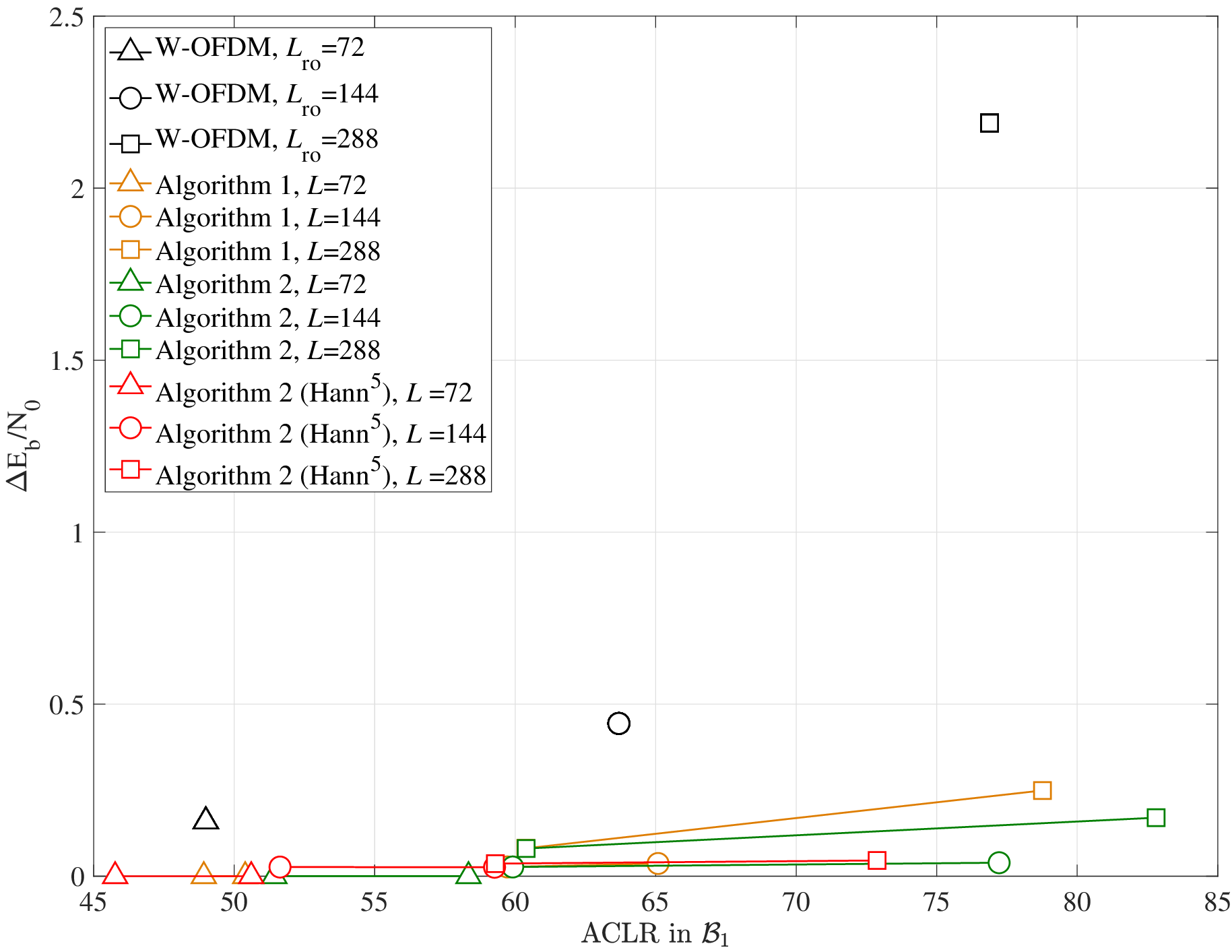}\label{fig:fig37a}}%
    \hfill
    \subfloat[Farther adjacent band $\mathcal{B}_{2}$.]{%
      \includegraphics[width=.487\textwidth]{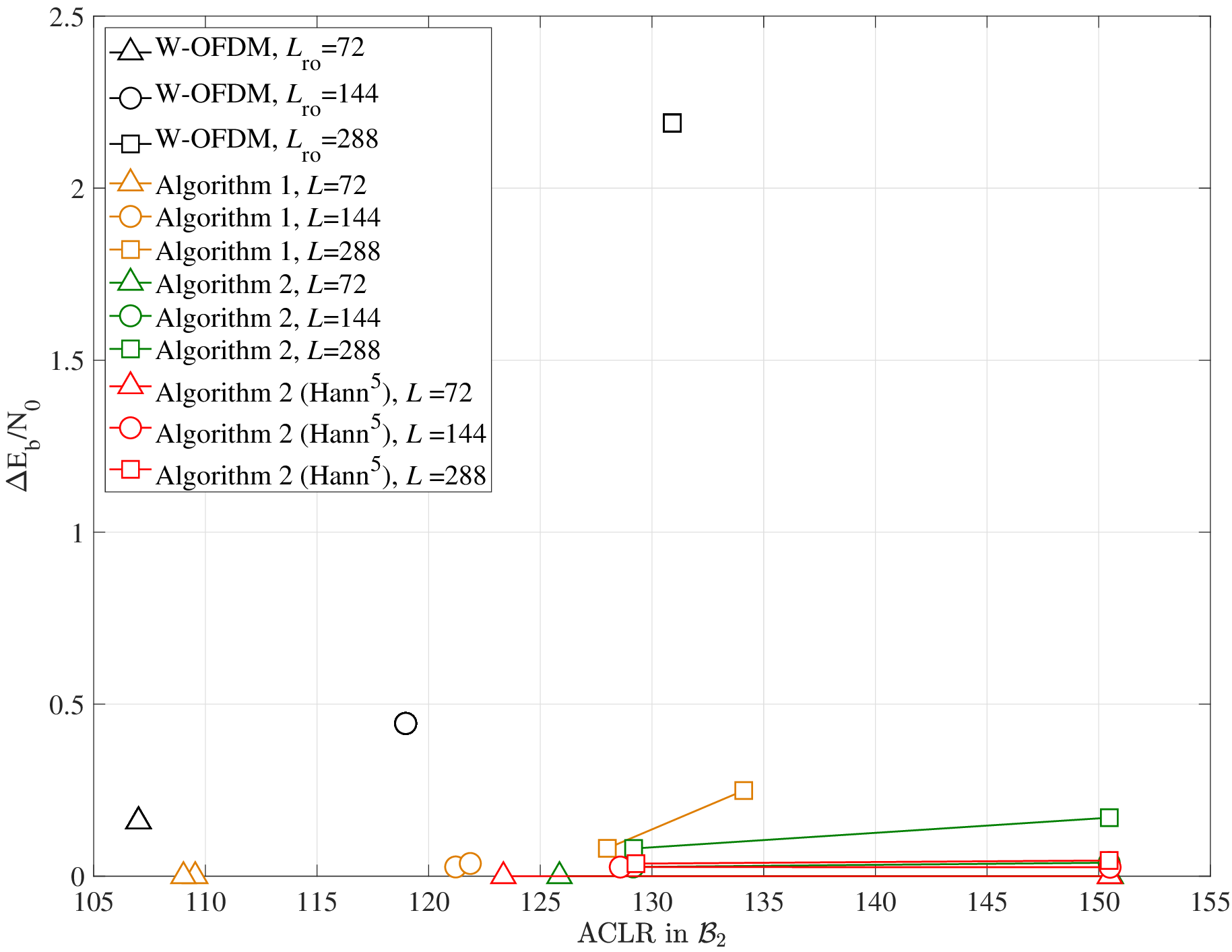}\label{fig:fig37b}}
    \caption{Increase in required bit SNR, $\Delta \textrm{E}_{\textrm{b}}\textrm{/N}_{\textrm{0}}$, relative to conventional OFDM at $\textrm{BER}=10^{-3}$ versus ACLR.}
    \label{fig:fig37}
  \end{figure*}

  \subsection{Bit SNR Penalty}\label{sec:sec5.3}

  Fig.~\ref{fig:fig37} plots ACLR against the bit SNR penalty $\Delta \textrm{E}_{\textrm{b}}\textrm{/N}_{\textrm{0}}$ relative to conventional OFDM at $\textrm{BER}=10^{-3}$. Panels~\subref{fig:fig37a} and~\subref{fig:fig37b} correspond to $\mathcal{B}_{1}$ and $\mathcal{B}_{2}$, respectively. We compare W-OFDM at $L_{\rm ro}=72,144,288$ with Algorithm~\ref{alg:alg1} and Algorithm~\ref{alg:alg2} using the Hann and $\textrm{Hann}^{5}$ windows. Both algorithms use $L=72,144,288$ and $N=4,10$.

  In Fig.~\ref{fig:fig37}\subref{fig:fig37a}, W-OFDM at $L_{\rm ro}=72,144,288$ achieves 48.99, 63.69, and 76.88~dB with bit SNR penalties of 0.16, 0.44, and 2.19~dB, respectively. All seven candidate points on the frontier correspond to S-OFDM, although rounding near zero can obscure their ordering. Algorithm~\ref{alg:alg1} at $(N,L)=(10,144)$ gives 65.09~dB with a penalty of about 0.037~dB. For Hann-windowed Algorithm~\ref{alg:alg2}, the pairs $(10,72)$, $(4,144)$, $(10,144)$, and $(10,288)$ give ACLRs of 58.34, 59.91, 77.22, and 82.81~dB, respectively. The corresponding penalties are about 0, 0.027, 0.039, and 0.17~dB. Algorithm~\ref{alg:alg2} with $\textrm{Hann}^{5}$ at $(10,72)$ and $(10,144)$ gives 50.61 and 59.27~dB with penalties of about 0 and 0.026~dB, respectively.

  Hann-windowed Algorithm~\ref{alg:alg2} at $(10,144)$ achieves 77.22~dB with a penalty of about 0.04~dB. Compared with W-OFDM at $L_{\rm ro}=288$, this configuration improves ACLR by about 0.34~dB and reduces the required bit SNR by about 2.15~dB. Moving to $(10,288)$ raises ACLR to 82.81~dB and the penalty to about 0.17~dB.

  The two leading points in Fig.~\ref{fig:fig37}\subref{fig:fig37b} nearly coincide. Both correspond to $(N,L)=(10,72)$ in Algorithm~\ref{alg:alg2}. The Hann and $\textrm{Hann}^{5}$ windows give about 150.54 and 150.50~dB, respectively, at nearly zero $\Delta \textrm{E}_{\textrm{b}}\textrm{/N}_{\textrm{0}}$. The ACLRs differ by only 0.04~dB, and the plot cannot resolve the difference in required bit SNR. Relative to W-OFDM at $L_{\rm ro}=288$, Algorithm~\ref{alg:alg2} with $\textrm{Hann}^{5}$ improves ACLR by about 19.59~dB and reduces $\Delta \textrm{E}_{\textrm{b}}\textrm{/N}_{\textrm{0}}$ by about 2.19~dB. The PAPR penalty of Hann-windowed Algorithm~\ref{alg:alg2} in Fig.~\ref{fig:fig29} can nevertheless rule out short, high-order corrections.

  The exact number of nondominated points depends on the unrounded penalties. If all penalties displayed as zero are treated as equal, only the point at about 150.54~dB remains on the far-band frontier.

  A configuration on a frontier in Figs.~\ref{fig:fig35}--\ref{fig:fig37} need not meet all constraints in both $\mathcal{B}_{1}$ and $\mathcal{B}_{2}$. For example, Hann-windowed Algorithm~\ref{alg:alg2} at $(10,144)$ lies on the frontiers in Figs.~\ref{fig:fig35}\subref{fig:fig35a} and~\ref{fig:fig37}\subref{fig:fig37a}. Its near-band ACLR is 77.22~dB and its bit SNR penalty is about 0.04~dB. Yet its single-symbol PAPR increase of about 2.8~dB excludes it from the frontier in Fig.~\ref{fig:fig36}\subref{fig:fig36a}. A tight peak power limit may favor Algorithm~\ref{alg:alg1} or Algorithm~\ref{alg:alg2} with $\textrm{Hann}^{5}$ if the near-band requirement is met.

  \OFDMResults

  \subsection{Parameter Selection}\label{sec:sec5.4}

  The preceding comparisons treat computational cost, PAPR, and BER separately. To assess all three constraints together, Table~\ref{tab:tab3} compares S-OFDM with W-OFDM at $L_{\rm ro}=72,144,288$. We consider $N=0,1,\ldots ,10$ and $L=72,144,288$ and allow the smoothing and roll-off lengths to differ. Relative to W-OFDM, a candidate may lose at most 3~dB of ACLR in either band. It must have lower PAPR over both one and 10 symbols and require a lower bit SNR at the target BER in both EVA channels. With stored weights as in Section~\ref{sec:sec3.3.4}, the ratios of S-OFDM to W-OFDM operation counts must each lie between 0.1 and 10 for real multiplications and real additions.

  We use numerical results where available and read other plotted values from the curves. For a configuration with no plotted result, we use reference curves for the same waveform, algorithm, window, and test conditions at equal or higher derivative orders. For PAPR, the reference smoothing lengths must not exceed the target length. For the required bit SNR, they must be at least as long as the target length.

  We assume that the unknown penalty does not exceed the largest penalty among the selected reference curves. Subtracting the corresponding W-OFDM value then gives a conditional upper bound on the difference. A negative bound favors S-OFDM only if this assumption holds. In particular, PAPR can vary nonmonotonically with smoothing length. Entries based on these bounds therefore identify candidates for direct simulation.

  Of the 22 configurations in Table~\ref{tab:tab3}, 16 improve ACLR in both bands. The remaining six improve far-band ACLR at a cost of 0.12--1.47~dB in the nearer band. The largest near-band gain occurs for Hann-windowed Algorithm~\ref{alg:alg2} with $N=3$ and $L=144$. Relative to W-OFDM at $L_{\rm ro}=72$, this configuration improves near- and far-band ACLR by 6.38 and 5.19~dB, respectively.

  At matched lengths $L=L_{\rm ro}=72$, raising the order of Hann-windowed Algorithm~\ref{alg:alg2} from $N=4$ to $N=6$ increases the near-band gain from 2.44 to 5.86~dB and the far-band gain from 18.85 to 39.12~dB. At $N=6$, the single- and 10-symbol PAPRs are lower than those of W-OFDM by about 0.115 and 0.08~dB, respectively. The conditional upper bounds on the differences in required $\textrm{E}_{\textrm{b}}\textrm{/N}_{\textrm{0}}$ are $-0.09$ and $-0.15$~dB for the static and time-varying EVA channels, respectively.

  At $L=72$ and $N=7$, Algorithm~\ref{alg:alg2} with $\textrm{Hann}^{5}$ trades a 0.12~dB near-band loss for a 43.28~dB far-band gain, the largest in the table. When both bands require improvement, we favor Hann-windowed Algorithm~\ref{alg:alg2} with $L=72$ and $N=6$. Its multiplication and addition counts are 3.85 and 7.78 times those of W-OFDM at $L_{\rm ro}=72$, respectively. The additional 822 real multiplications and 976 real additions per symbol correspond to 1.67\% and 1.44\% of the respective counts for a 2048-point IFFT.

  \section{Smoothing With DFT Spreading}\label{sec:sec6}

  DFT spreading changes the peak statistics of OFDM. We therefore examine how much of the PAPR reduction survives smoothing at the required ACLR and BER. In this section, all waveforms use the same DFT spreading operation. W-OFDM and S-OFDM denote windowing and smoothing after spreading. Sections~\ref{sec:sec6.1}--\ref{sec:sec6.3} use conventional DFT-S-OFDM as the reference. Section~\ref{sec:sec6.4} compares smoothing directly with windowing. The constellation, sampling parameters, and smoothing configurations remain unchanged unless otherwise stated.

  Let $\mathbf{d}$ contain independent zero-mean symbols of equal variance. The transmitter replaces the mapped data in~\eqref{equ:equ4} with $\mathbf{F}_{K}\mathbf{d}$, where $\mathbf{F}_{K}$ is the unitary DFT matrix. After equalization and subcarrier demapping, the receiver applies an IDFT before detection. Unitary spreading preserves the input covariance $\sigma _{d}^{2}\mathbf{I}$. For independent blocks with identical subcarrier mapping, a fixed linear smoother therefore yields the same ensemble second-order statistics with and without spreading. The spectra can agree even when the peak distributions differ. We exclude the common spreading and despreading transforms from the additional cost.

  \subsection{ACLR}\label{sec:sec6.1}

\begin{figure}[!tbp]
    \centering
    \includegraphics[width=.96\linewidth]{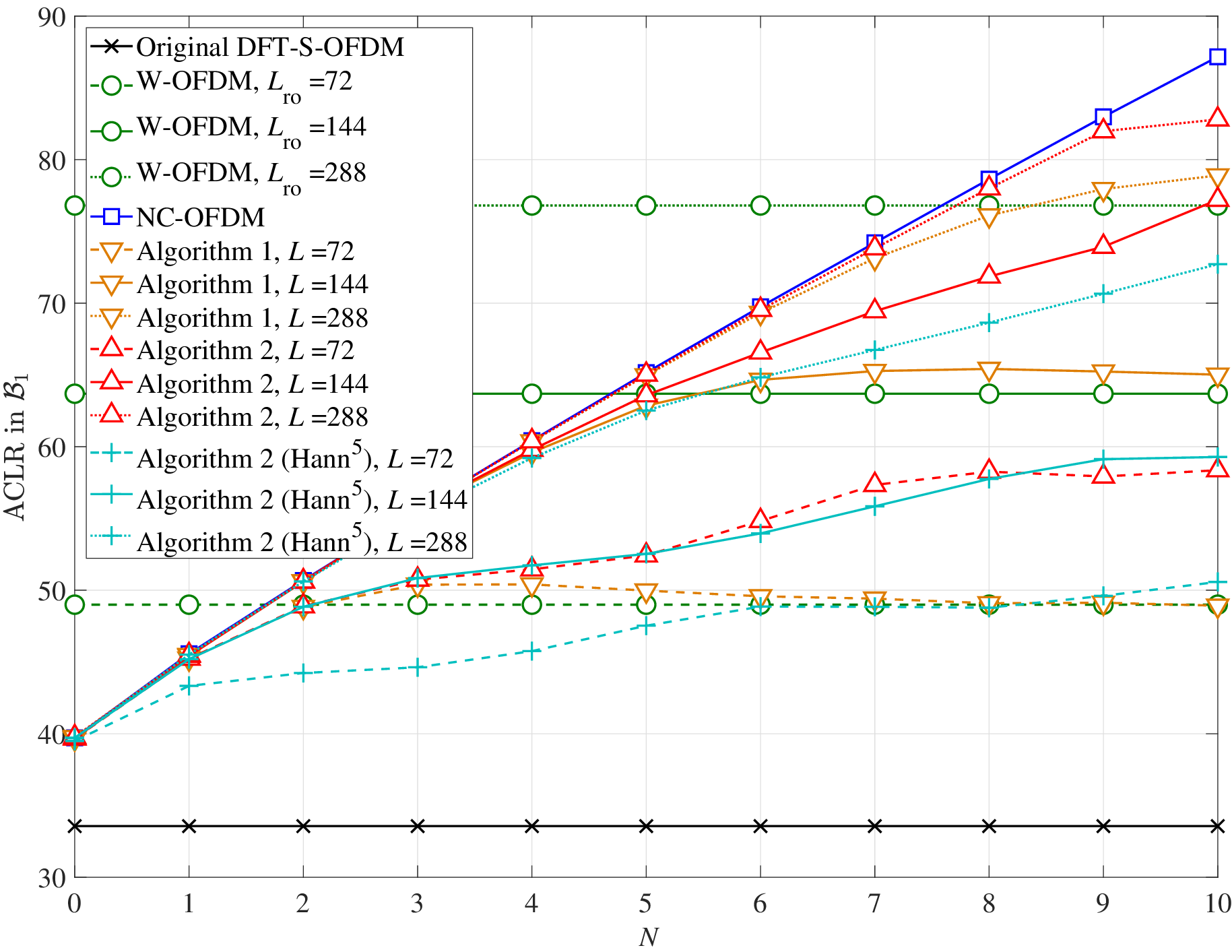}
    \caption{ACLR in the nearer adjacent band $\mathcal{B}_{1}$ for DFT-S-OFDM with windowing, precoding, or smoothing.}
    \label{fig:fig38}
  \end{figure}

  In $\mathcal{B}_{1}$ (Fig.~\ref{fig:fig38}), the ACLR is about 33.5~dB for conventional DFT-S-OFDM and 49, 64, and 77~dB for W-OFDM at $L_{\rm ro}=72,144,288$, respectively. As $N$ increases, the ACLR of Algorithm~\ref{alg:alg1} initially rises and then approaches a limit set by $L$. At $L=72$ and 144, it levels off near 49 and 65~dB, respectively. At $L=288$, it reaches about 79~dB for $N=10$, slightly above W-OFDM at $L_{\rm ro}=288$.

  With the Hann window, the ACLR of Algorithm~\ref{alg:alg2} continues to increase at higher orders. At $N=10$, the ACLRs for $L=72,144,288$ reach about 58, 77, and 83~dB, respectively, exceeding those of W-OFDM at $L_{\rm ro}=72,144,288$ by about 9, 13, and 6~dB. The result at $L=288$ is about 4~dB below the 87~dB achieved by NC-OFDM. Replacing the second Hann window with $\textrm{Hann}^{5}$ gives about 51, 59, and 73~dB, all below the corresponding results for Hann-windowed Algorithm~\ref{alg:alg2}. The largest loss occurs at $L=144$, where ACLR falls from about 77 to 59~dB.

\begin{figure}[!tbp]
    \centering
    \includegraphics[width=.96\linewidth]{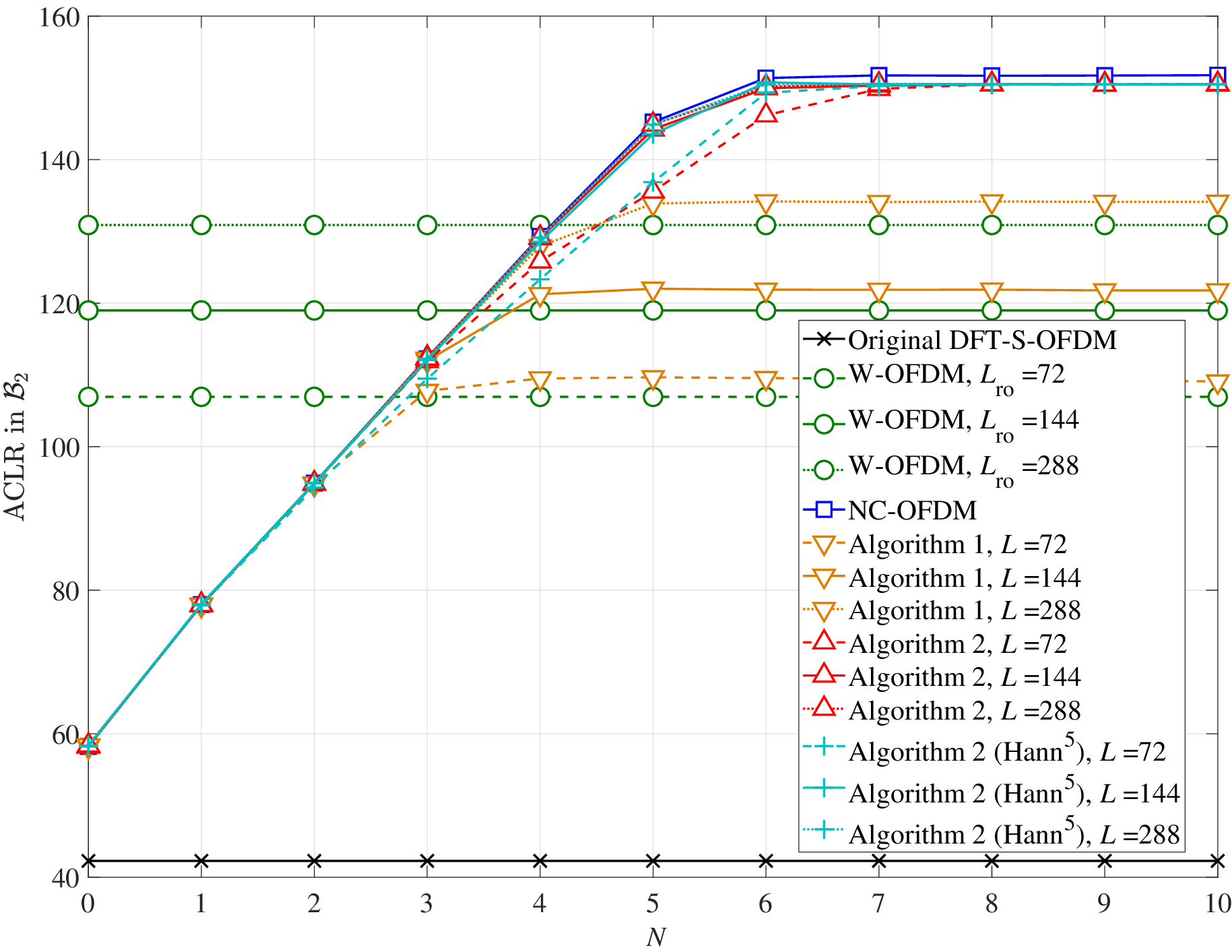}
    \caption{ACLR in the farther adjacent band $\mathcal{B}_{2}$ for DFT-S-OFDM with windowing, precoding, or smoothing.}
    \label{fig:fig39}
  \end{figure}

  Fig.~\ref{fig:fig39} shows the ACLR in the farther band $\mathcal{B}_{2}$ for the configurations in Fig.~\ref{fig:fig38}. Conventional DFT-S-OFDM achieves about 42~dB, and W-OFDM at $L_{\rm ro}=72,144,288$ achieves about 107, 119, and 131~dB. For $N\leq 2$, the three S-OFDM variants follow NC-OFDM from about 58 to 95~dB. As $N$ increases, the ACLR of Algorithm~\ref{alg:alg1} at $L=72,144,288$ levels off near 109, 122, and 134~dB, respectively, about 2--3~dB above W-OFDM at $L_{\rm ro}=72,144,288$. With terminal constraints, the ACLR of Algorithm~\ref{alg:alg2} continues to rise for both the Hann and $\textrm{Hann}^{5}$ windows. For $N\geq 7$, all three lengths approach 150--151~dB, close to the 152~dB of NC-OFDM. Even $L=72$ suffices to approach this limit.

  The ACLRs in Figs.~\ref{fig:fig38} and~\ref{fig:fig39} agree with the OFDM results, as the covariance argument predicts. If $\mathcal{B}_{2}$ sets the design requirement, a short correction can suffice for high-order Algorithm~\ref{alg:alg2}. A stringent requirement in $\mathcal{B}_{1}$ may favor a larger $L$ and the conventional Hann window. The covariance argument does not predict how often high peaks occur.

  \subsection{PAPR}\label{sec:sec6.2}

\begin{figure}[!tbp]
    \centering
    \includegraphics[width=.96\linewidth]{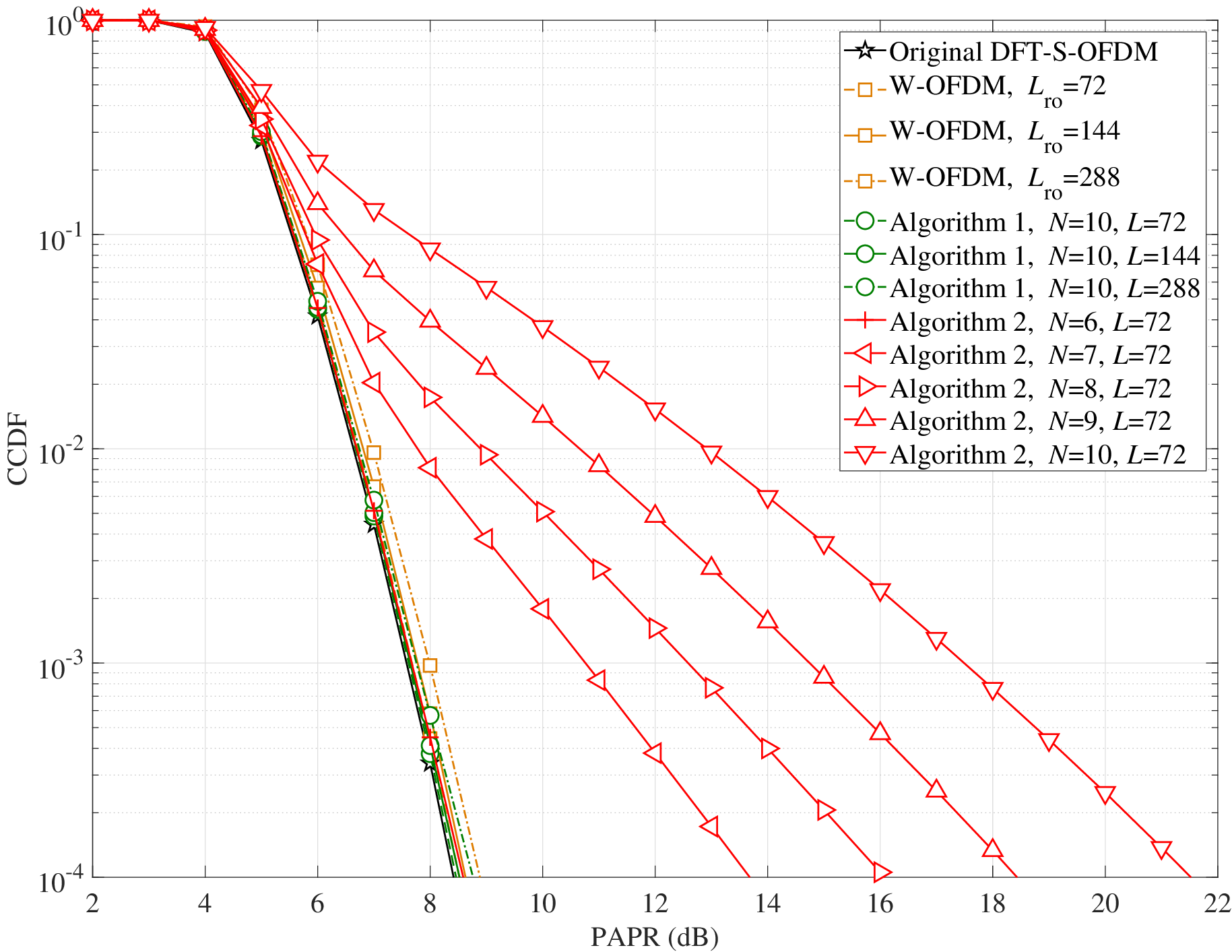}
    \caption{Single-symbol PAPR CCDFs for DFT-S-OFDM with smoothing by Algorithms~\ref{alg:alg1} and~\ref{alg:alg2}.}
    \label{fig:fig40}
  \end{figure}

  DFT spreading reduces the single-symbol PAPR by about 6.0~dB (Fig.~\ref{fig:fig40}). At $\textrm{CCDF}=10^{-3}$, the PAPR falls from 13.6~dB for conventional OFDM to about 7.6~dB for conventional DFT-S-OFDM. For $L_{\rm ro}=72,144,288$, W-OFDM gives about 7.6--8.0~dB, at most 0.4~dB above conventional DFT-S-OFDM. For $N=10$ and $L=72,144,288$, Algorithm~\ref{alg:alg1} gives about 7.6--7.8~dB, an increase of at most 0.2~dB. Algorithm~\ref{alg:alg1} thus preserves most of the PAPR reduction due to spreading.

  For $L=72$ and $N=6$, Hann-windowed Algorithm~\ref{alg:alg2} gives about 7.7~dB, only 0.1~dB above conventional DFT-S-OFDM. PAPR rises steeply at higher $N$. At $\textrm{CCDF}=10^{-3}$ for $N=7,8,9,10$, Algorithm~\ref{alg:alg2} gives about 10.8, 12.6, 14.7, and 17.5~dB, respectively. These values exceed the reference by about 3.2, 5.0, 7.1, and 9.9~dB. For the same $N$ and $L$, high-order Algorithm~\ref{alg:alg2} incurs a larger peak power penalty with DFT spreading than without it.

  At $L=72$, the far-band ACLR of Algorithm~\ref{alg:alg2} levels off as $N$ increases (Fig.~\ref{fig:fig39}). Raising $N$ from 7 to 10 leaves ACLR in $\mathcal{B}_{2}$ near 150~dB but increases PAPR from about 10.8 to 17.5~dB (Fig.~\ref{fig:fig40}). The 6.7~dB increase in PAPR yields little additional far-band suppression.

  When the far-band requirement favors Algorithm~\ref{alg:alg2} over Algorithm~\ref{alg:alg1}, a larger $L$ or a $\textrm{Hann}^{5}$ taper can limit the peak power penalty.

\begin{figure}[!tbp]
    \centering
    \includegraphics[width=.96\linewidth]{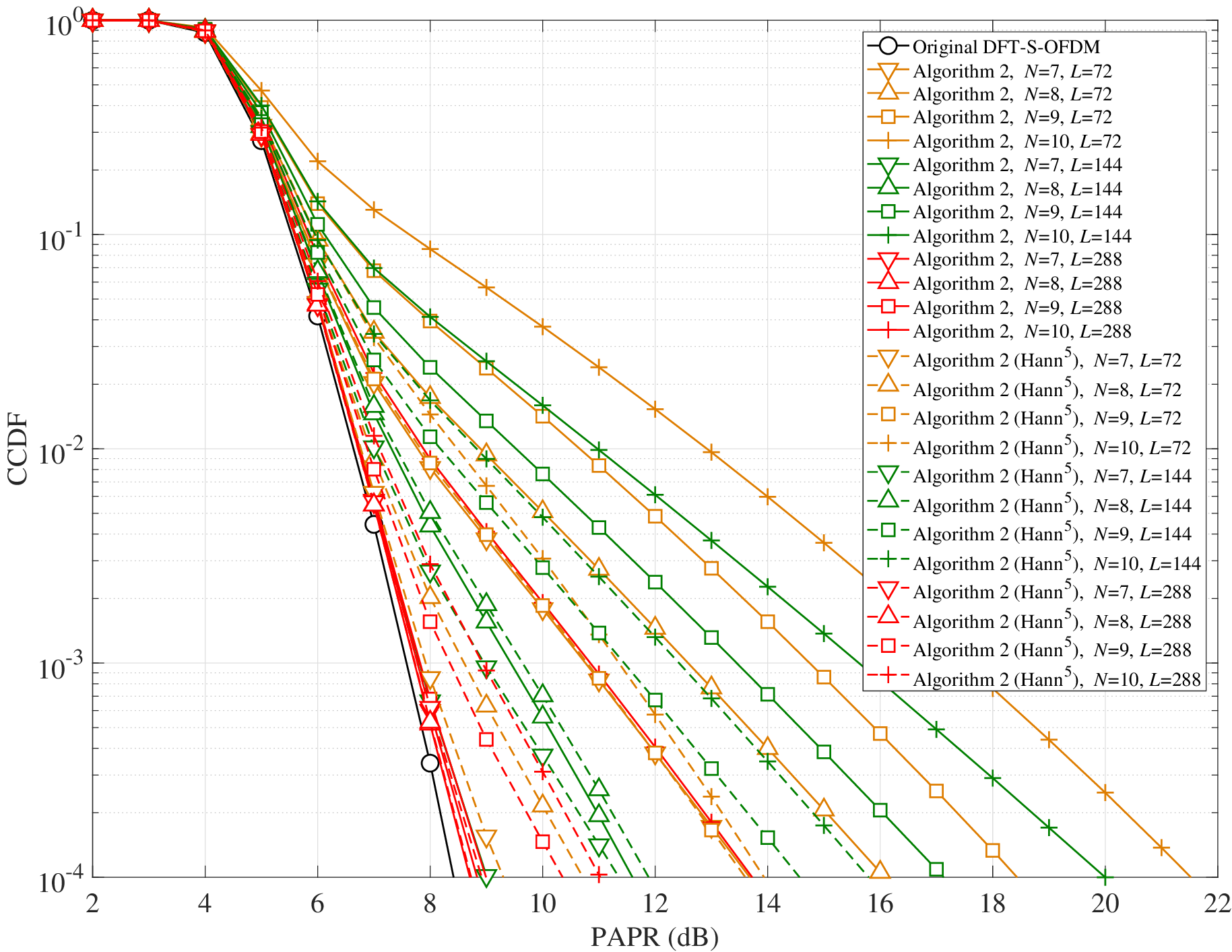}
    \caption{Single-symbol PAPR CCDFs for DFT-S-OFDM with Algorithm~\ref{alg:alg2} at different orders, smoothing lengths, and second windows.}
    \label{fig:fig41}
  \end{figure}

  Fig.~\ref{fig:fig41} compares the single-symbol PAPR of Algorithm~\ref{alg:alg2} with the Hann and $\textrm{Hann}^{5}$ windows for $N=7,8,9,10$ and $L=72,144,288$. The solid and dashed curves denote the Hann and $\textrm{Hann}^{5}$ windows, respectively. With the Hann window, PAPR decreases as $L$ increases at fixed $N$. For $N=10$ at $\textrm{CCDF}=10^{-3}$, increasing $L$ from 72 to 144 and 288 lowers PAPR from about 17.5 to 15.6 and 10.8~dB, respectively. Even at $L=288$, the penalty relative to conventional DFT-S-OFDM is about 3.2~dB.

  Replacing only the second window with $\textrm{Hann}^{5}$ gives the largest PAPR reductions for short corrections. At $\textrm{CCDF}=10^{-3}$ for $L=72$ and $N=7,8,9,10$, the conventional Hann window gives about 10.8, 12.6, 14.7, and 17.5~dB. With $\textrm{Hann}^{5}$, the values fall to about 7.9, 8.6, 10.8, and 11.4~dB, reductions of approximately 2.8, 4.0, 4.0, and 6.1~dB, respectively. At $L=144$ and $N=9,10$, the $\textrm{Hann}^{5}$ window reduces PAPR by about 2.0 and 3.2~dB. At $L=288$ and $N=10$, the reduction from about 10.8 to 8.9~dB brings PAPR within 1.3~dB of conventional DFT-S-OFDM.

  A short correction with $\textrm{Hann}^{5}$ can yield lower PAPR than a longer correction with the conventional Hann window. For $N=8,9,10$, Algorithm~\ref{alg:alg2} with $\textrm{Hann}^{5}$ at $L=72$ reduces PAPR by about 0.8, 2.7, and 4.3~dB, respectively, relative to the Hann window at $L=144$. The two windows can differ in near-band ACLR.

  The sign of the change depends on both $N$ and $L$. At $(N,L)=(7,144),(8,144),(9,288)$, the $\textrm{Hann}^{5}$ window raises PAPR by about 1.2, 0.2, and 0.5~dB, respectively. For $(N,L)=(7,288),(8,288)$, the two windows give nearly identical results. With Algorithm~\ref{alg:alg2} and $\textrm{Hann}^{5}$, PAPR first rises and then falls as $L$ increases from 72 to 144 and 288 at every order tested.

  At $N=10$, the $\textrm{Hann}^{5}$ window lowers the single-symbol PAPR of Algorithm~\ref{alg:alg2} at all three lengths, by up to about 6.1~dB. A 10-symbol observation interval reveals a larger penalty for the conventional window.

\begin{figure}[!tbp]
    \centering
    \includegraphics[width=.96\linewidth]{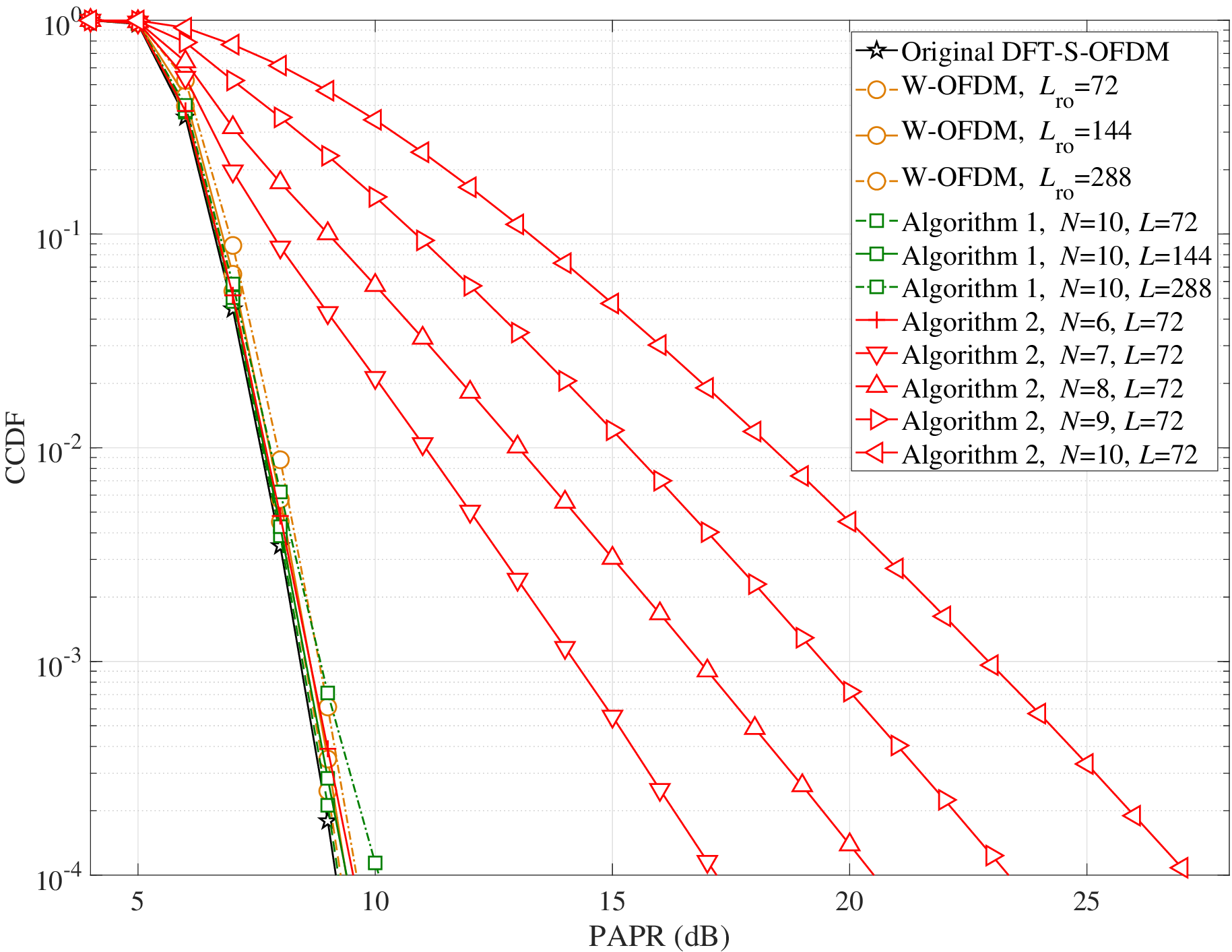}
    \caption{PAPR CCDFs over 10 consecutive symbols for DFT-S-OFDM with smoothing by Algorithms~\ref{alg:alg1} and~\ref{alg:alg2}.}
    \label{fig:fig42}
  \end{figure}

  Over 10 consecutive symbols, the PAPR curves for Algorithms~\ref{alg:alg1} and~\ref{alg:alg2} diverge at high orders (Fig.~\ref{fig:fig42}). At $\textrm{CCDF}=10^{-3}$, conventional DFT-S-OFDM gives about 8.4~dB, roughly 0.8~dB above the single-symbol result in Fig.~\ref{fig:fig40}. For $N=10$ and $L=72,144,288$, Algorithm~\ref{alg:alg1} raises PAPR by at most about 0.4~dB. The curves for Algorithm~\ref{alg:alg1} and W-OFDM remain close at all tested lengths.

  At $L=72$ and $N=6$, Hann-windowed Algorithm~\ref{alg:alg2} stays close to conventional DFT-S-OFDM. The penalty grows rapidly at higher $N$. At $\textrm{CCDF}=10^{-3}$ for $N=7,8,9,10$, the PAPRs are about 14.2, 16.8, 19.4, and 22.9~dB, or 5.8, 8.4, 11.0, and 14.5~dB above conventional DFT-S-OFDM, respectively.

  For fixed $N$ and $L$, the single-symbol measurement in Fig.~\ref{fig:fig40} understates the peak power penalty of Algorithm~\ref{alg:alg2} over 10 symbols (Fig.~\ref{fig:fig42}). At $L=72$ and $N=7,8,9,10$, the differences are about 2.6, 3.4, 3.9, and 4.6~dB, respectively. At $N=10$, for example, the penalty rises from 9.9~dB for one symbol to 14.5~dB for 10 symbols.

  With a short correction, high-order Hann-windowed Algorithm~\ref{alg:alg2} can more than offset the PAPR reduction from DFT spreading. We therefore examine how the 10-symbol penalty varies with $L$ and the second window.

\begin{figure}[!tbp]
    \centering
    \includegraphics[width=.96\linewidth]{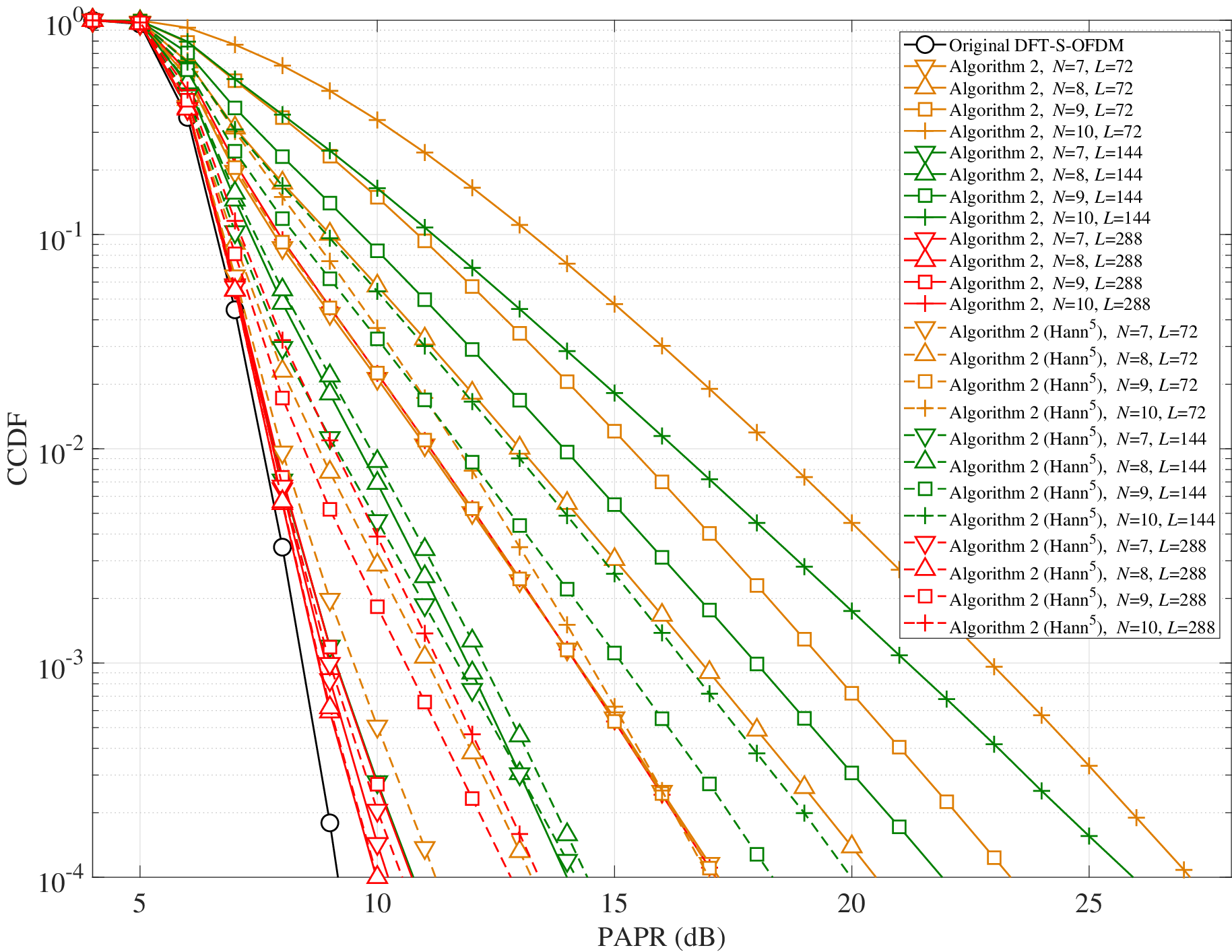}
    \caption{PAPR CCDFs over 10 consecutive symbols for DFT-S-OFDM with Algorithm~\ref{alg:alg2} at different orders, smoothing lengths, and second windows.}
    \label{fig:fig43}
  \end{figure}

  Fig.~\ref{fig:fig43} shows the 10-symbol PAPR of Algorithm~\ref{alg:alg2} with the Hann and $\textrm{Hann}^{5}$ windows for $N=7,8,9,10$ and $L=72,144,288$. As in Fig.~\ref{fig:fig41}, the solid Hann curves fall with increasing $L$ at fixed $N$. The dashed curves use $\textrm{Hann}^{5}$. For $N=10$ at $\textrm{CCDF}=10^{-3}$, increasing $L$ from 72 to 144 and 288 lowers PAPR from about 22.9 to 21.2 and 14.2~dB, respectively. Even at $L=288$, the penalty relative to conventional DFT-S-OFDM is 5.8~dB, larger than the single-symbol penalty in Fig.~\ref{fig:fig41}.

  Short, high-order corrections in Algorithm~\ref{alg:alg2} benefit most from the $\textrm{Hann}^{5}$ taper. At $\textrm{CCDF}=10^{-3}$ for $L=72$ and $N=7,8,9,10$, the conventional window gives about 14.2, 16.8, 19.4, and 22.9~dB. With $\textrm{Hann}^{5}$, these values fall to about 9.5, 11.1, 14.2, and 14.5~dB, respectively. The reductions are about 4.7, 5.8, 5.3, and 8.5~dB. For $L=144$ and $N=9,10$, the $\textrm{Hann}^{5}$ window reduces PAPR by about 2.8 and 4.7~dB, respectively. At $L=288$ and $N=10$, it lowers PAPR from about 14.2 to 11.3~dB, narrowing the gap to conventional DFT-S-OFDM from about 5.8 to 2.9~dB.

  For $N=8,9,10$, Algorithm~\ref{alg:alg2} with $\textrm{Hann}^{5}$ at $L=72$ yields a 10-symbol PAPR about 0.8, 3.8, and 6.7~dB lower, respectively, than the Hann window at $L=144$.

  The effect of $\textrm{Hann}^{5}$ on 10-symbol PAPR depends on the pair $(N,L)$. At $(N,L)=(7,144),(8,144),(9,288)$, the $\textrm{Hann}^{5}$ window raises PAPR by about 2.6, 0.4, and 1.5~dB, respectively. The two windows give nearly identical results at $(N,L)=(7,288),(8,288)$. With $\textrm{Hann}^{5}$ in Algorithm~\ref{alg:alg2}, PAPR rises and then falls as $L$ increases from 72 to 144 and 288 at every tested order, as in Fig.~\ref{fig:fig41}.

  For all seven configurations with appreciable PAPR reductions in Figs.~\ref{fig:fig41} and~\ref{fig:fig43}, the benefit of $\textrm{Hann}^{5}$ is larger over 10 symbols than over one. For Algorithm~\ref{alg:alg2} at $N=10$ and $L=72$, for example, the reductions are about 6.1 and 8.5~dB over one and 10 symbols, respectively.

  Figs.~\ref{fig:fig40}--\ref{fig:fig43} favor Algorithm~\ref{alg:alg1} when peak power limits the design. At $\textrm{CCDF}=10^{-3}$ and $N=10$, Algorithm~\ref{alg:alg1} raises the single- and 10-symbol PAPRs by at most about 0.2 and 0.4~dB, respectively. For Hann-windowed Algorithm~\ref{alg:alg2}, a longer smoothing interval limits the penalty. The $\textrm{Hann}^{5}$ taper also reduces peaks in the high-order cases tested at $L=72$ or $N=10$. At $N=10$ and $L=72$, a penalty remains despite reductions of 6.1 and 8.5~dB over one and 10 symbols. For any given $N$ and $L$, the choice of $\textrm{Hann}^{5}$ also depends on the required ACLR in each band (Figs.~\ref{fig:fig38} and~\ref{fig:fig39}).

  \DFTResults

  \subsection{BER}\label{sec:sec6.3}

\begin{figure}[!tbp]
    \centering
    \includegraphics[width=.96\linewidth]{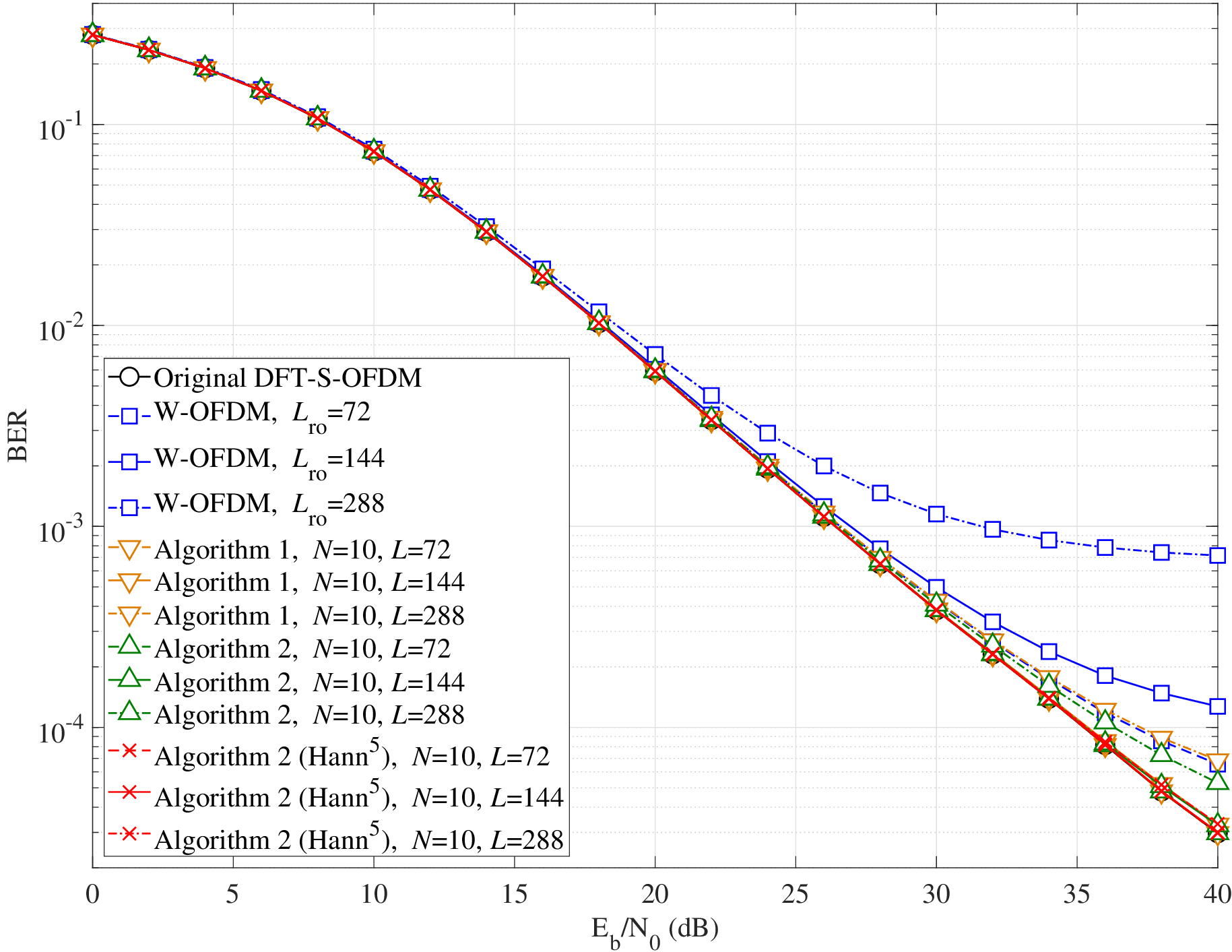}
    \caption{BER for DFT-S-OFDM with windowing or smoothing in EVA Rayleigh fading ($f_{\textrm{D}}=0$~Hz).}
    \label{fig:fig44}
  \end{figure}

  Fig.~\ref{fig:fig44} compares the BERs of the three S-OFDM variants in static EVA fading ($f_{\textrm{D}}=0$) at $N=10$ and $L=72,144,288$. At $\textrm{BER}=10^{-3}$, conventional DFT-S-OFDM requires about 26.4~dB in $\textrm{E}_{\textrm{b}}\textrm{/N}_{\textrm{0}}$ and S-OFDM requires 26.4--26.6~dB. W-OFDM requires about 26.6 and 26.9~dB at $L_{\rm ro}=72,144$, respectively, and 31.6~dB at $L_{\rm ro}=288$, a penalty of 5.2~dB. At $\textrm{E}_{\textrm{b}}\textrm{/N}_{\textrm{0}}=40$~dB, the BER is about $3\times 10^{-5}$ for conventional DFT-S-OFDM and between $3\times 10^{-5}$ and $7\times 10^{-5}$ for S-OFDM. Even at $L=288$, the S-OFDM BER remains of order $10^{-5}$, well below the $7\times 10^{-4}$ observed for W-OFDM at $L_{\rm ro}=288$.

\begin{figure}[!tbp]
    \centering
    \includegraphics[width=.96\linewidth]{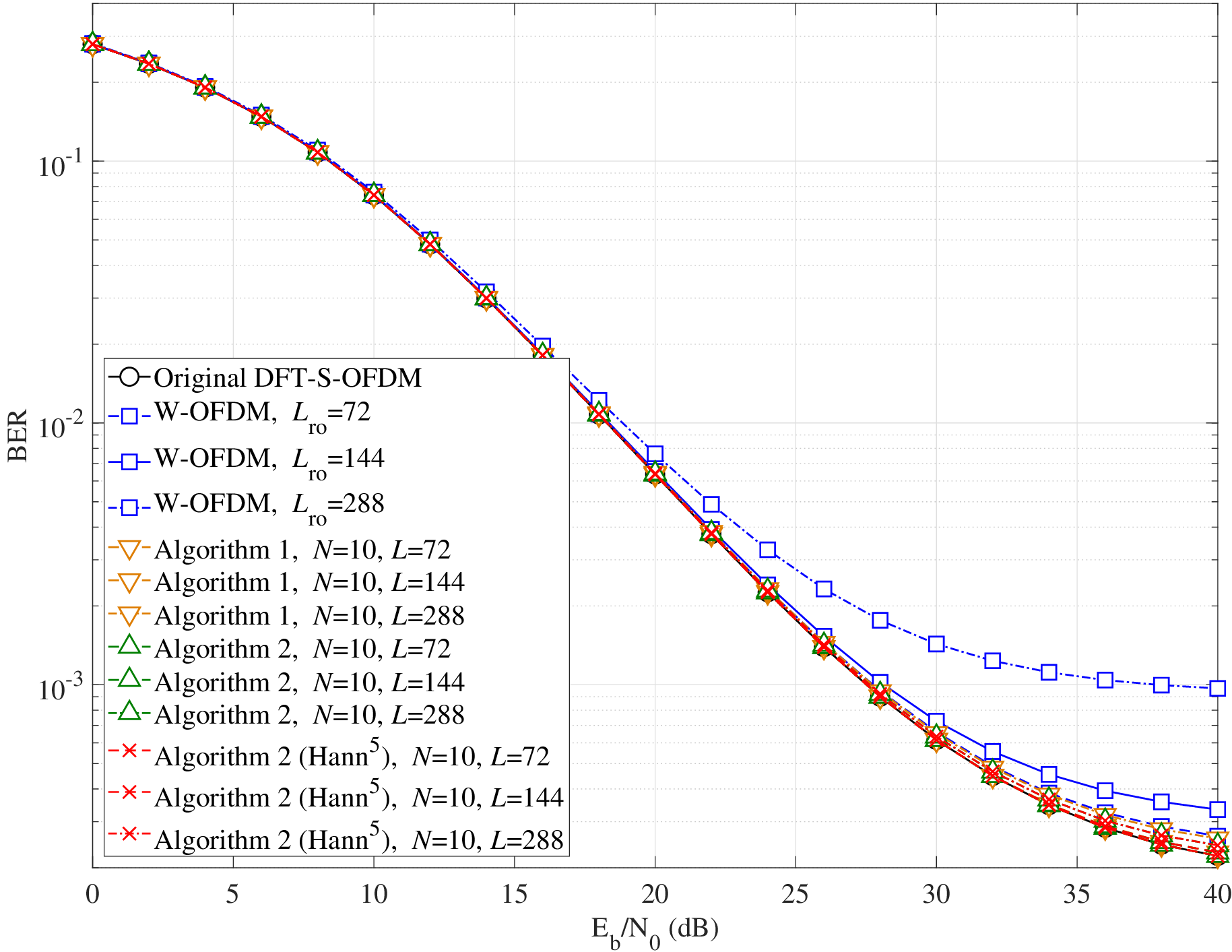}
    \caption{BER for DFT-S-OFDM with windowing or smoothing in EVA Rayleigh fading ($f_{\textrm{D}}=111.11$~Hz).}
    \label{fig:fig45}
  \end{figure}

  At $f_{\textrm{D}}=111.11$~Hz (Fig.~\ref{fig:fig45}), the bit SNR required for $\textrm{BER}=10^{-3}$ is about 27.5~dB for conventional DFT-S-OFDM and 27.5--27.7~dB for S-OFDM. W-OFDM requires about 27.7 and 28.1~dB at $L_{\rm ro}=72,144$, respectively, and 37.7~dB at $L_{\rm ro}=288$. Compared with the static channel in Fig.~\ref{fig:fig44}, conventional DFT-S-OFDM requires an increase in $\textrm{E}_{\textrm{b}}\textrm{/N}_{\textrm{0}}$ of about 1.1~dB. The S-OFDM penalty remains within 0--0.2~dB, whereas the W-OFDM penalty at $L_{\rm ro}=288$ rises from about 5.2 to 10.2~dB. At $\textrm{E}_{\textrm{b}}\textrm{/N}_{\textrm{0}}=40$~dB, the BER is about $2\times 10^{-4}$ for conventional DFT-S-OFDM and $2\times 10^{-4}$ to $3\times 10^{-4}$ for S-OFDM. W-OFDM at $L_{\rm ro}=288$ remains near $10^{-3}$.

  Most of the BER difference in Figs.~\ref{fig:fig44} and~\ref{fig:fig45} arises from the penalty incurred by W-OFDM with a long roll-off. At both Doppler shifts, the bit SNR required by S-OFDM remains close to that of conventional DFT-S-OFDM.

  \subsection{Parameter Selection}\label{sec:sec6.4}

  For short corrections, Algorithm~\ref{alg:alg1} preserves more of the PAPR reduction from DFT spreading than high-order Hann-windowed Algorithm~\ref{alg:alg2}, especially over 10 symbols. We therefore consider Algorithm~\ref{alg:alg1} first for peak-limited links. For stringent far-band ACLR targets, high-order Algorithm~\ref{alg:alg2} gives similar results with either the Hann or the $\textrm{Hann}^{5}$ window. The conventional Hann window generally gives higher near-band ACLR, and a longer interval can limit peaks. With $\textrm{Hann}^{5}$, choosing $N$ and $L$ requires checking the PAPR over both observation intervals and the near-band ACLR.

  For each W-OFDM roll-off length in $L_{\rm ro}=72,144,288$, Table~\ref{tab:tab4} lists candidates selected from $N=0,1,\ldots ,10$ and $L=72,144,288$. We apply the criteria and conditional bounds of Table~\ref{tab:tab3} using DFT-S-OFDM reference curves throughout.

  With the modified window, PAPR varies nonmonotonically with smoothing length (Figs.~\ref{fig:fig41} and~\ref{fig:fig43}). Each bound in Table~\ref{tab:tab4} therefore applies only to the configuration listed and remains conditional on the assumption in Section~\ref{sec:sec5.4}.

  All 10 configurations in Table~\ref{tab:tab4} use $L=L_{\rm ro}$. Nine improve ACLR in both bands. The exception, Algorithm~\ref{alg:alg1} at $N=5$ and $L=144$, loses 1.14~dB in the nearer band and gains 3.01~dB in the farther band.

  Among the configurations with $L=L_{\rm ro}=72$, Algorithm~\ref{alg:alg1} at $N=4$ gives the largest near-band gain, 1.40~dB, and a far-band gain of 2.51~dB. Compared with W-OFDM, it adds 492 real multiplications and 646 real additions per symbol, or 1.00\% and 0.96\% of the respective counts for a 2048-point IFFT. The conditional upper bounds on the single- and 10-symbol PAPR differences are $-0.057$ and $-0.052$~dB, respectively. The corresponding bounds on the bit SNR differences are $-0.16$ and $-0.20$~dB in the static and time-varying EVA channels.

  Hann-windowed Algorithm~\ref{alg:alg2} at $N=8$ and $L=L_{\rm ro}=288$ achieves the largest far-band gain in Table~\ref{tab:tab4}. Relative to W-OFDM at $L_{\rm ro}=288$, this configuration improves near- and far-band ACLR by 1.00 and 19.52~dB and reduces single- and 10-symbol PAPR by about 0.26 and 0.050~dB, respectively. The conditional upper bounds on the bit SNR differences at the target BER are $-5.08$ and $-10.09$~dB in static and time-varying EVA fading, respectively. As Figs.~\ref{fig:fig44} and~\ref{fig:fig45} show, most of this gap arises from the BER penalty of W-OFDM with a long roll-off.

  \section{Conclusion}\label{sec:sec7}

  We have proposed S-OFDM as a transmitter-side alternative to W-OFDM for sidelobe suppression in wideband systems. S-OFDM measures the signal jump and estimates the derivative jumps at each symbol boundary from a few IFFT output samples. Applying central differences to each symbol's periodic extension avoids summing over the active subcarriers. A precomputed real matrix maps the estimated mismatches to a short smoothing signal. The enhanced algorithm incorporates terminal constraints into this matrix to reduce leakage at large frequency offsets without increasing the per-symbol operation count. Neither algorithm requires receiver modifications.

  For fixed derivative and accuracy orders and a fixed smoothing length in samples, the additional cost per symbol is independent of the number of active subcarriers. W-OFDM shares this property when its roll-off length is fixed in samples. At a fixed subcarrier spacing, the savings over methods that process every active subcarrier grow as the allocation widens. For small allocations, those methods can still cost less.

  In the simulations, Algorithm~\ref{alg:alg1} with sixth-order accurate central differences closely reproduced the spectra obtained with exact derivatives. With the enhanced algorithm, increasing the derivative order generally improved spectral confinement but could raise PAPR for short corrections. The modified Hann window limited this increase at the expense of near-band ACLR. With perfect synchronization and channel knowledge, the tested S-OFDM configurations required little additional bit SNR at $\textrm{BER}=10^{-3}$ relative to conventional OFDM and DFT-S-OFDM.

  For OFDM, Hann-windowed Algorithm~\ref{alg:alg2} with $N=6$ and $L=72$ improves near- and far-band ACLR by 5.86 and 39.12~dB, respectively, over W-OFDM at $L_{\rm ro}=72$. Its additional real multiplications and additions account for 1.67\% and 1.44\% of the respective operation counts for a 2048-point IFFT.

  For DFT-S-OFDM, Algorithm~\ref{alg:alg1} with $N=4$ and $L=72$ is a candidate when computational cost and peak power are the main constraints. Hann-windowed Algorithm~\ref{alg:alg2} with $N=8$ and $L=288$ provides stronger far-band suppression.

  Some short corrections improve far-band ACLR with fewer multiplications than W-OFDM. Under the combined criteria in Tables~\ref{tab:tab3} and~\ref{tab:tab4}, however, all selected configurations require more arithmetic than their W-OFDM counterparts.
  Candidates identified from conditional bounds still require direct simulation. For the configurations examined here, smoothing adds little to the cost of conventional OFDM modulation. S-OFDM thus offers a practical alternative to W-OFDM when a short roll-off interval leaves excessive leakage and a longer one would degrade BER.

  \appendix[Central-Difference Weights and Their Computational Cost]\label{sec:sec8}

  Assume that $x(t)$ has continuous derivatives through the required order. We sample $x(m+v\Delta T)$ on a uniform grid with positive spacing $\Delta T$ and offsets $v=-u,-(u-1),\ldots ,u$. Using these $2u+1$ samples, we approximate the derivative of order $n$ at $m$ by
  \begin{equation}\label{equ:equ52}
    x^{(n)}(m)\approx \frac{1}{\left(\Delta T\right)^{n}}\sum_{v=-u}^{u} \alpha _{v}x(m+v\Delta T),
  \end{equation}
  where $\alpha _{v}$ denotes the weight for the corresponding sample offset.

  For fixed $m$ and $n$, we choose $\alpha _{v}$ so that the approximation is exact for every polynomial $x(m)$ of degree at most $q$.

  For $0\leq n\leq q$, expanding $x(m+v\Delta T)$ about $m$ as $\Delta T\to 0$ gives
  \begin{equation}\label{equ:equ53}
    \scalebox{0.94}{$\displaystyle x(m+v\Delta T)=\sum_{r=0}^{q} \frac{(v\Delta T)^{r}}{r!}x^{(r)}(m)+O\left((\Delta T)^{q+1}\right).$}
  \end{equation}

  Substituting~\eqref{equ:equ53} into the right-hand side of~\eqref{equ:equ52} yields
  % Layout only. Keep (54) within the IEEE column without changing the equation.
  {\thinmuskip=1mu
    \begin{align}\label{equ:equ54}
      \frac{1}{(\Delta T)^{n}}\sum_{v=-u}^{u} \alpha _{v}x(m+v\Delta T)
      =&\sum_{r=0}^{q} \left(\frac{(\Delta T)^{r-n}}{r!}\sum_{v=-u}^{u} \alpha _{v}v^{r}\right) \nonumber \\
      &\cdot x^{(r)}(m) \!+\! O\left((\Delta T)^{q+1-n}\right).
    \end{align}
  }

  To recover $x^{(n)}(m)$ exactly on this polynomial space, the coefficient in~\eqref{equ:equ54} must equal one for $r=n$ and zero for $r\ne n$ with $r\leq q$. For $q=2u$, the $2u+1$ moment conditions are
  \begin{equation}\label{equ:equ55}
    \sum_{v=-u}^{u} \alpha _{v}v^{r}=\left\{\begin{array}{@{}ll@{}}\displaystyle n!, & r=n,\\[3pt]\displaystyle 0, & r=0,1,\ldots ,2u\,(r\ne n).\end{array}\right.
  \end{equation}

  Arranging the rows by polynomial degree and the columns by sample offset gives
  {\setlength{\arraycolsep}{3pt}
    \begin{equation}\label{equ:equ56}
      \underbrace{\left[\begin{matrix}1 & 1 & \cdots  & 1\\(-u)^{1} & (-u \!+\! 1)^{1} & \cdots  & u^{1}\\(-u)^{2} & (-u \!+\! 1)^{2} & \cdots  & u^{2}\\\vdots  & \vdots  &  & \vdots \\(-u)^{2u} & (-u \!+\! 1)^{2u} & \cdots  & u^{2u}\end{matrix}\right]}_{\mathbf{U}}
      \underbrace{\left[\begin{matrix}\alpha _{-u}\\\vdots \\\alpha _{-u+n-1}\\\alpha _{-u+n}\\\alpha _{-u+n+1}\\\vdots \\\alpha _{u}\end{matrix}\right]}_{\mathbf{a}}
      \!=\!
      \underbrace{\left[\begin{matrix}0\\\vdots \\0\\n!\\0\\\vdots \\0\end{matrix}\right]}_{\mathbf{e}_n}\!.
  \end{equation}}

  For derivative order $n$, set $u=u_{n}$. The matrix $\mathbf{U}$ in~\eqref{equ:equ56} has $2u_{n}+1$ columns. The scalar $U$ in~\eqref{equ:equ12} denotes the maximum stencil width over $0\leq n\leq N$.
  The only nonzero entry of $\mathbf{e}_n$ is in row $n+1$. This row corresponds to $r=n$, and the entry equals $n!$. The nodes of the $(2u+1)\times (2u+1)$ Vandermonde matrix $\mathbf{U}$ are distinct, so $\left|\mathbf{U}\right|\ne 0$. Hence $\mathbf{U}$ is nonsingular and~\eqref{equ:equ56} has a unique solution. Here, $r=0,\ldots ,2u$ and $v=-u,\ldots ,u$, with each zeroth power defined as one. Reversing the weights and multiplying them by $(-1)^{n}$ preserves the moment equations. By uniqueness, the transformed weights must equal the original weights.

  It follows that $\alpha _{-v}=(-1)^{n}\alpha _{v}$. For even $n$, symmetry gives $\alpha _{-v}=\alpha _{v}$, so only the equations in~\eqref{equ:equ55} with even $r$ remain. This leaves $u+1$ equations in $u+1$ unknowns. For odd $n$, antisymmetry gives $\alpha _{-v}=-\alpha _{v}$ and $\alpha _{0}=0$. The equations in~\eqref{equ:equ55} with odd $r$ then form a system of $u$ equations in $u$ unknowns.

  The reduced matrix obtained from $\mathbf{U}$ has dimensions $V_{n}\times V_{n}$. We solve the reduced form of~\eqref{equ:equ56} by Gaussian elimination. Following~\cite{MathonlineElimination}, we count elimination and back substitution, excluding pivot comparisons, row exchanges, and system assembly. We count divisions as multiplications and subtractions as additions. The resulting real operation counts are
  \begin{equation}\label{equ:equ57}
    \tilde{C}_{\textrm{mul,coef}}=\frac{V_{n}}{3}(V_{n}^{2}+3V_{n}-1),
  \end{equation}
  \begin{equation}\label{equ:equ58}
    \tilde{C}_{\textrm{add,coef}}=\frac{V_{n}}{6}(2V_{n}^{2}+3V_{n}-5).
  \end{equation}

  Summing these counts over derivative orders one through $N$ gives
  \begin{equation}\label{equ:equ59}
    \bar{C}_{\textrm{mul,coef}}=\frac{1}{3}\sum_{n=1}^{N} V_{n}(V_{n}^{2}+3V_{n}-1),
  \end{equation}
  \begin{equation}\label{equ:equ60}
    \bar{C}_{\textrm{add,coef}}=\frac{1}{6}\sum_{n=1}^{N} V_{n}(2V_{n}^{2}+3V_{n}-5).
  \end{equation}

  For fixed accuracy order, solving the systems separately has a leading cost of $N^{4}$. The transmitter incurs this cost only when generating the weights.

  To determine the accuracy for positive derivative orders, assume that the signal has continuous derivatives through order $2u+2$. For $r=0,1,\ldots ,2u$, all moments in~\eqref{equ:equ55} vanish except at $r=n$. The first possible error term therefore has degree $r=2u+1$. For even $n$ and odd $r$, the summand $\alpha _{v}v^{r}$ is odd, so $\sum_{v=-u}^{u} \alpha _{v}v^{r}=0$. The term at $r=2u+1$ vanishes, and the first possible contribution occurs at $r=2u+2$. Its order is $O((\Delta T)^{2u+2-n})$, giving accuracy order $p=2u-n+2$.

  For odd $n$ and even $r$, the summand $\alpha _{v}v^{r}$ is odd and $\sum_{v=-u}^{u} \alpha _{v}v^{r}=0$. The term at $r=2u+1$ can then contribute. The truncation error is $O((\Delta T)^{2u+1-n})$ and the accuracy order is $p=2u-n+1$.

  Substituting these expressions for the accuracy order gives the reduced system dimensions in~\eqref{equ:equ59} and~\eqref{equ:equ60}. For even $n$, $V_{n}=u+1=\frac{1}{2}\left(n+p\right)$. For odd $n$, $V_{n}=u=\frac{1}{2}\left(n+p-1\right)$.

  \IEEEtriggeratref{34}
  \bibliographystyle{IEEEtran}
  \bibliography{OOBE_Waveform_Reference}

  \DifferenceCoefficients
\end{document}

%% file: tables.tex
\newcounter{algorithm}

\newcommand{\PriorMethods}{%
  \begin{table*}[!tp]
    \caption{Additional Complex Multiplications per Symbol, Sidelobe Suppression, and Relative BER}
    \label{tab:tab1}
    \centering
    \footnotesize
    \setlength{\tabcolsep}{1.25pt}
    \renewcommand{\arraystretch}{0.973}
    \begin{tabular*}{\textwidth}{@{}l@{\extracolsep{\fill}}cccc@{}}
      \toprule
      \textbf{Method} & \textbf{Transmitter} & \textbf{Receiver} & \textbf{Suppression} & \textbf{Relative BER}\\
      \midrule
      Rectangular CP-OFDM & $0$ & $0$ & Poor & Reference\\
      \midrule
      \multicolumn{5}{@{}l}{\emph{Frequency-domain processing}}\\
      Constellation expansion~\cite{Pagadarai2008CE} & $O(IJ_{\rm f}(K+1))$ & $0$ & Good & Higher\\
      EVM-constrained shaping~\cite{9214877} & $O(IN_{\rm t}(K+1)(J_{\rm f}+1))$ & $0$ & Excellent & ---\\
      Spatial projection~\cite{9390405} & $O(KN_{\rm t}[(I+1)N_{\rm t}+I(J_{\rm f}+1)])$ & $0$ & Excellent & ---\\
      Minimum-leakage precoding~\cite{5672368} & $O(KD)$ & $O(KD)$ & Good & Comparable\\
      Structured precoding~\cite{10411926} & $O((K_{\rm u}+R)(K-R))$ & $O(K_{\rm u}[K_{\rm p}+(I-1)K_{\rm u}+Ib])$ & Good & ---\\
      Correlative CP-OFDM~\cite{5769519} & $O(K(2d+3))$ & $O(Kq^{2d}(2d+6))$ & Good & Higher\\
      Orthogonal CP-OFDM~\cite{5769519} & $O(KD)$ & $O(KD)$ & Good & Comparable\\
      Correlative IOFDMA~\cite{6648359} & $O(K_{\rm sub}(d+2))$ & $O(K_{\rm sub}q^{d+1}(2d+8))$ & Good & Higher / Lower\\
      Orthogonal IOFDMA~\cite{6648359} & $O((d-1)K_{\rm sub}\log K_{\rm sub})$ & $O((d-1)K_{\rm sub}\log K_{\rm sub})$ & Good & Comparable / Lower\\
      Oversampled spectral precoding~\cite{6675844} & $O(KD)$ & $O(KD)$ & Good & ---\\
      Correlative CE-OFDM~\cite{5407621} & $O(K(d+1))$ & $O(Kq^d(2d+6))$ & Good & Higher\\
      Orthogonal CE-OFDM~\cite{5407621} & $O(K^2)$ & $O(K^2)$ & Good & Comparable\\
      \multirow{2}{*}{Spectral-null projection~\cite{5353250,8290572}} & \multirow{2}{*}{$O(2KJ_{\rm f})$} & $0$ & \multirow{2}{*}{Good} & Higher\\
      & & $O(2IKJ_{\rm f})$ & & Comparable\\
      Subband projection~\cite{6148126} & $O(J_{\rm f}(2K_{\rm sub}-R))$ & $O(R(K_{\rm sub}-R))$ & Good & Higher\\
      Reserved-tone optimization~\cite{8654601} & $O(R(2K-R)+\rho KR^2)$ & $O(R(2K-R))$ & Good & Higher\\
      Mask-constrained precoding~\cite{9272987} & $O(KR)$ & $O(KR)$ & Excellent & Comparable\\
      Windowed orthogonal precoding~\cite{9874813} & $O(R(2K-R)+2L_{\rm ro})$ & $O(R(2K-R))$ & Good & Comparable\\
      Windowed AIC~\cite{9874813} & $O(RD+2L_{\rm ro})$ & $0$ & Good & Comparable\\
      Linear AIC~\cite{6857325,10411926} & $O(RD)$ & $0$ & Fair & Comparable\\
      Extended AIC~\cite{5393050} & $O(RD+\sum_{r=1}^{R}L_{\rm w}^{(r)})$ & $0$ & Excellent & ---\\
      Variable-duration cancellation~\cite{7934311} & $O(RD+\sum_{r=1}^{R}L_{\rm w}^{(r)})$ & $0$ & Excellent & ---\\
      \midrule
      \multicolumn{5}{@{}l}{\emph{Time-domain processing}}\\
      Generalized pulses~\cite{8611228} & $O(K_{\rm a}(R+2L_{\rm w})+2L_{\rm ro})$ & $0$ & Excellent & Comparable\\
      Time-shifted pulses~\cite{11006891} & $O(K_{\rm a}[SR+(S+1)L_{\rm w}]+2L_{\rm ro})$ & $0$ & Excellent & Comparable\\
      f-OFDM~\cite{7417854} & $O(HF)$ & $0$ & Good & ---\\
      f-OFDM~\cite{8101543} & $O(HF+K_{\rm sub})$ & $O(HF)$ & Good & Lower\\
      Fast convolution~\cite{7886313} & $O(C_{\rm FC}(0))$ & $O(C_{\rm FC}(0))$ & Excellent & ---\\
      Generalized fast convolution~\cite{8985413} & $O(C_{\rm FC}(V))$ & $0$ & Good & ---\\
      Edge windowing~\cite{6024416} & $O(\tfrac{M}{2}\log_2 M+M+2(L_{\rm ro}^{\rm in}+L_{\rm ro}^{\rm edge}))$ & $0$ & Good & ---\\
      \multirow{2}{*}{W-OFDM~\cite{prasad2004ofdm,6568951,10979691}} & \multirow{2}{*}{$O(2L_{\rm ro})$} & $0$ & \multirow{2}{*}{Good} & Comparable\\
      & & $O(2L_{\rm ro}^{\rm rx})$ & & Lower\\
      W-OFDM~\cite{7886313} & $O(2L_{\rm ro})$ & $0$ & Fair & ---\\
      \midrule
      \multicolumn{5}{@{}l}{\emph{{\it N}-Continuity}}\\
      NC-OFDM~\cite{4753946,7490420,9956945} & $O(2K^2)$ & $O(2IK^2)$ & Excellent & Comparable\\
      \multirow{3}{*}{Orthogonal NC-OFDM~\cite{6612129}} & \multirow{3}{*}{$O(KD)$} & $0$ & \multirow{3}{*}{Good} & Higher\\
      & & $O(KD)$ & & Comparable\\
      & & $O(I(2D+1)(2N+2))$ & & Higher\\
      Factored NC-OFDM~\cite{10816432} & $O(2P(2K-P))$ & $O(P(2K-P))$ & Good & Comparable\\
      CP alignment~\cite{7357507} & $O(P(2K+P+L_{\rm w}))$ & $0$ & Good & Comparable\\
      Decaying mask~\cite{11237186} & $O(P(2K+L_{\rm w}))$ & $0$ & Good & Comparable\\
      Full-length TD-NC-OFDM~\cite{7490420,9956945} & $O(2NK+(N+1)(L_{\rm w}+2N+1))$ & $O(2IK^2)$ & Excellent & Higher\\
      Low-interference TD-NC-OFDM~\cite{7405731,9956945} & $O(2NK+(N+1)L_{\rm w})$ & $0$ & Excellent & Comparable\\
      \multirow{2}{*}{Dual-basis smoothing~\cite{WeiOptimizedSmoothing}} & \multirow{2}{*}{$O(2KP+P_{\rm b}(L_{\rm w}+P))$} & $0$ & \multirow{2}{*}{Good} & Comparable\\
      & & $O(3IKP)$ & & Comparable\\
      S-OFDM (this work) & $O(\tfrac{N}{2}(N+2p-1)+(N+1)L)$ & $0$ & Good & Comparable\\
      \bottomrule
    \end{tabular*}
    \par\smallskip
    \begin{minipage}{\textwidth}
      \footnotesize
      \emph{Complexity.} $O(\cdot)$ describes the extra complex multiplications per symbol. Each division or real weight applied to a complex sample counts once. $0$ means no extra products or divisions. Counts exclude sums, lookups, shared transforms, one-tap equalization, and setup. They cover one allocation, interleaved group, or CE-OFDM component block and all antennas in~\cite{9214877,9390405}.\\[1pt]
      \emph{Subcarriers.} $K,D,K_{\rm sub},K_{\rm a},R$ count active tones, data symbols, tones per subband or group, shaped tones, and redundant or cancellation tones. $K_{\rm u},K_{\rm p}$ count unprotected and protected data tones. $b$ is the cancellation bandwidth in tones. $I,J_{\rm f},N_{\rm t},\rho$ denote iterations, spectral constraints, transmit antennas, and mean searches per symbol. $d$ is the precoder order and $q$ the number of levels per real axis.\\[1pt]
      \emph{Lengths in samples.} $L_{\rm ro}$ is the one-sided roll-off length. Superscripts $\rm rx$, $\rm in$, and $\rm edge$ denote receive, interior, and edge windows. S-OFDM smooths $L$ samples. Other corrections span $L_{\rm w}$ samples per segment or $L_{\rm w}^{(r)}$ per pulse $r$. $M,H,F$ denote FFT size, symbol hop, and filter length. Full-length TD-NC-OFDM uses $L_{\rm w}=M$. CP alignment and the decaying mask use $L_{\rm w}=H$.\\[1pt]
      \emph{Synthesis.} $S$ counts the original block and its shifts. $P=N+1$ counts conditions through derivative order $N$. $P_{\rm b}$ is the basis size in~\cite{WeiOptimizedSmoothing} and $p$ the accuracy order. The S-OFDM count follows~\eqref{equ:equ29} in complex units.\\[1pt]
      \emph{Fast convolution.} $C_{\rm FC}(v)=n_{\rm b}[T(B)+\sum_{g=1}^{G}(T(B_g)+W_g)+v]$, with $T(x)=(x/2)\log_2 x$ and $n_{\rm b}=H/(B-A)$ blocks per hop in steady state. $B,B_g,A,G$ denote full-band and subband transform sizes, overlap in full-rate samples, and subband count. $W_g$ counts weighted bins and $V$ time-window products per block. Weights include transform scaling.\\[1pt]
      \emph{Suppression.} For the cited settings, Excellent denotes a deep notch or compliance with a stringent mask, Good a clear reduction, Fair limited band-edge attenuation, and Poor the rectangular reference.\\[1pt]
      \emph{Relative BER.} Higher, Comparable, and Lower refer to the rectangular-pulse reference at similar signal-to-noise ratios. A dash (---) indicates insufficient evidence. For IOFDMA, a slash separates white Gaussian noise (first) from multipath fading (second). Stacked grades follow the receiver entries from top to bottom. For~\cite{9272987,6857325,9874813,8611228,11006891} and transmit-only W-OFDM, Comparable assumes equal data energy, white noise, and sufficient guard time. NC-OFDM grades use the higher orders in~\cite{4753946,6612129,7490420}. The S-OFDM grade follows Figs.~\ref{fig:fig17} and~\ref{fig:fig23}.
    \end{minipage}
  \end{table*}
}

\newcommand{\AlgorithmOne}{%
  \begin{table}[!t]
    \footnotesize
    \refstepcounter{algorithm}\label{alg:alg1}
    \hrule\smallskip
    \noindent\textbf{Algorithm \thealgorithm.} S-OFDM With Boundary Matching\par
    \smallskip\hrule\smallskip
    \noindent \textbf{Initialization.} Precompute and store $\mathbf{A}_{p}$ and $\mathbf{Q}_{f}\mathbf{P}_{f}^{-1}$. Initialize $\tilde{\mathbf{x}}_{\textrm{0}}$ to zero for the first symbol.\par
    \noindent \textbf{Input.} $\mathbf{x}_{i}$\par
    \noindent \textbf{Output.} $\bar{\mathbf{x}}_{i}$\par
    \noindent\hangindent=1.5em\makebox[1.5em][l]{1)}Extract $\tilde{\mathbf{x}}_{i-1}$ and $\tilde{\mathbf{x}}_{i}$ from the periodic extensions of adjacent symbols.\par
    \noindent\hangindent=1.5em\makebox[1.5em][l]{2)}Estimate the boundary mismatches $\Delta \mathbf{x}_{i}$ using~\eqref{equ:equ11}.\par
    \noindent\hangindent=1.5em\makebox[1.5em][l]{3)}Compute the smoothing signal $\mathbf{w}_{i}$ using~\eqref{equ:equ18}.\par
    \noindent\hangindent=1.5em\makebox[1.5em][l]{4)}Zero-pad the smoothing signal and add it as in~\eqref{equ:equ20}. Update the sample buffer and output $\bar{\mathbf{x}}_{i}$.\par
    \smallskip\hrule
  \end{table}
}

\newcommand{\ApproximationErrors}{%
  \begin{table}[!t]
    \centering
    \caption{Mean Relative Errors in the Estimated Boundary Mismatches}\label{tab:tab2}
    \footnotesize
    \setlength{\tabcolsep}{3pt}
        \renewcommand{\arraystretch}{1.08}
    \begin{tabular*}{\columnwidth}{@{\extracolsep{\fill}}ccccc@{}}
      \toprule
      $n$ & $p=2$ & $p=4$ & $p=6$ & $p=8$ \\
      \midrule
      0 & 0 & 0 & 0 & 0 \\
      1 & 0.0192 & 5.1229e-04 & 1.5090e-06 & 4.6904e-07 \\
      2 & 0.0104 & 1.9067e-04 & 4.3149e-06 & 1.0931e-07 \\
      3 & 0.0322 & 0.0010 & 3.4528e-05 & 1.1605e-06 \\
      4 & 0.0221 & 5.4451e-04 & 1.4533e-05 & 4.1018e-07 \\
      5 & 0.0446 & 0.0017 & 6.2549e-05 & 2.2592e-06 \\
      6 & 0.0340 & 0.0010 & 3.2253e-05 & 1.0031e-06 \\
      7 & 0.0568 & 0.0025 & 1.0130e-04 & 3.9253e-06 \\
      8 & 0.0460 & 0.0017 & 5.9225e-05 & 2.0157e-06 \\
      9 & 0.0688 & 0.0034 & 1.5252e-04 & 6.3310e-06 \\
      10 & 0.0580 & 0.0025 & 9.7169e-05 & 3.5983e-06 \\
      \bottomrule
    \end{tabular*}
  \end{table}
}

\newcommand{\AlgorithmTwo}{%
  \begin{table}[!t]
    \footnotesize
    \refstepcounter{algorithm}\label{alg:alg2}
    \hrule\smallskip
    \noindent\textbf{Algorithm \thealgorithm.} S-OFDM With Terminal Constraints\par
    \smallskip\hrule\smallskip
    \noindent \textbf{Initialization.} Precompute and store $\mathbf{A}_{p}$ and $[\begin{matrix}\mathbf{Q}_{f} & \mathbf{Q}_{\tilde{f}}\end{matrix}]\mathbf{P}$. Initialize $\tilde{\mathbf{x}}_{\textrm{0}}$ to zero for the first symbol.\par
    \noindent \textbf{Input.} $\mathbf{x}_{i}$\par
    \noindent \textbf{Output.} $\bar{\mathbf{x}}_{i}$\par
    \noindent\hangindent=1.5em\makebox[1.5em][l]{1)}Extract $\tilde{\mathbf{x}}_{i-1}$ and $\tilde{\mathbf{x}}_{i}$ from the periodic extensions of adjacent symbols.\par
    \noindent\hangindent=1.5em\makebox[1.5em][l]{2)}Estimate the boundary mismatches $\Delta \mathbf{x}_{i}$ using~\eqref{equ:equ11}.\par
    \noindent\hangindent=1.5em\makebox[1.5em][l]{3)}Compute the smoothing signal $\bar{\mathbf{w}}_{i}$ using~\eqref{equ:equ49}.\par
    \noindent\hangindent=1.5em\makebox[1.5em][l]{4)}Zero-pad the smoothing signal and add it as in~\eqref{equ:equ20}. Update the sample buffer and output $\bar{\mathbf{x}}_{i}$.\par
    \smallskip\hrule
  \end{table}
}

\newcommand{\OFDMResults}{%
  \begin{table*}[!t]
    \centering
    \caption{Comparison of S-OFDM and W-OFDM Without DFT Spreading}\label{tab:tab3}
    \footnotesize
    \setlength{\tabcolsep}{3.3pt}
    \renewcommand{\arraystretch}{1.09}
    \resizebox{\textwidth}{!}{%
      \begin{tabular}{@{}lccccccccccc@{}}
        \toprule
        \multicolumn{3}{c}{S-OFDM} & W-OFDM & \multicolumn{2}{c}{ACLR gain (dB)} & \multicolumn{2}{c}{PAPR difference (dB)} & \multicolumn{2}{c}{Bit SNR difference (dB)} & \multicolumn{2}{c}{Extra operations/symbol (ratio)} \\
        \cmidrule(lr){1-3}\cmidrule(lr){4-4}\cmidrule(lr){5-6}\cmidrule(lr){7-8}\cmidrule(lr){9-10}\cmidrule(lr){11-12}
        Algorithm & $N$ & $L$ & $L_{\rm ro}$ & $\mathcal{B}_{1}$ & $\mathcal{B}_{2}$ & 1 sym. & 10 sym. & $f_{\textrm{D}}$ $=$ 0~Hz & $f_{\textrm{D}}$ $=$ 111.11~Hz & Real mult. & Real add. \\
        \midrule
        Alg.~1 & $3$ & $72$ & $72$ & $+1.37$ & $+0.99$ & $\leq -0.127$ & $\leq -0.089$ & $\leq -0.09$ & $\leq -0.15$ & $+330\;(2.15)$ & $+486\;(4.38)$ \\
        Alg.~1 & $4$ & $72$ & $72$ & $+1.40$ & $+2.54$ & $-0.128$ & $\leq -0.089$ & $-0.10$ & $-0.20$ & $+492\;(2.71)$ & $+646\;(5.49)$ \\
        Alg.~1 & $5$ & $72$ & $72$ & $+1.10$ & $+2.52$ & $-0.158$ & $\leq -0.089$ & $\leq -0.09$ & $\leq -0.15$ & $+656\;(3.28)$ & $+812\;(6.64)$ \\
        Alg.~1 & $6$ & $72$ & $72$ & $+0.64$ & $+2.34$ & $-0.121$ & $\leq -0.089$ & $\leq -0.09$ & $\leq -0.15$ & $+822\;(3.85)$ & $+976\;(7.78)$ \\
        Alg.~1 & $7$ & $72$ & $72$ & $+0.34$ & $+2.48$ & $-0.130$ & $\leq -0.089$ & $\leq -0.09$ & $\leq -0.15$ & $+990\;(4.44)$ & $+1146\;(8.96)$ \\
        Alg.~2 (Hann) & $3$ & $72$ & $72$ & $+1.73$ & $+5\sim 6$ & $\leq -0.130$ & $\leq -0.076$ & $\leq -0.09$ & $\leq -0.15$ & $+330\;(2.15)$ & $+486\;(4.38)$ \\
        Alg.~2 (Hann) & $4$ & $72$ & $72$ & $+2.44$ & $+18.85$ & $-0.131$ & $\leq -0.076$ & $-0.10$ & $-0.20$ & $+492\;(2.71)$ & $+646\;(5.49)$ \\
        Alg.~2 (Hann) & $5$ & $72$ & $72$ & $+3.53$ & $+28.63$ & $-0.160$ & $\leq -0.076$ & $\leq -0.09$ & $\leq -0.15$ & $+656\;(3.28)$ & $+812\;(6.64)$ \\
        Alg.~2 (Hann) & $6$ & $72$ & $72$ & $+5.86$ & $+39.12$ & $-0.115$ & $-0.08$ & $\leq -0.09$ & $\leq -0.15$ & $+822\;(3.85)$ & $+976\;(7.78)$ \\
        Alg.~2 (Hann$^{5}$) & $5$ & $72$ & $72$ & $-1.47$ & $+30.02$ & $\leq -0.127$ & $\leq -0.076$ & $\leq -0.09$ & $\leq -0.13$ & $+656\;(3.28)$ & $+812\;(6.64)$ \\
        Alg.~2 (Hann$^{5}$) & $6$ & $72$ & $72$ & $-0.21$ & $+42.26$ & $\leq -0.127$ & $\leq -0.076$ & $\leq -0.09$ & $\leq -0.13$ & $+822\;(3.85)$ & $+976\;(7.78)$ \\
        Alg.~2 (Hann$^{5}$) & $7$ & $72$ & $72$ & $-0.12$ & $+43.28$ & $-0.128$ & $-0.08$ & $\leq -0.09$ & $\leq -0.13$ & $+990\;(4.44)$ & $+1146\;(8.96)$ \\
        \midrule
        Alg.~1 & $3$ & $144$ & $72$ & $+6.34$ & $+4.78$ & $\leq -0.145$ & $\leq -0.124$ & $\leq -0.09$ & $\leq -0.13$ & $+906\;(4.15)$ & $+1062\;(8.38)$ \\
        Alg.~2 (Hann) & $3$ & $144$ & $72$ & $+6.38$ & $+5.19$ & $\leq -0.145$ & $\leq -0.076$ & $\leq -0.09$ & $\leq -0.13$ & $+906\;(4.15)$ & $+1062\;(8.38)$ \\
        Alg.~2 (Hann$^{5}$) & $3$ & $144$ & $72$ & $+1.72$ & $+5.01$ & $\leq -0.102$ & $\leq -0.076$ & $\leq -0.09$ & $\leq -0.13$ & $+906\;(4.15)$ & $+1062\;(8.38)$ \\
        \midrule
        Alg.~1 & $5$ & $144$ & $144$ & $-0.83$ & $+2.97$ & $-0.306$ & $\leq -0.313$ & $\leq -0.34$ & $\leq -0.36$ & $+1232\;(3.14)$ & $+1532\;(6.32)$ \\
        Alg.~1 & $6$ & $144$ & $144$ & $+1.01$ & $+2.98$ & $-0.311$ & $\leq -0.313$ & $\leq -0.34$ & $\leq -0.36$ & $+1542\;(3.68)$ & $+1840\;(7.39)$ \\
        Alg.~1 & $7$ & $144$ & $144$ & $+1.62$ & $+2.95$ & $-0.292$ & $\leq -0.313$ & $\leq -0.34$ & $\leq -0.36$ & $+1854\;(4.22)$ & $+2154\;(8.48)$ \\
        Alg.~1 & $8$ & $144$ & $144$ & $+1.57$ & $+2.95$ & $-0.306$ & $\leq -0.313$ & $\leq -0.34$ & $\leq -0.36$ & $+2168\;(4.76)$ & $+2466\;(9.56)$ \\
        Alg.~2 (Hann) & $5$ & $144$ & $144$ & $-0.14$ & $+25.23$ & $-0.307$ & $\leq -0.265$ & $\leq -0.35$ & $\leq -0.36$ & $+1232\;(3.14)$ & $+1532\;(6.32)$ \\
        Alg.~2 (Hann) & $6$ & $144$ & $144$ & $+2.91$ & $+31.03$ & $-0.312$ & $\leq -0.265$ & $\leq -0.35$ & $\leq -0.36$ & $+1542\;(3.68)$ & $+1840\;(7.39)$ \\
        \midrule
        Alg.~1 & $8$ & $288$ & $288$ & $-0.82$ & $+3.27$ & $-0.603$ & $\leq -0.685$ & $\leq -1.58$ & $\leq -1.94$ & $+4184\;(4.63)$ & $+4770\;(9.28)$ \\
        \bottomrule
    \end{tabular}}
    \par\smallskip
    \begin{minipage}{\textwidth}\footnotesize
      \textit{Note.} Differences are S-OFDM minus W-OFDM. Positive ACLR differences in the nearer band $\mathcal{B}_{1}$ or the farther band $\mathcal{B}_{2}$ and negative PAPR and bit SNR differences favor S-OFDM. We compare PAPR at CCDF $=10^{-3}$ and the required $\textrm{E}_{\textrm{b}}\textrm{/N}_{\textrm{0}}$ at BER $=10^{-3}$. Maximum Doppler shifts $f_{\textrm{D}}$ of 0 and 111.11~Hz correspond to static and time-varying EVA fading, respectively. Entries marked $\leq$ are conditional upper bounds (Section~\ref{sec:sec5.4}) that require direct simulation. Differences based on graph readings or rounded values are approximate. The last two columns give the extra real multiplications and additions per symbol relative to W-OFDM. Parentheses give the ratios of the S-OFDM counts to the W-OFDM counts. Both exclude the common modulation chain.
    \end{minipage}
  \end{table*}
}

\newcommand{\DFTResults}{%
  \begin{table*}[!t]
    \centering
    \caption{Comparison of S-OFDM and W-OFDM With DFT Spreading}\label{tab:tab4}
    \footnotesize
    \setlength{\tabcolsep}{3.3pt}
    \renewcommand{\arraystretch}{1.09}
    \resizebox{\textwidth}{!}{%
      \begin{tabular}{@{}lccccccccccc@{}}
        \toprule
        \multicolumn{3}{c}{S-OFDM} & W-OFDM & \multicolumn{2}{c}{ACLR gain (dB)} & \multicolumn{2}{c}{PAPR difference (dB)} & \multicolumn{2}{c}{Bit SNR difference (dB)} & \multicolumn{2}{c}{Extra operations/symbol (ratio)} \\
        \cmidrule(lr){1-3}\cmidrule(lr){4-4}\cmidrule(lr){5-6}\cmidrule(lr){7-8}\cmidrule(lr){9-10}\cmidrule(lr){11-12}
        Algorithm & $N$ & $L$ & $L_{\rm ro}$ & $\mathcal{B}_{1}$ & $\mathcal{B}_{2}$ & 1 sym. & 10 sym. & 0~Hz & 111.11~Hz & Real mult. & Real add. \\
        \midrule
        Alg.~1 & $3$ & $72$ & $72$ & $+1.39$ & $+0.77$ & $\leq -0.057$ & $\leq -0.052$ & $\leq -0.16$ & $\leq -0.20$ & $+330\;(2.15)$ & $+486\;(4.38)$ \\
        Alg.~1 & $4$ & $72$ & $72$ & $+1.40$ & $+2.51$ & $\leq -0.057$ & $\leq -0.052$ & $\leq -0.16$ & $\leq -0.20$ & $+492\;(2.71)$ & $+646\;(5.49)$ \\
        Alg.~1 & $5$ & $72$ & $72$ & $+0.97$ & $+2.67$ & $\leq -0.057$ & $\leq -0.052$ & $\leq -0.16$ & $\leq -0.20$ & $+656\;(3.28)$ & $+812\;(6.64)$ \\
        Alg.~1 & $6$ & $72$ & $72$ & $+0.58$ & $+2.55$ & $\leq -0.057$ & $\leq -0.052$ & $\leq -0.16$ & $\leq -0.20$ & $+822\;(3.85)$ & $+976\;(7.78)$ \\
        Alg.~1 & $7$ & $72$ & $72$ & $+0.41$ & $+2.50$ & $\leq -0.057$ & $\leq -0.052$ & $\leq -0.16$ & $\leq -0.20$ & $+990\;(4.44)$ & $+1146\;(8.96)$ \\
        \midrule
        Alg.~1 & $5$ & $144$ & $144$ & $-1.14$ & $+3.01$ & $\leq -0.131$ & $\leq -0.088$ & $\leq -0.48$ & $\leq -0.59$ & $+1232\;(3.14)$ & $+1532\;(6.32)$ \\
        Alg.~1 & $6$ & $144$ & $144$ & $+0.66$ & $+2.88$ & $\leq -0.131$ & $\leq -0.088$ & $\leq -0.48$ & $\leq -0.59$ & $+1542\;(3.68)$ & $+1840\;(7.39)$ \\
        Alg.~1 & $7$ & $144$ & $144$ & $+1.27$ & $+2.86$ & $\leq -0.131$ & $\leq -0.088$ & $\leq -0.48$ & $\leq -0.59$ & $+1854\;(4.22)$ & $+2154\;(8.48)$ \\
        Alg.~1 & $8$ & $144$ & $144$ & $+1.42$ & $+2.88$ & $\leq -0.131$ & $\leq -0.088$ & $\leq -0.48$ & $\leq -0.59$ & $+2168\;(4.76)$ & $+2466\;(9.56)$ \\
        \midrule
        Alg.~2 (Hann) & $8$ & $288$ & $288$ & $+1.00$ & $+19.52$ & $-0.26$ & $-0.050$ & $\leq -5.08$ & $\leq -10.09$ & $+4184\;(4.63)$ & $+4770\;(9.28)$ \\
        \bottomrule
    \end{tabular}}
    \par\smallskip
    \begin{minipage}{\textwidth}\footnotesize
      \textit{Note.} Differences are S-OFDM minus W-OFDM. Positive ACLR differences in the nearer band $\mathcal{B}_{1}$ or the farther band $\mathcal{B}_{2}$ and negative PAPR and bit SNR differences favor S-OFDM. We compare PAPR at CCDF $=10^{-3}$ and the required $\textrm{E}_{\textrm{b}}\textrm{/N}_{\textrm{0}}$ at BER $=10^{-3}$. Maximum Doppler shifts $f_{\textrm{D}}$ of 0 and 111.11~Hz correspond to static and time-varying EVA fading, respectively. Entries marked $\leq$ are conditional upper bounds (Section~\ref{sec:sec5.4}) that require direct simulation. Differences based on graph readings or rounded values are approximate. The last two columns give the extra real multiplications and additions per symbol relative to W-OFDM. Parentheses give the ratios of the S-OFDM counts to the W-OFDM counts. Both exclude the common modulation chain, including DFT spreading.
    \end{minipage}
  \end{table*}
}

\newcommand{\DifferenceCoefficients}{%
  \clearpage
  \onecolumn
  \begin{landscape}
    \begin{table}[p]
      \centering
      \caption{Central-Difference Weights for Derivative Order $n$, Accuracy Order $p$, and Sample Offset $v$}\label{tab:tab5}
      \small
      \setlength{\tabcolsep}{2.5pt}
      \renewcommand{\arraystretch}{1.30}
      \resizebox{\linewidth}{!}{%
        \begin{tabular}{c|c|*{17}{c}}
          \hline
          \multirow{2}{*}{$n$} & \multirow{2}{*}{$p$} & \multicolumn{17}{c}{$v$} \\
          \cline{3-19}
          &  & $-\text{8}$ & $-\text{7}$ & $-\text{6}$ & $-\text{5}$ & $-\text{4}$ & $-\text{3}$ & $-\text{2}$ & $-\text{1}$ & $\text{0}$ & $\text{1}$ & $\text{2}$ & $\text{3}$ & $\text{4}$ & $\text{5}$ & $\text{6}$ & $\text{7}$ & $\text{8}$ \\
          \hline
          $\text{0}$ & $\infty$ &  &  &  &  &  &  &  &  & $\text{1}$ &  &  &  &  &  &  &  &  \\
          \hline
          \multirow{4}{*}{$\text{1}$} & $\text{2}$ &  &  &  &  &  &  &  & $-\text{1/2}$ & $\text{0}$ & $\text{1/2}$ &  &  &  &  &  &  &  \\
          & $\text{4}$ &  &  &  &  &  &  & $\text{1/12}$ & $-\text{2/3}$ & $\text{0}$ & $\text{2/3}$ & $-\text{1/12}$ &  &  &  &  &  &  \\
          & $\text{6}$ &  &  &  &  &  & $-\text{1/60}$ & $\text{3/20}$ & $-\text{3/4}$ & $\text{0}$ & $\text{3/4}$ & $-\text{3/20}$ & $\text{1/60}$ &  &  &  &  &  \\
          & $\text{8}$ &  &  &  &  & $\text{1/280}$ & $-\text{4/105}$ & $\text{1/5}$ & $-\text{4/5}$ & $\text{0}$ & $\text{4/5}$ & $-\text{1/5}$ & $\text{4/105}$ & $-\text{1/280}$ &  &  &  &  \\
          \hline
          \multirow{4}{*}{$\text{2}$} & $\text{2}$ &  &  &  &  &  &  &  & $\text{1}$ & $-\text{2}$ & $\text{1}$ &  &  &  &  &  &  &  \\
          & $\text{4}$ &  &  &  &  &  &  & $-\text{1/12}$ & $\text{4/3}$ & $-\text{5/2}$ & $\text{4/3}$ & $-\text{1/12}$ &  &  &  &  &  &  \\
          & $\text{6}$ &  &  &  &  &  & $\text{1/90}$ & $-\text{3/20}$ & $\text{3/2}$ & $-\text{49/18}$ & $\text{3/2}$ & $-\text{3/20}$ & $\text{1/90}$ &  &  &  &  &  \\
          & $\text{8}$ &  &  &  &  & $-\text{1/560}$ & $\text{8/315}$ & $-\text{1/5}$ & $\text{8/5}$ & $-\text{205/72}$ & $\text{8/5}$ & $-\text{1/5}$ & $\text{8/315}$ & $-\text{1/560}$ &  &  &  &  \\
          \hline
          \multirow{4}{*}{$\text{3}$} & $\text{2}$ &  &  &  &  &  &  & $-\text{1/2}$ & $\text{1}$ & $\text{0}$ & $-\text{1}$ & $\text{1/2}$ &  &  &  &  &  &  \\
          & $\text{4}$ &  &  &  &  &  & $\text{1/8}$ & $-\text{1}$ & $\text{13/8}$ & $\text{0}$ & $-\text{13/8}$ & $\text{1}$ & $-\text{1/8}$ &  &  &  &  &  \\
          & $\text{6}$ &  &  &  &  & $-\text{7/240}$ & $\text{3/10}$ & $-\text{169/120}$ & $\text{61/30}$ & $\text{0}$ & $-\text{61/30}$ & $\text{169/120}$ & $-\text{3/10}$ & $\text{7/240}$ &  &  &  &  \\
          & $\text{8}$ &  &  &  & $\text{41/6048}$ & $-\text{1261/15120}$ & $\text{541/1120}$ & $-\text{4369/2520}$ & $\text{1669/720}$ & $\text{0}$ & $-\text{1669/720}$ & $\text{4369/2520}$ & $-\text{541/1120}$ & $\text{1261/15120}$ & $-\text{41/6048}$ &  &  &  \\
          \hline
          \multirow{4}{*}{$\text{4}$} & $\text{2}$ &  &  &  &  &  &  & $\text{1}$ & $-\text{4}$ & $\text{6}$ & $-\text{4}$ & $\text{1}$ &  &  &  &  &  &  \\
          & $\text{4}$ &  &  &  &  &  & $-\text{1/6}$ & $\text{2}$ & $-\text{13/2}$ & $\text{28/3}$ & $-\text{13/2}$ & $\text{2}$ & $-\text{1/6}$ &  &  &  &  &  \\
          & $\text{6}$ &  &  &  &  & $\text{7/240}$ & $-\text{2/5}$ & $\text{169/60}$ & $-\text{122/15}$ & $\text{91/8}$ & $-\text{122/15}$ & $\text{169/60}$ & $-\text{2/5}$ & $\text{7/240}$ &  &  &  &  \\
          & $\text{8}$ &  &  &  & $-\text{41/7560}$ & $\text{1261/15120}$ & $-\text{541/840}$ & $\text{4369/1260}$ & $-\text{1669/180}$ & $\text{1529/120}$ & $-\text{1669/180}$ & $\text{4369/1260}$ & $-\text{541/840}$ & $\text{1261/15120}$ & $-\text{41/7560}$ &  &  &  \\
          \hline
          \multirow{4}{*}{$\text{5}$} & $\text{2}$ &  &  &  &  &  & $-\text{1/2}$ & $\text{2}$ & $-\text{5/2}$ & $\text{0}$ & $\text{5/2}$ & $-\text{2}$ & $\text{1/2}$ &  &  &  &  &  \\
          & $\text{4}$ &  &  &  &  & $\text{1/6}$ & $-\text{3/2}$ & $\text{13/3}$ & $-\text{29/6}$ & $\text{0}$ & $\text{29/6}$ & $-\text{13/3}$ & $\text{3/2}$ & $-\text{1/6}$ &  &  &  &  \\
          & $\text{6}$ &  &  &  & $-\text{13/288}$ & $\text{19/36}$ & $-\text{87/32}$ & $\text{13/2}$ & $-\text{323/48}$ & $\text{0}$ & $\text{323/48}$ & $-\text{13/2}$ & $\text{87/32}$ & $-\text{19/36}$ & $\text{13/288}$ &  &  &  \\
          & $\text{8}$ &  &  & $\text{139/12096}$ & $-\text{121/756}$ & $\text{3125/3024}$ & $-\text{3011/756}$ & $\text{33853/4032}$ & $-\text{1039/126}$ & $\text{0}$ & $\text{1039/126}$ & $-\text{33853/4032}$ & $\text{3011/756}$ & $-\text{3125/3024}$ & $\text{121/756}$ & $-\text{139/12096}$ &  &  \\
          \hline
          \multirow{4}{*}{$\text{6}$} & $\text{2}$ &  &  &  &  &  & $\text{1}$ & $-\text{6}$ & $\text{15}$ & $-\text{20}$ & $\text{15}$ & $-\text{6}$ & $\text{1}$ &  &  &  &  &  \\
          & $\text{4}$ &  &  &  &  & $-\text{1/4}$ & $\text{3}$ & $-\text{13}$ & $\text{29}$ & $-\text{75/2}$ & $\text{29}$ & $-\text{13}$ & $\text{3}$ & $-\text{1/4}$ &  &  &  &  \\
          & $\text{6}$ &  &  &  & $\text{13/240}$ & $-\text{19/24}$ & $\text{87/16}$ & $-\text{39/2}$ & $\text{323/8}$ & $-\text{1023/20}$ & $\text{323/8}$ & $-\text{39/2}$ & $\text{87/16}$ & $-\text{19/24}$ & $\text{13/240}$ &  &  &  \\
          & $\text{8}$ &  &  & $-\text{139/12096}$ & $\text{121/630}$ & $-\text{3125/2016}$ & $\text{3011/378}$ & $-\text{33853/1344}$ & $\text{1039/21}$ & $-\text{44473/720}$ & $\text{1039/21}$ & $-\text{33853/1344}$ & $\text{3011/378}$ & $-\text{3125/2016}$ & $\text{121/630}$ & $-\text{139/12096}$ &  &  \\
          \hline
          \multirow{4}{*}{$\text{7}$} & $\text{2}$ &  &  &  &  & $-\text{1/2}$ & $\text{3}$ & $-\text{7}$ & $\text{7}$ & $\text{0}$ & $-\text{7}$ & $\text{7}$ & $-\text{3}$ & $\text{1/2}$ &  &  &  &  \\
          & $\text{4}$ &  &  &  & $\text{5/24}$ & $-\text{13/6}$ & $\text{69/8}$ & $-\text{17}$ & $\text{63/4}$ & $\text{0}$ & $-\text{63/4}$ & $\text{17}$ & $-\text{69/8}$ & $\text{13/6}$ & $-\text{5/24}$ &  &  &  \\
          & $\text{6}$ &  &  & $-\text{31/480}$ & $\text{41/48}$ & $-\text{601/120}$ & $\text{755/48}$ & $-\text{885/32}$ & $\text{971/40}$ & $\text{0}$ & $-\text{971/40}$ & $\text{885/32}$ & $-\text{755/48}$ & $\text{601/120}$ & $-\text{41/48}$ & $\text{31/480}$ &  &  \\
          & $\text{8}$ &  & $\text{311/17280}$ & $-\text{101/360}$ & $\text{6995/3456}$ & $-\text{2363/270}$ & $\text{135073/5760}$ & $-\text{40987/1080}$ & $\text{184297/5760}$ & $\text{0}$ & $-\text{184297/5760}$ & $\text{40987/1080}$ & $-\text{135073/5760}$ & $\text{2363/270}$ & $-\text{6995/3456}$ & $\text{101/360}$ & $-\text{311/17280}$ &  \\
          \hline
          \multirow{4}{*}{$\text{8}$} & $\text{2}$ &  &  &  &  & $\text{1}$ & $-\text{8}$ & $\text{28}$ & $-\text{56}$ & $\text{70}$ & $-\text{56}$ & $\text{28}$ & $-\text{8}$ & $\text{1}$ &  &  &  &  \\
          & $\text{4}$ &  &  &  & $-\text{1/3}$ & $\text{13/3}$ & $-\text{23}$ & $\text{68}$ & $-\text{126}$ & $\text{154}$ & $-\text{126}$ & $\text{68}$ & $-\text{23}$ & $\text{13/3}$ & $-\text{1/3}$ &  &  &  \\
          & $\text{6}$ &  &  & $\text{31/360}$ & $-\text{41/30}$ & $\text{601/60}$ & $-\text{755/18}$ & $\text{885/8}$ & $-\text{971/5}$ & $\text{7007/30}$ & $-\text{971/5}$ & $\text{885/8}$ & $-\text{755/18}$ & $\text{601/60}$ & $-\text{41/30}$ & $\text{31/360}$ &  &  \\
          & $\text{8}$ &  & $-\text{311/15120}$ & $\text{101/270}$ & $-\text{1399/432}$ & $\text{2363/135}$ & $-\text{135073/2160}$ & $\text{40987/270}$ & $-\text{184297/720}$ & $\text{19162/63}$ & $-\text{184297/720}$ & $\text{40987/270}$ & $-\text{135073/2160}$ & $\text{2363/135}$ & $-\text{1399/432}$ & $\text{101/270}$ & $-\text{311/15120}$ &  \\
          \hline
          \multirow{4}{*}{$\text{9}$} & $\text{2}$ &  &  &  & $-\text{1/2}$ & $\text{4}$ & $-\text{27/2}$ & $\text{24}$ & $-\text{21}$ & $\text{0}$ & $\text{21}$ & $-\text{24}$ & $\text{27/2}$ & $-\text{4}$ & $\text{1/2}$ &  &  &  \\
          & $\text{4}$ &  &  & $\text{1/4}$ & $-\text{3}$ & $\text{15}$ & $-\text{41}$ & $\text{261/4}$ & $-\text{54}$ & $\text{0}$ & $\text{54}$ & $-\text{261/4}$ & $\text{41}$ & $-\text{15}$ & $\text{3}$ & $-\text{1/4}$ &  &  \\
          & $\text{6}$ &  & $-\text{7/80}$ & $\text{13/10}$ & $-\text{139/16}$ & $\text{166/5}$ & $-\text{6283/80}$ & $\text{1153/10}$ & $-\text{7323/80}$ & $\text{0}$ & $\text{7323/80}$ & $-\text{1153/10}$ & $\text{6283/80}$ & $-\text{166/5}$ & $\text{139/16}$ & $-\text{13/10}$ & $\text{7/80}$ &  \\
          & $\text{8}$ & $\text{67/2520}$ & $-\text{331/720}$ & $\text{517/140}$ & $-\text{2591/144}$ & $\text{10331/180}$ & $-\text{9767/80}$ & $\text{6067/36}$ & $-\text{652969/5040}$ & $\text{0}$ & $\text{652969/5040}$ & $-\text{6067/36}$ & $\text{9767/80}$ & $-\text{10331/180}$ & $\text{2591/144}$ & $-\text{517/140}$ & $\text{331/720}$ & $-\text{67/2520}$ \\
          \hline
          \multirow{4}{*}{$\text{10}$} & $\text{2}$ &  &  &  & $\text{1}$ & $-\text{10}$ & $\text{45}$ & $-\text{120}$ & $\text{210}$ & $-\text{252}$ & $\text{210}$ & $-\text{120}$ & $\text{45}$ & $-\text{10}$ & $\text{1}$ &  &  &  \\
          & $\text{4}$ &  &  & $-\text{5/12}$ & $\text{6}$ & $-\text{75/2}$ & $\text{410/3}$ & $-\text{1305/4}$ & $\text{540}$ & $-\text{637}$ & $\text{540}$ & $-\text{1305/4}$ & $\text{410/3}$ & $-\text{75/2}$ & $\text{6}$ & $-\text{5/12}$ &  &  \\
          & $\text{6}$ &  & $\text{1/8}$ & $-\text{13/6}$ & $\text{139/8}$ & $-\text{83}$ & $\text{6283/24}$ & $-\text{1153/2}$ & $\text{7323/8}$ & $-\text{1066}$ & $\text{7323/8}$ & $-\text{1153/2}$ & $\text{6283/24}$ & $-\text{83}$ & $\text{139/8}$ & $-\text{13/6}$ & $\text{1/8}$ &  \\
          & $\text{8}$ & $-\text{67/2016}$ & $\text{331/504}$ & $-\text{517/84}$ & $\text{2591/72}$ & $-\text{10331/72}$ & $\text{9767/24}$ & $-\text{30335/36}$ & $\text{652969/504}$ & $-\text{167297/112}$ & $\text{652969/504}$ & $-\text{30335/36}$ & $\text{9767/24}$ & $-\text{10331/72}$ & $\text{2591/72}$ & $-\text{517/84}$ & $\text{331/504}$ & $-\text{67/2016}$ \\
          \hline
      \end{tabular}}
    \end{table}
  \end{landscape}
}